\documentclass[11pt, oneside]{article}
\usepackage{jheppub}
\usepackage{amsmath}
\usepackage{amssymb}
\usepackage{amsfonts}
\usepackage{amsthm}
\usepackage{amsbsy}
\usepackage{array}
\usepackage{mathtools}
\usepackage[usenames,dvipsnames]{xcolor}
\usepackage{caption}
\usepackage{subcaption}
\usepackage{dsdshorthand}
\usepackage{graphicx}
\usepackage[vcentermath]{youngtab}
\usepackage{tikz}
\usetikzlibrary{intersections,calc}
\usepackage{booktabs,multirow}
\usepackage{longtable,hhline}
\usepackage{listings}
\usepackage{xcolor}
\usepackage{afterpage}

\definecolor{darkblue}{rgb}{0,0,0.5}
\definecolor{darkgreen}{rgb}{0,0.3,0}
\definecolor{darkpink}{rgb}{0.6,0,0.4}
\definecolor{graygreen}{rgb}{0.3,0.5,0.3}
\definecolor{grayblue}{rgb}{0.2,0.2,0.6}
\definecolor{grayred}{rgb}{0.5,0.2,0.2}
\definecolor{claudeteal}{rgb}{0,0.5,0.5}

\newcommand\wL{\mathbf{L}}

\newcommand*\link[1]{\hspace*{0em plus 1fill}\makebox{#1}}

\makeatletter
\def\@fpheader{\ }
\makeatother

\title{Spectra and Correlators in the 3d Ising CFT}
\author{Cyuan-Han Chang$^1$, Vasiliy Dommes$^2$, Rajeev S.~Erramilli$^{3,4}$, Petr Kravchuk$^5$, Matthew S.~Mitchell$^6$, David Poland$^6$, David Simmons-Duffin$^2$}
\affiliation{$^1$Leinweber Institute for Theoretical Physics, University of Chicago, Chicago, Illinois 60637, USA}
\affiliation{$^2$Walter Burke Institute for Theoretical Physics, Caltech, Pasadena, California 91125, USA}
\affiliation{$^3$Institut des Hautes \'Etudes Scientifiques, 91440 Bures-sur-Yvette, France}
\affiliation{$^4$Leinweber Institute for Theoretical Physics, Randall Laboratory of Physics, University of Michigan,
Ann Arbor, MI 48109, USA}
\affiliation{$^5$Department of Mathematics, King’s College London, Strand, London, WC2R 2LS, UK}
\affiliation{$^6$Department of Physics, Yale University, 217 Prospect St, New Haven, CT 06520, USA}
\emailAdd{cchang10@uchicago.edu}
\emailAdd{vdommes@caltech.edu}
\emailAdd{rserram@umich.edu}
\emailAdd{petr.kravchuk@kcl.ac.uk}
\emailAdd{matthew.mitchell@yale.edu}
\emailAdd{david.poland@yale.edu}
\emailAdd{dsd@caltech.edu}

\newcommand{\correlatorsite}{\url{https://davidsd.github.io/ising-correlators/}}

\providecommand{\Vn}[1]{|0,#1\rangle}
\providecommand{\TSOo}[1]{\mathtt{TsO}^{-}_{#1}}
\providecommand{\SPE}{{\mathtt{TTO}^{+}_{0}}}
\providecommand{\StwoPE}{\mathtt{TTO}^{+}_{2}}
\providecommand{\GPEb}[1]{\mathtt{TTO}^{+}_{#1,2}}
\providecommand{\SPO}{\mathtt{TTO}^{-}_{0}}
\providecommand{\StwoPO}{\mathtt{TTO}^{-}_{2}}
\providecommand{\GPO}[1]{\mathtt{TTO}^{-}_{#1}}
\providecommand{\TTTF}{\mathtt{TTT}_{F}}  

\providecommand{\TSO}[1]{{\mathtt{TsO}^{+}_{#1}}}
\providecommand{\GPEa}[1]{{\mathtt{TTO}^{+}_{#1,1}}}
\providecommand{\TTTB}{{\mathtt{TTT}_{B}}}

\date{}
\abstract{We continue studying the conformal bootstrap of the 3d Ising CFT using four-point functions of $\sigma$, $\epsilon$, and the stress tensor $T$. By imposing stronger, self-consistent gap assumptions and increasing the derivative order to $\Lambda=51$, we improve the precision of the leading scaling dimensions and OPE coefficients by nearly an order of magnitude. We extract extremal spectra over the allowed region using a new clustering algorithm for identifying stable operators, obtaining estimates for the dimensions and OPE coefficients of numerous irrelevant operators. Comparing extremal spectra obtained with and without the stress tensor, we find excellent agreement at low scaling dimensions but significant discrepancies in subleading Regge trajectories. This illustrates a limitation of the extremal functional method in regions of the spectrum populated by multi-twist operators. As applications of our spectrum data, we reconstruct the four-point functions of $\sigma$, $\epsilon$, and $T$ and estimate energy-energy correlators in the corresponding states.}

\preprint{CALT-TH 2026-039\\
\link{LITP-26-26}}

\begin{document}

\maketitle
\pagenumbering{roman}
\setcounter{page}{2}
\newpage
\pagenumbering{arabic}
\setcounter{page}{1}

\setlength{\parskip}{1pt}

\section{Introduction}

This paper presents the results of a human-run computation of a more precise bootstrap island for the 3d Ising CFT. In previous work \cite{Chang:2024whx}, we studied a system of crossing equations involving $\sigma, \epsilon$, and the stress tensor $T_{\mu\nu}$ in the 3d Ising CFT. Applying numerical bootstrap methods \cite{Rattazzi:2008pe,Poland:2018epd,Rychkov:2023wsd} to these equations resulted in precise determinations of scaling dimensions and OPE coefficients. Here, we push that computation forward in a few simple ways.

Firstly, we use the extremal functional method \cite{Poland:2010wg,El-Showk:2012vjm} to extract estimates of the 3d Ising spectrum, using allowed points inside the island of \cite{Chang:2024whx}. We use the word ``conservative'' to describe the dimension gap assumptions used in \cite{Chang:2024whx}. From our extremal spectra, we estimate the dimensions of several irrelevant operators in the 3d Ising CFT. Using these estimates, we then impose well-motivated, self-consistent ``aggressive'' gaps on the operator spectrum. These lead to tighter bounds and a smaller 3d Ising island. We describe both the ``conservative'' and the ``aggressive'' assumptions in more detail in section~\ref{sec:extraction}. Finally, keeping the aggressive assumptions, we push the derivative order higher, from $\Lambda=43$ to $\Lambda=51$, shrinking the island further.

The results of our study are: new, more precise determinations of the scaling dimensions and OPE coefficients from \cite{Chang:2024whx}, see table~\ref{tab:mainresults}, and a collection of extremal spectra that give estimates for other CFT data in the 3d Ising CFT. For example, we obtain an estimate of the dimension of the lightest parity-odd $\Z_2$-even scalar in the 3d Ising CFT, $\Delta_\mathrm{odd}=10.926226(11)$. The numerical work to obtain this data was performed in 2025 without extensive use of AI tools. We publish the extremal spectra on Zenodo at \href{https://doi.org/10.5281/zenodo.25297979}{doi:10.5281/zenodo.25297979}.

Each extremal spectrum is computed by choosing a point in the Ising island and extremizing an OPE coefficient. Extremal spectra are known to be noisy, and it is an interesting and important challenge to try to extract robust CFT data from them. We expect that CFT data required by crossing should appear consistently in different extremal spectra across the bootstrap island. We develop a ``clustering'' algorithm to try to identify such ``stable'' operators. As observed in \cite{Simmons-Duffin:2016wlq,Liu:2020tpf,Reehorst:2021hmp}, we find that some of our spectra exhibit ``fake'' operators at the imposed dimension gap. We explore the extent to which these fake operators affect our estimates for actual operator dimensions (the ``sharing effect'').

After extracting stable operators, we learn an interesting lesson: certain stable operators in the $\{\sigma,\epsilon\}$ system studied in \cite{Simmons-Duffin:2016wlq} are quite different from the apparently corresponding stable operators in the $\{\sigma,\epsilon,T\}$ system. In particular, the $[\e\e]_0$ trajectory identified in \cite{Simmons-Duffin:2016wlq} moves significantly and appears to mix with a new $[\e T]_0$ trajectory in the $\{\sigma,\epsilon,T\}$ system. This casts doubt on the effectiveness of the extremal functional method for determining correct operator dimensions in this part of the spectrum (subleading twist, spin $\gtrsim 8$). These operators appear in a region of the spectrum where we expect multi-twist states \cite{Henriksson:2023cnh,Harris:2024nmr,Kravchuk:2024nbody,Fardelli:2025largespin}, and we find it likely that the numerical bootstrap for a finite set of four-point correlators will never completely resolve these states. On the other hand, low-dimension operators, i.e.\ those with $\Delta\leq 10$, show excellent agreement between the $\{\sigma,\epsilon\}$ and $\{\sigma,\epsilon,T\}$ systems, at the level of $0.3\%$ or better, though not always within the quoted statistical errors.

We also present two small applications of our spectrum data, prepared with the help of AI tools. Firstly, we use our spectra to sum the conformal block expansion and plot all four-point functions involving the $\{\sigma,\epsilon,T\}$ operators (for all polarizations of $T_{\mu\nu}$). These plots are available at \correlatorsite.

Secondly, we use our spectra to estimate the energy-energy correlator (EEC) in the 3d Ising CFT in $\sigma,\epsilon,$ and $T$ states. This requires combining information from the light-ray OPE \cite{Kologlu:2019mfz,Chang:2020qpj}, some novel computations of EECs in the back-to-back limit in CFTs, and the so-called $t$-channel block expansion for EECs~\cite{Kologlu:2019bco}. Each method helps shape the EEC in different regions, and we find that the regions piece together into continuous curves that are consistent with all known EEC positivity bounds \cite{Fox:1978vw,Belin:2026wkc,Mecaj:2026kji}.

\section{Results}

\subsection{Spectrum extraction}
\label{sec:extraction}

We use the crossing equation setup described in section 2 of~\cite{Chang:2024whx} without modification. The crossing equations for the four-point functions of $T,\s,\e$ depend on the external operators' scaling dimensions $(\De_\s,\De_\e)$ and the vector of OPE coefficients
\be\label{eq:external-ope-vector}
\vec\l=(\l_B,\l_F,\l_{\s\s\e},\l_{\e\e\e},\l_{TT\e}),
\ee
where $\l_B$ and $\l_F$ parametrize the three-point function of the unit-normalized stress tensor $\hat T$. Our $\hat T$ differs from the canonical stress tensor, and is defined as
\begin{align}
  \hat T &= \frac T {\sqrt{c_T}} &  \<\hat T \hat T\> &= \frac{H_{12}^2}{X_{12}^5}.
\end{align}
We use this convention because the numerical bootstrap requires our four-point functions in terms of operators with normalized two-point functions. Here $H_{12}$ and $X_{12}$ are the standard conformally invariant embedding-space structures defined in \cite{Costa:2011mg}, and $c_T$ is the central charge of the theory. These OPE coefficients are related to the canonical stress tensor three-point function coefficients $n_B$ and $n_F$ by
\be\label{eq:lambdaBF}
\l_{B,F}=\frac{n_{B,F}}{(n_B+n_F)^{3/2}},\qquad \l_B+\l_F=\frac{1}{\sqrt{c_T/c_B}}.
\ee

To construct a spectrum, we begin by computing bootstrap bounds for a range of points in the Ising island. For each point in $(\De_\s,\De_\e)$-space, the cutting-surface algorithm of~\cite{Chester:2019ifh} returns either a direction $[\vec\l]\in\mathbb{RP}^4$ in OPE-space for which the crossing equations admit a solution, or a numerical certificate showing that no such direction exists. Every allowed point in our island therefore comes with a unit vector $\hat\l$.

We then compute upper and lower bounds on the central charge. For each allowed point and its direction $\hat\l$, we solve two more semidefinite programs, which compute the upper and the lower bound on the norm $|\vec\l|^2$ for $\vec\l=|\vec\l|\,\hat\l$~\cite{Caracciolo:2009bx}. This proceeds exactly as in section~5.2 of~\cite{Chang:2024whx}. By equation~\eqref{eq:lambdaBF}, this norm determines the central charge, so the upper (lower) bound on $|\vec\l|^2$ corresponds to the lower (upper) bound on $c_T$ along the ray. 

At optimality (i.e.~on the boundary of the allowed region), the extremal solution to the truncated crossing equations is generally unique. It can be reconstructed from the extremal functional, which can be obtained from the solution to the dual SDP following~\cite{Poland:2010wg} and \cite{El-Showk:2012vjm}.\footnote{The optimal functional is not guaranteed to exist in general; see~\cite{Reehorst:2026slater} for a discussion of this and of the related Slater conditions.} We call this result an extremal spectrum. Each extremal spectrum is thus labeled by a point $(\De_\s,\De_\e)$, a direction $\hat\l$, a choice of upper or lower bound, a derivative order, and a set of gap assumptions. We specify the derivative order either by $\Lambda$, as in~\cite{Chang:2024whx}, or by $n_\text{max}=(\Lambda+1)/2$. The two values used in this work, $\Lambda=43$ and $\Lambda=51$, correspond to $n_\text{max}=22$ and $n_\text{max}=26$, and below we mostly use $n_\text{max}$.

\begin{table}
    \centering
    \setlength{\tabcolsep}{5pt}
    \begin{tabular}{c|l|l|l|l}
                                             & This work & Prev.\ $T\s\e$ bootstrap \cite{Chang:2024whx} & Monte Carlo                          & Fuzzy sphere                                            \\
        \hline
        $\Delta_\sigma$                      & 0.5181488023(33) & 0.518148806{\bf(24)}                          & 0.518142(20) \cite{Hasenbusch:2021tei} & 0.524~\cite{Zhu:2022gjc}, 0.519~\cite{Fardelli:2024qla} \\
        \hline
        $\Delta_\epsilon$                    & 1.412625255(40) & 1.41262528{\bf(29)}                           & 1.41265(13) \cite{Hasenbusch:2021tei}  & 1.414~\cite{Zhu:2022gjc}, 1.403~\cite{Fardelli:2024qla} \\
        \hline
        $\lambda_{\sigma\sigma\epsilon}$     & 1.051853740(14) & 1.05185373(11)                                & 1.051(1) \cite{Hasenbusch:2017yxr}     & 1.0539(18) \cite{Hu:2023xak}                            \\
        \hline
        $\lambda_{\epsilon\epsilon\epsilon}$ & 1.532443035(74) & 1.53244304(58)                                & 1.533(5) \cite{Hasenbusch:2017yxr}     & 1.5441(23)  \cite{Hu:2023xak}                           \\
        \hline
        $c_T/c_B$                            & 0.9465386759(56) & 0.946538675(42)                               & 0.952(29) \cite{Ayyar:2023wub}         & 0.955(21) \cite{Hu:2023xak}                             \\
        \hline
        $\lambda_{TT\epsilon}$               & 0.953315104(55) & 0.95331513(42)                                & ---                                    & 0.9162(73)  \cite{Hu:2023xak}                           \\
        \hline
        $n_B$                                & 0.9334445660(96) & 0.933444559(75)                               & ---                                    & ---                                                     \\
        \hline
        $n_F$                                & 0.0130941095(43) & 0.013094116(33)                               & ---                                    & ---
    \end{tabular}
    \caption{\label{tab:mainresults}Our determinations at $\Lambda=51$ with the aggressive gap assumptions of table~\ref{tab:aggressive-gaps}, compared with previous results. Uncertainties in bold are rigorous. The uncertainties in the first column are not rigorous: they rely on the gap assumptions, and are half the extent of our estimate of the island for $\Delta_\sigma,\Delta_\epsilon$, and half the range of values found in the $c_T$ extremization runs for the other quantities.}
\end{table}

\subsubsection{From functionals to spectra}

We extract the spectra with the \texttt{spectrum} program distributed with \texttt{SDPB}~\cite{Simmons-Duffin:2015qma,Landry:2019qug}.
A channel is a choice of spin $\ell$, spacetime parity, and $\Z_2$ charge (note that the last two are distinct). In each channel, the extremal functional $\a$ is constrained by
\be
\a\.V_{\De,\ell}\succeq0,\qquad \De\geq\De_\text{gap},
\ee
where $V_{\De,\ell}$ is an $n\x n$ matrix of conformal blocks and $n$ is the number of independent three-point structures with which the exchanged operator can couple to pairs of external operators. In our system, $n$ ranges from $1$ to $5$, with the largest value being attained by parity-even $\Z_2$-even operators of even spin $\ell\geq4$. Operators of the extremal spectrum sit at the values of $\De$ where $\det(\a\.V_{\De,\ell})$ vanishes. At finite duality gap the determinant has sharp local minima instead of exact zeros. Up to a positive prefactor it is a polynomial $f(x)$ in $x=\De-\De_\text{gap}$, and \texttt{spectrum} finds all of its local minima $x_i$. A minimum is accepted as a zero if
\be\label{eq:iszero}
\frac{f(x_i)^2}{f(x_i^-)\,f(x_i^+)}<\texttt{threshold}^2,
\ee
where $x_i^\pm$ are the harmonic means of $x_i$ with the neighboring minima; for the first and the last minimum the one-sided version of~\eqref{eq:iszero} is used. The endpoint $x=0$ is always tested as well. We used $\texttt{threshold}=10^{-10}$; other parameters are summarized in table~\ref{tab:spectrum-params}.

For each zero $\De_i$ the program then determines a vector $\l_i\in\mathbb{R}^n$ of OPE coefficients from the primal solution, such that the operators $(\De_i,\l_i)$, together with the external contributions, satisfy the truncated crossing equations. The components of $\l_i$ refer to the three-point structures listed in appendix~A of~\cite{Chang:2024whx}, in the order given there, with the stress tensor normalized to have unit two-point function.

Along with the operators, \texttt{spectrum} reports for each channel an error that measures how well the reconstructed operators reproduce the primal solution. It is below $10^{-20}$ in more than $97\%$ of all channels in every dataset. The reconstruction of the OPE coefficients fails (error of order one or larger) in a small number of channels: $52$ out of $24480$ at $n_\text{max}=22$, and $37$ out of $19600$ at $n_\text{max}=26$. Most of these are at or near the largest spin included in the computation; the rest are parity-even $\Z_2$-even channels with even spin $22\leq\ell\leq36$. The positions of the zeros do not depend on this step.

The numerical parameters are summarized in table~\ref{tab:spectrum-params}. Their meaning is explained in appendix~E of~\cite{Chang:2024whx}. After \texttt{SDPB} reached the duality gap threshold, we performed $5$ additional centering iterations before writing out the solution, in order to further decrease the primal and dual errors.

\begin{table}[ht]
    \centering
    \begin{tabular}{lll}
        \toprule
                                        & $n_\text{max}=22$       & $n_\text{max}=26$ \\
        \midrule
        $\Lambda$                       & $43$                    & $51$              \\
        spins                           & $0,\dots,90$            & $0,\dots,100$     \\
        \texttt{order}                  & $130$                   & $152$             \\
        \texttt{poles}                  & $35$                    & $35$              \\
        \texttt{precision}              & $832$                   & $960$             \\
        \texttt{dualityGapThreshold}    & $10^{-50}$ or $10^{-45}$ & $10^{-60}$        \\
        \texttt{spectrum} threshold     & $10^{-10}$              & $10^{-10}$        \\
        \texttt{spectrum} precision     & $1280$                  & $1280$            \\
        \bottomrule
    \end{tabular}
    \caption{Parameters of the optimization runs and of the spectrum extraction. The feasibility runs for the $n_\text{max}=26$ islands used $\texttt{precision}=896$.}
    \label{tab:spectrum-params}
\end{table}

We have obtained 3 distinct spectrum datasets, each consisting of extremal spectra for multiple $c_T$ minimization and maximization runs with various allowed values of $\Delta_\s,\Delta_\e$. Each dataset is also characterized by the gap assumptions, which are either ``conservative'' or ``aggressive'', as described below. These datasets are as follows:
\begin{enumerate}
    \item $n_\text{max}=22$ ($\Lambda=43$) with conservative assumptions. We use $35$ of the allowed points in the $\Delta_\sigma,\Delta_\epsilon$ island of \cite{Chang:2024whx}, which include points sampled in the interior of the island, each with the OPE direction found there. The upper and lower bounds on $|\vec\lambda|^2$ at these points, computed in \cite{Chang:2024whx}, give $68$ extremal spectra ($33$ points have both bounds and $2$ have only the lower bound).
    \item $n_\text{max}=26$ ($\Lambda=51$) with aggressive assumptions. This consists of $29$ extremal spectra ($14$ points have both bounds and $1$ has only the lower bound) with the values of $(\Delta_\s,\Delta_\e)$ taken from the island allowed at $n_\text{max}=26$ under aggressive assumptions.
    \item $n_\text{max}=26$ ($\Lambda=51$) with conservative assumptions. This consists of $20$ extremal spectra ($9$ points have both bounds and $2$ have only the lower bound) with the values of $(\Delta_\s,\Delta_\e)$ taken from the island allowed at $n_\text{max}=26$ under aggressive assumptions (but the optimization runs were done with conservative assumptions).
\end{enumerate}

The \textit{conservative} assumptions consist of the assumption that $\s$ and $\e$ are the only relevant scalars (among all space parities and $\Z_2$ charges), together with a gap $\Delta\geq4$ on the lowest spin-2 parity-even $\Z_2$-even operator $T'$ above the stress tensor $T$.

The \textit{aggressive} assumptions consist of putting the gap $0.1$ below the estimate\footnote{The one exception is the parity-even $\Z_2$-even spin-4 channel. The lowest operator there has $\Delta\approx5.0226$, so a gap $0.1$ below it would lie below the unitarity bound $\Delta\geq5$. In this channel we instead place the gap halfway between the unitarity bound and our estimate, at $\Delta_\text{gap}=5.0113$.} from the conservative $\Lambda=43$ spectra for the scaling dimension of the lowest operator in every exchange channel with spin $\leq 5$, not counting $\s,\e$ and $T$. The specific gap assumptions are summarized in table~\ref{tab:aggressive-gaps}.

\begin{table}[ht]
    \centering
    \begin{tabular}{cccc}
        \toprule
        $\ell$ & Parity & $\mathbb{Z}_2$ & $\Delta_\text{gap}$ \\
        \midrule
        0      & Even   & Even           & 3.7296              \\
        2      & Even   & Even           & 5.4093              \\
        3      & Even   & Even           & 9.3885              \\
        4      & Even   & Even           & 5.0113              \\
        5      & Even   & Even           & 9.7636              \\
        \midrule
        0      & Even   & Odd            & 5.1900              \\
        1      & Even   & Odd            & 9.2107              \\
        2      & Even   & Odd            & 4.0803              \\
        3      & Even   & Odd            & 4.5380              \\
        4      & Even   & Odd            & 6.0127              \\
        5      & Even   & Odd            & 6.6098              \\
        \bottomrule
    \end{tabular}
    \hspace{1cm}
    \begin{tabular}{cccc}
        \toprule
        $\ell$ & Parity & $\mathbb{Z}_2$ & $\Delta_\text{gap}$ \\
        \midrule
        0      & Odd    & Even           & 10.8264             \\
        2      & Odd    & Even           & 7.4137              \\
        3      & Odd    & Even           & 8.7046              \\
        4      & Odd    & Even           & 7.8009              \\
        5      & Odd    & Even           & 8.1608              \\
        \midrule
        2      & Odd    & Odd            & 8.9950              \\
        3      & Odd    & Odd            & 9.4352              \\
        4      & Odd    & Odd            & 6.3753              \\
        5      & Odd    & Odd            & 9.7624              \\
        \bottomrule
    \end{tabular}
    \caption{The ``aggressive'' gap assumptions.}
    \label{tab:aggressive-gaps}
\end{table}

\paragraph{Clustering.} In each dataset, we have used an algorithmic procedure to identify stable operators, i.e.\ the operators that are present in most samples with relatively little variance in their scaling dimension.

To explain the algorithm, assume that a dataset has been fixed. It consists of $N$ independent samples of the extremal spectrum. For a fixed channel (a choice of spin, parity, and $\mathbb{Z}_2$ charge), each sample $s\in\{1,\dots,N\}$ provides a finite list of states
\begin{align}
    \mathcal{S}_s \;=\; \p{(\Delta_{s,1},\lambda_{s,1}), (\Delta_{s,2},\lambda_{s,2}),\cdots},
\end{align}
where $\Delta_{s,i}\in\mathbb{R}$ is a scaling dimension and $\lambda_{s,i}\in\mathbb{R}^{n}$ is the associated vector of OPE coefficients, whose length $n$ depends on the channel but not on the sample.

Each sample $s$ starts with a set of remaining (not-yet-assigned) states; initially this is all of $\mathcal{S}_s$. The algorithm then repeats the following loop, peeling off one cluster per iteration, until it stops.

\begin{enumerate}
    \item Pool all remaining states from all samples into one set. Find the smallest interval in $\Delta$ that contains at least one state from \texttt{coverage\_fraction}$\x N$ distinct samples. We used \texttt{coverage\_fraction}$=0.5$. This gives the seed interval.
    \item Determine the values $\Delta_1$ and $\Delta_3$ which are the first and third quartiles of the samples in the seed interval. If the interquartile distance $\Delta_3-\Delta_1>$\texttt{iqr\_cutoff}, stop emitting clusters from the current channel. We used \texttt{iqr\_cutoff}$=0.1$.
    \item Grow the seed interval to include additional states, starting from the nearest neighbor, while satisfying the requirement that the final interval width should not exceed \texttt{expand\_factor} times the seed interval width. The growth also stops if a state is included from every sample. We used \texttt{expand\_factor}$=4$.
    \item The resulting interval may include more than one state per sample. In this case, select one state per sample so as to minimize the total pairwise OPE-vector distance,
          \begin{align}\label{eq:lambda_objective}
              \sum_{s< s'} \mathrm{dist}\!\bigl(\l_s,\,\l_{s'}\bigr),
          \end{align}
          i.e.\ choose the combination of states across samples whose OPE vectors are the most mutually consistent. The OPE distance is defined as
          \begin{align}
              \mathrm{dist}(\l_1,\l_2)\;=\;
              \frac{\sqrt{\|\lambda_1\|^2+\|\lambda_2\|^2-2\,|\langle\lambda_1,\lambda_2\rangle|}}
              {\|\lambda_1\|+\|\lambda_2\|}\,,
          \end{align}
          which is invariant under normalization changes and overall sign flips $\l\to -\l$.

          The minimization is done either exactly by exhaustive search or, if the number of cases exceeds $10^5$, by a deterministic coordinate-descent heuristic: seed each sample with the candidate closest to the interval-median $\Delta$, then repeatedly let each sample switch to whichever of its candidates minimizes~\eqref{eq:lambda_objective} for the current choices of the others, until a full sweep makes no change.\footnote{The heuristic was used in practice only for $n_\text{max}=22$, due to the larger number of available samples. There are two exceptions for $n_\text{max}=26$ that are of no consequence for any analysis that we performed.}
    \item The loop terminates only when the interquartile cutoff condition discussed above is triggered.
\end{enumerate}

\paragraph{Post-processing.} After the stable clusters are identified by the above algorithm, we manually identify spurious clusters that tend to appear near the gap assumptions and unitarity bounds. Finally, we remove all the clusters where the standard deviation in $\De$ exceeds 0.03.

\subsection{Island plots}

In this section we describe the new allowed islands in $(\De_\s,\De_\e)$-space that we obtained in this work, as well as the general shape of the cloud of allowed points that we found in the 7-dimensional space $(\De_\s,\De_\e,\vec \l)$.

\begin{figure}[t]
    \centering
    \begin{subfigure}[b]{0.49\textwidth}
        \centering
        \tikz[remember picture]\node[inner sep=0pt, outer sep=0pt] (islandsA) {\includegraphics{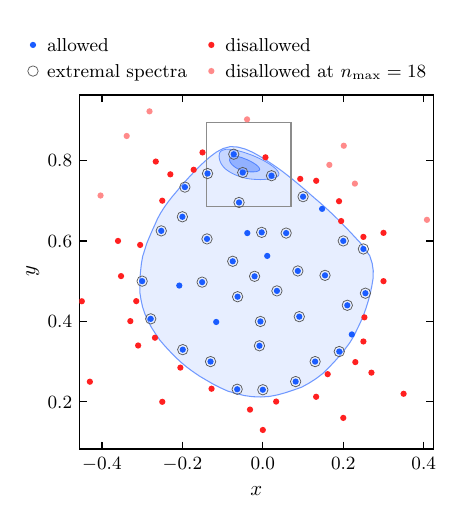}};
        \caption{$n_\text{max}=22$, conservative assumptions}
        \label{fig:islands-affine-conservative}
    \end{subfigure}\hfill
    \begin{subfigure}[b]{0.49\textwidth}
        \centering
        \tikz[remember picture]\node[inner sep=0pt, outer sep=0pt] (islandsB) {\includegraphics{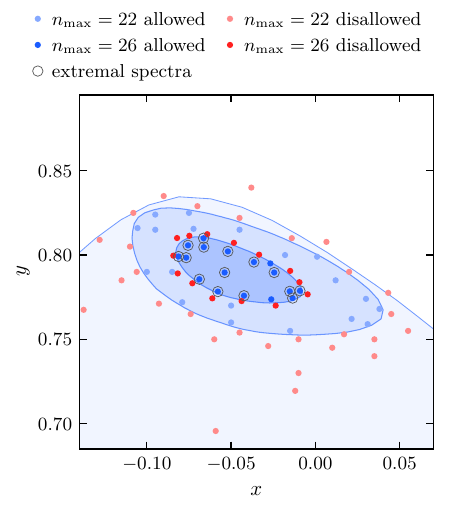}};
        \caption{$n_\text{max}=22$ and $26$, aggressive assumptions}
        \label{fig:islands-affine-aggressive}
    \end{subfigure}%
    \begin{tikzpicture}[remember picture, overlay]
        \draw[densely dashed, black!45, line width=0.4pt] ($(islandsA.south west)+(139.68pt,187.56pt)$) -- ($(islandsB.south west)+(38.12pt,200.69pt)$);
        \draw[densely dashed, black!45, line width=0.4pt] ($(islandsA.south west)+(139.68pt,147.01pt)$) -- ($(islandsB.south west)+(38.12pt,30.78pt)$);
    \end{tikzpicture}
    \caption{Allowed points (blue) and disallowed points (red) in the affine coordinates~\eqref{eq:affinecoords}, together with our estimates of the allowed islands (shaded regions). (a)~$n_\text{max}=22$ with conservative assumptions~\cite{Chang:2024whx}. The two darker regions near the top are the islands with aggressive assumptions, and the gray square is the region shown in~(b). (b)~Aggressive assumptions at $n_\text{max}=22$ (light colors) and at $n_\text{max}=26$ (saturated colors), with the corresponding islands. The light red points include points that were already excluded with conservative assumptions or at lower $n_\text{max}$, and the lightest region is the conservative island of~(a). Rings mark the points at which we computed extremal spectra. (See the data files for the precise assumptions used for each spectrum.) Each island boundary is the median of a random sample of convex polygons that contain all points known to be allowed and no disallowed point. For the conservative island, the points known to be allowed include those allowed with aggressive assumptions.}
    \label{fig:islands-affine}
\end{figure}
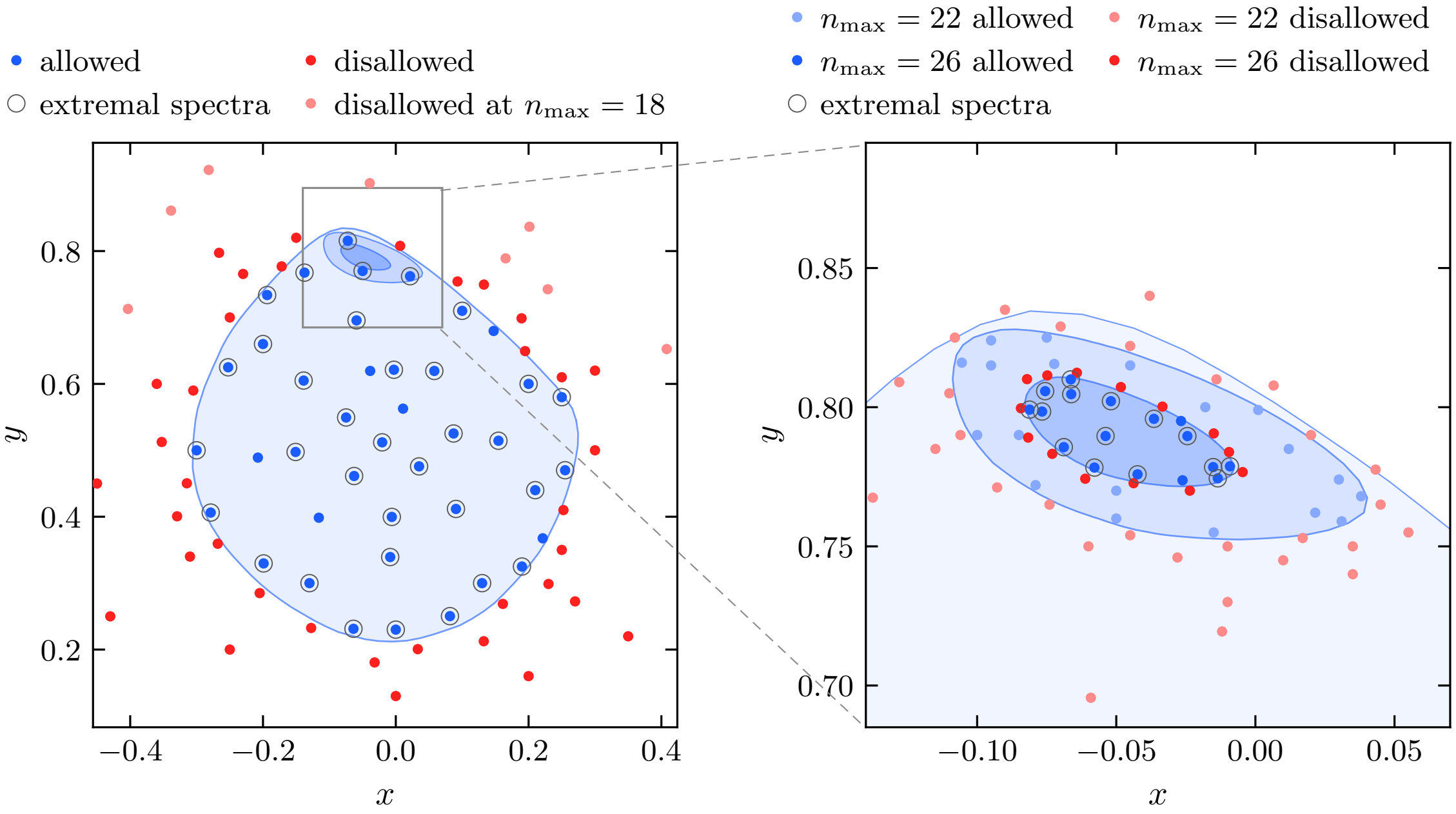

\begin{figure}[t]
    \centering
    \begin{tikzpicture}
        \definecolor{sigepsLambda43}{HTML}{5E81B5}
        \definecolor{TsigepsLambda27}{HTML}{E19C24}
        \definecolor{TsigepsLambda35}{HTML}{8FB032}
        \definecolor{TsigepsLambda43}{HTML}{EB6235}
        \definecolor{TsigepsLambda43aggressive}{HTML}{8778B3}
        \definecolor{TsigepsLambda51aggressive}{HTML}{000000}
        \node[inner sep=0pt] at (0.000,0.000) {\includegraphics[width=7.7cm]{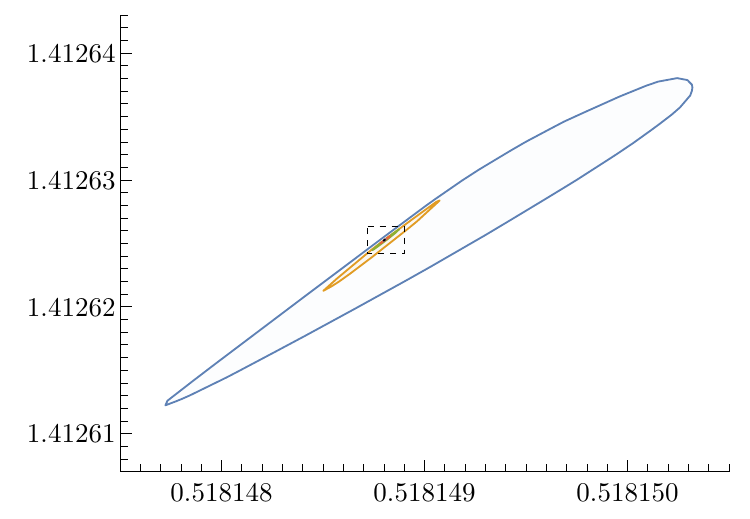}};
        \node[inner sep=0pt] at (7.750,0.293) {\includegraphics[width=7.7cm]{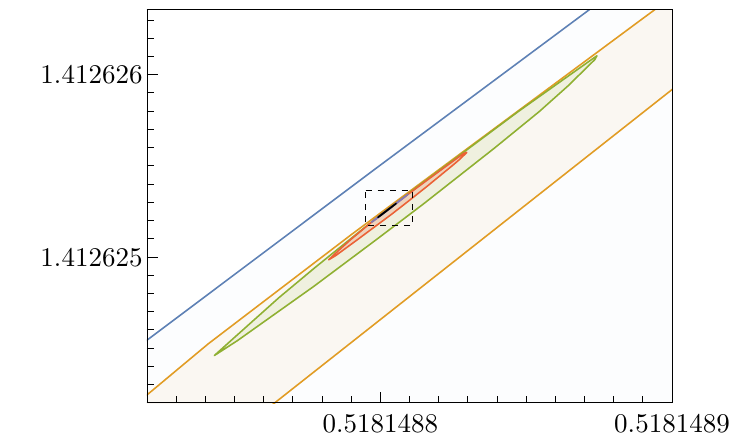}};
        \node[inner sep=0pt] at (7.750,-4.754) {\includegraphics[width=7.7cm]{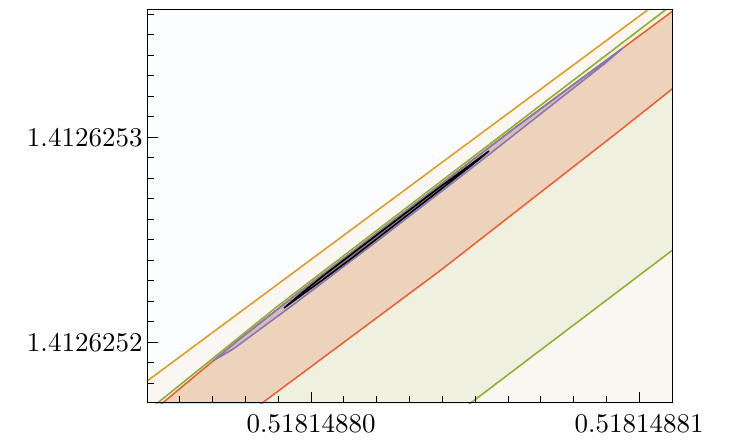}};
        \draw[dotted] (-0.075,0.050) -- (5.409,-1.544);
        \draw[dotted] (-0.075,0.331) -- (5.409,2.499);
        \draw[dotted] (0.300,0.050) -- (5.409,-0.726);
        \draw[dotted] (0.300,0.331) -- (5.409,1.386);
        \draw[dotted] (7.655,0.272) -- (6.732,-2.548);
        \draw[dotted] (7.655,0.632) -- (5.409,-2.548);
        \draw[dotted] (8.134,0.272) -- (9.229,-2.548);
        \draw[dotted] (8.134,0.632) -- (10.799,-2.548);
        \node[anchor=south] at (-2.618,2.599) {$\De_\e$};
        \node[anchor=west] at (3.734,-2.191) {$\De_\s$};
        \filldraw[draw=sigepsLambda43, fill=sigepsLambda43!8, line width=0.7pt] (-2.018,-3.369) rectangle (-1.418,-3.169);
        \node[anchor=west] at (-1.268,-3.269) {\footnotesize $\s\e$, $\Lambda=43$};
        \filldraw[draw=TsigepsLambda27, fill=TsigepsLambda27!8, line width=0.7pt] (-2.018,-3.889) rectangle (-1.418,-3.689);
        \node[anchor=west] at (-1.268,-3.789) {\footnotesize $T\s\e$, $\Lambda=27$};
        \filldraw[draw=TsigepsLambda35, fill=TsigepsLambda35!10, line width=0.7pt] (-2.018,-4.409) rectangle (-1.418,-4.210);
        \node[anchor=west] at (-1.268,-4.309) {\footnotesize $T\s\e$, $\Lambda=35$};
        \filldraw[draw=TsigepsLambda43, fill=TsigepsLambda43!20, line width=0.7pt] (-2.018,-4.929) rectangle (-1.418,-4.729);
        \node[anchor=west] at (-1.268,-4.829) {\footnotesize $T\s\e$, $\Lambda=43$};
        \filldraw[draw=TsigepsLambda43aggressive, fill=TsigepsLambda43aggressive!25, line width=0.7pt] (-2.018,-5.449) rectangle (-1.418,-5.250);
        \node[anchor=west] at (-1.268,-5.349) {\footnotesize $T\s\e$, $\Lambda=43$, aggressive};
        \filldraw[draw=TsigepsLambda51aggressive, fill=TsigepsLambda51aggressive!35, line width=0.7pt] (-2.018,-5.970) rectangle (-1.418,-5.770);
        \node[anchor=west] at (-1.268,-5.870) {\footnotesize $T\s\e$, $\Lambda=51$, aggressive};
    \end{tikzpicture}
    \caption{Allowed regions in $(\De_\s,\De_\e)$-space. The first four are those of figure~1 of~\cite{Chang:2024whx}: the region determined from the $\s\e$ system at $\Lambda=43$~\cite{Kos:2016ysd}, and the regions determined from the $T\s\e$ system at $\Lambda=27,35,43$ with conservative assumptions. The last two are the regions determined from the $T\s\e$ system with aggressive assumptions at $\Lambda=43$ and $\Lambda=51$. Each panel zooms in on the dashed rectangle of the previous one. As in~\cite{Chang:2024whx}, each region is the convex hull of the allowed points, which is slightly smaller than the estimated islands of figure~\ref{fig:islands-affine}.}
    \label{fig:islands-physical}
\end{figure}

In figure~\ref{fig:islands-affine}, we plot them in the affine coordinates $(x,y)$ of~\cite{Chang:2024whx},
\be\label{eq:affinecoords}
\De_\s &= 0.5181488106917789+8.496193518377354\cdot 10^{-8}\, x-5.774118868365222 \cdot 10^{-9}\, y,
\nn\\
\De_\e &= 1.412625302544141+1.061340020903086 \cdot  10^{-6}\, x+4.622272819035116 \cdot 10^{-10}\, y,
\ee
in which they are roughly round. In figure~\ref{fig:islands-physical}, we plot the islands in $(\Delta_\sigma, \Delta_\epsilon)$-space, comparing to the previous islands from \cite{Kos:2016ysd,Chang:2024whx}.

Each allowed point in dimension space comes with a direction $\hat\l$ in OPE space, and with upper and lower bounds on $|\vec\l|$ along that direction (section~\ref{sec:extraction}). Together, these give a cloud of points $(\De_\s,\De_\e,\vec\l)$ in the $7$-dimensional allowed region. For the $n_\text{max}=26$ island with aggressive assumptions, we approximate this cloud by the smallest ellipsoid that contains it. Its semi-axes are
\be
(1.4\times10^{-7},\ 4.8\times10^{-9},\ 3.6\times10^{-9},\ 6.2\times10^{-10},\ 2.3\times10^{-10},\ 6.0\times10^{-11},\ 8.8\times10^{-12}),
\ee
so the allowed region is a thin needle. Note, however, that unlike in the case of the islands in $(\De_\s,\De_\e)$-space, the cloud of points $(\De_\s,\De_\e,\vec\l)$ is determined only by a sample of allowed points, and the true extent of the allowed region in $(\De_\s,\De_\e,\vec\l)$-space can be larger if our algorithms have a systematic bias.

Table~\ref{tab:ope-island} compares two sizes of this ellipsoid in each OPE direction: its full extent, which includes the variation of the OPE coefficient across the island, and the extent of its slice at fixed $(\De_\s,\De_\e)$. For $\l_{\s\s\e}$, $\l_{\e\e\e}$ and $\l_{TT\e}$, the slice is thinner than the full ellipsoid by a factor of $40$ to $90$. In other words, at fixed external dimensions the allowed region in these directions is small compared to the variation of the OPE coefficients across the island. The same is true of the combination $\l_B+\l_F$, which determines $c_T$ by~\eqref{eq:lambdaBF}. It is not true of $\l_B$ and $\l_F$ separately: the slice is thickest along $\l_B-\l_F$, where its extent is comparable to the variation across the island.\footnote{The thickness of the slice measures how far the points deviate from a linear dependence of $\vec\l$ on $(\De_\s,\De_\e)$. It therefore receives contributions both from the extent of the allowed region in OPE space at fixed dimensions, and from any curvature of the island.}

As a consequence, one approach to obtaining final error bars for $\l_{\s\s\e}$, $\l_{\e\e\e}$, $\l_{TT\e}$ and $c_T$ could be to compute the OPE data just at the ``tips'' of the island.

\begin{table}[ht]
    \centering
    \begin{tabular}{lllll}
        \toprule
                        & value          & full extent          & at fixed $(\De_\s,\De_\e)$ & ratio \\
        \midrule
        $\l_B$          & $1.0136335720$ & $3.9\times10^{-9}$   & $2.8\times10^{-9}$         & $1.4$ \\
        $\l_F$          & $0.0142189793$ & $7.3\times10^{-9}$   & $2.8\times10^{-9}$         & $2.7$ \\
        $\l_{\s\s\e}$   & $1.051853740$  & $2.0\times10^{-8}$   & $2.1\times10^{-10}$        & $93$  \\
        $\l_{\e\e\e}$   & $1.532443035$  & $1.0\times10^{-7}$   & $2.3\times10^{-9}$         & $43$  \\
        $\l_{TT\e}$     & $0.953315104$  & $7.4\times10^{-8}$   & $1.0\times10^{-9}$         & $71$  \\
        \midrule
        $c_T/c_B$       & $0.9465386759$ & $7.6\times10^{-9}$   & $2.9\times10^{-10}$        & $26$  \\
        $n_B$           & $0.9334445660$ & $1.4\times10^{-8}$   & $2.5\times10^{-9}$         & $5.5$ \\
        $n_F$           & $0.0130941095$ & $6.6\times10^{-9}$   & $2.5\times10^{-9}$         & $2.6$ \\
        \bottomrule
    \end{tabular}
    \caption{Sizes, in each OPE direction, of the smallest ellipsoid that contains the allowed points $(\De_\s,\De_\e,\vec\l)$ of the $n_\text{max}=26$ island with aggressive assumptions. ``Full extent'' is half of the extent of the ellipsoid in that direction, and ``at fixed $(\De_\s,\De_\e)$'' is half of the extent of its slice at fixed external dimensions. The last three rows follow from the first two by linearizing~\eqref{eq:lambdaBF}.}
    \label{tab:ope-island}
\end{table}

\subsection{Extremal spectra}

\begin{figure}[t]
    \centering
    \includegraphics{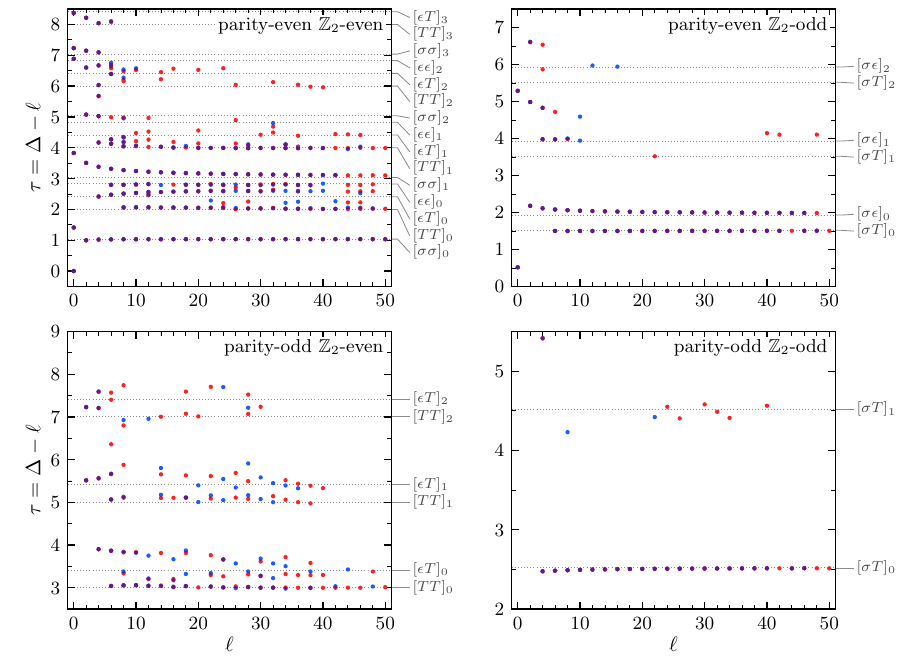}
    \caption{Twist $\tau=\De-\ell$ versus spin $\ell$ of the even-spin operators in the extremal spectra with conservative assumptions at $n_\text{max}=22$ (blue) and $n_\text{max}=26$ (red), in the four sectors of space parity and $\Z_2$ charge. Where an $n_\text{max}=22$ point and an $n_\text{max}=26$ point overlap, the overlap is drawn in dark purple, so operators present in both datasets appear purple. Dotted lines mark the twists of the mean-field double-twist families $[\cO_1\cO_2]_n$ with $\cO_1,\cO_2\in\{\s,\e,T\}$, labeled on the right. The twist range of each panel is set by the operators with $\ell>10$; higher-twist operators at low spin lie outside it and are shown in figure~\ref{fig:spec-22vs26-lowspin}. Operators $1,\s,\e,T$ have been manually added to these plots, even though they do not appear as zeros of the extremal functionals.}\label{fig:spec-22vs26-even}
\end{figure}

\begin{figure}[t]
    \centering
    \includegraphics{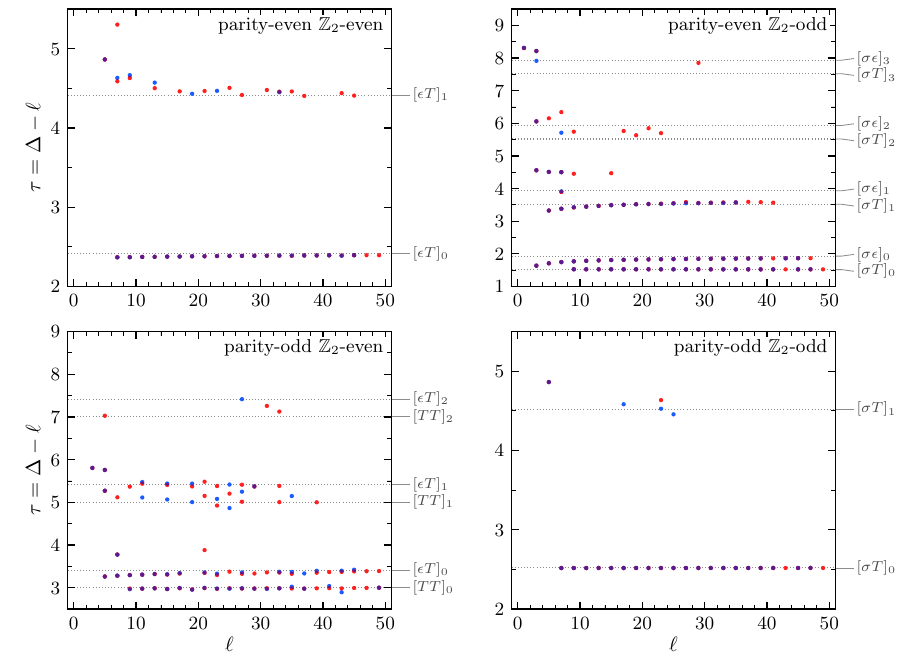}
    \caption{Same as figure~\ref{fig:spec-22vs26-even}, for the odd-spin operators. Higher-twist operators at low spin are shown in figure~\ref{fig:spec-22vs26-lowspin}.}\label{fig:spec-22vs26-odd}
\end{figure}

\begin{figure}[t]
    \centering
    \includegraphics{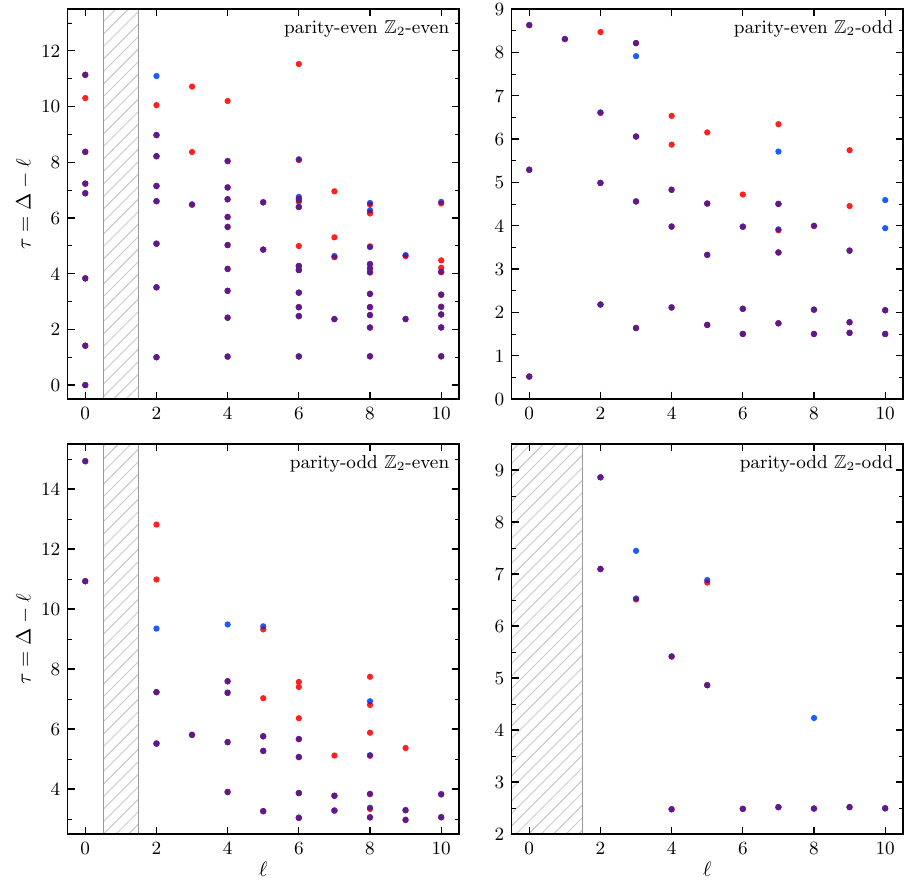}
    \caption{The spectra of figures~\ref{fig:spec-22vs26-even} and~\ref{fig:spec-22vs26-odd} restricted to spins $\ell\leq10$, with even and odd spins shown together, over the full range of twists of the operators found at these spins. Colors are as in figure~\ref{fig:spec-22vs26-even}; the double-twist lines are not shown. The grayed-out areas cover the exchange channels that do not appear in our system due to selection rules.}\label{fig:spec-22vs26-lowspin}
\end{figure}

\begin{figure}[t]
    \centering
    \includegraphics{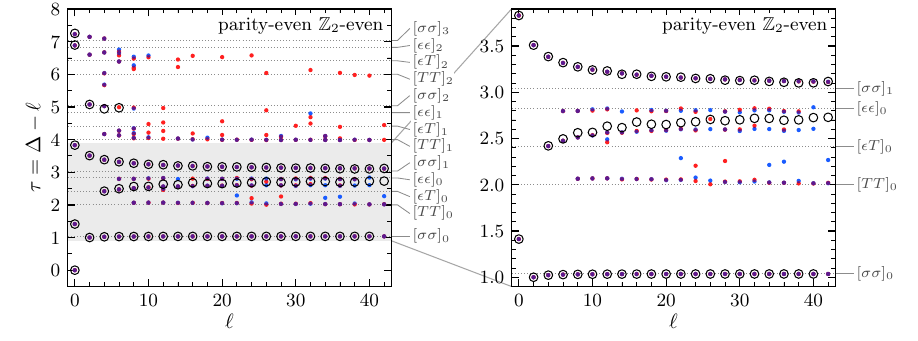}
    \caption{Comparison of the even-spin \(\mathbb{Z}_2\)-even spectra of figure~\ref{fig:spec-22vs26-even} with the spectrum extracted in~\cite{Simmons-Duffin:2016wlq} from the $\s,\e$ system (black rings), including $1$, $\s$, $\e$, $T$. The latter contains only parity-even operators, so only the parity-even sectors are shown. The left panel is restricted to the spins and twists covered by the operators of~\cite{Simmons-Duffin:2016wlq}. The right panel shows an inset to make clear the differences. Colors and double-twist lines are as in figure~\ref{fig:spec-22vs26-even}.}\label{fig:sigeps-even}
\end{figure}

\begin{figure}[t]
    \centering
    \includegraphics{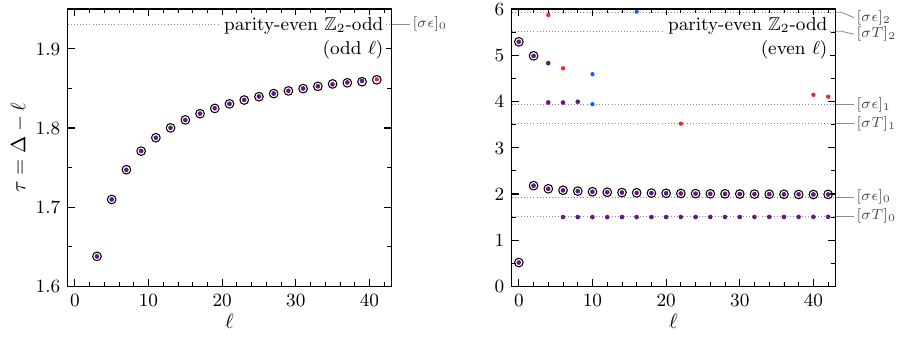}
    \caption{Same as figure~\ref{fig:sigeps-even} for the \(\mathbb{Z}_2\)-odd operators. Only the parity-even sector is shown. The left panel shows operators with even spin and the right shows those with odd spin.}
\label{fig:sigeps-odd}
\end{figure}

\begin{figure}[t]
    \centering
    \includegraphics{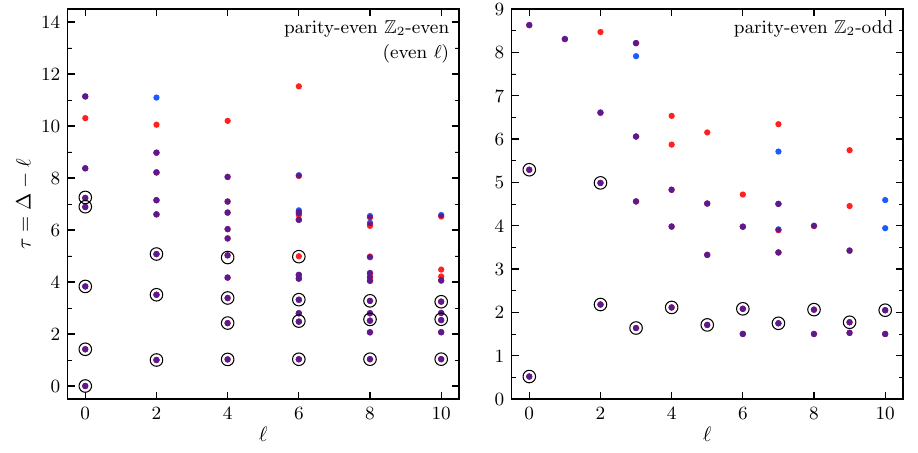}
    \caption{Comparison of the low-spin spectra of figure~\ref{fig:spec-22vs26-lowspin} with the operators of~\cite{Simmons-Duffin:2016wlq} (black rings), as in figures~\ref{fig:sigeps-even} and~\ref{fig:sigeps-odd}. The $\Z_2$-even panel shows only even spins, since the $\s,\e$ system has no odd-spin $\Z_2$-even operators; the $\Z_2$-odd panel shows all spins $\ell\leq10$. The twist range covers all of our operators and those of~\cite{Simmons-Duffin:2016wlq} at these spins; the double-twist lines are not shown.}
\label{fig:sigeps-lowspin}
\end{figure}

\subsubsection{\(n_\text{max}=22\) vs \(n_\text{max}=26\)}
We plot the extremal spectra for $n_\text{max}=22$ and $n_\text{max}=26$ with conservative assumptions, constructed as described in section~\ref{sec:extraction}, in figures~\ref{fig:spec-22vs26-even},~\ref{fig:spec-22vs26-odd}, and~\ref{fig:spec-22vs26-lowspin}. Figures~\ref{fig:sigeps-even},~\ref{fig:sigeps-odd} and~\ref{fig:sigeps-lowspin} show the comparison of our extremal spectra to the stable operators identified in~\cite{Simmons-Duffin:2016wlq}. In appendix~\ref{app:spectrum-tables} we give tables of operator dimensions up to spin 10.

Let us make some comments about why we focus on conservative assumptions in this section. Because the gaps in the aggressive assumptions are so close to the expected positions of the operators, spectra computed with aggressive assumptions are often subject to the ``sharing effect'' \cite{Simmons-Duffin:2016wlq,Liu:2020tpf,Reehorst:2021hmp}. The sharing effect is when the extremal functional develops a (single) zero at the imposed gap, which looks like a ``fake'' operator at the gap. This fake operator contributes similarly to the physical operator in the crossing equation, and consequently, the physical operator's OPE coefficient and dimension can be shifted. For example, with aggressive assumptions, we find that the leading parity-odd scalar's dimension shifts by $\sim 0.007$, because it is close to the assumed gap in that sector. Meanwhile, the statistical uncertainty for that dimension in the conservative spectra is $10^{-5}$. By contrast, the extremal spectra from conservative assumptions only occasionally suffer from the sharing effect in the leading parity-even $\Z_2$-even Regge trajectory, and we mitigate this effect using the clustering algorithm and by hand-removing clusters at the gap.

In broad generality, the results between \(n_\text{max}=22\) and 26 are very consistent with each other, especially at lower spins and lower twists, consistent with what we would expect for convergence at the infinite-derivative-order limit.

Starting with figures~\ref{fig:spec-22vs26-even} and~\ref{fig:spec-22vs26-odd} we see that the operator spectra match the leading double-twist accumulation point behavior expected via lightcone bootstrap constraints~\cite{Fitzpatrick:2012yx,Komargodski:2012ek}, denoted by the dotted lines. Our spectra show what appear to be trajectories for the following families: \([\sigma\sigma]_0\) and \([\sigma\sigma]_1\); \([TT]_0\) and \([TT]_1\); \([\epsilon T]_0\); \([\epsilon\epsilon]_0\); \([\sigma T]_0\) and (for odd spin) \([\sigma T]_1\); and \([\sigma\epsilon]_0\). For \(n_\text{max}=26\) subleading families such as \([\epsilon T]_1\) show signs of being better resolved.

In figure~\ref{fig:spec-22vs26-lowspin} we focus on the low-spin spectra. These operators are in general quite stable between our two values of \(n_\text{max}\), even up to fairly high twist. Note that the parity-even \(\mathbb{Z}_2\)-even spin-1, parity-odd \(\mathbb{Z}_2\)-even spin-1, and parity-odd \(\mathbb{Z}_2\)-odd spin-0 and spin-1 channels are not accessible through the OPEs of our external operators due to selection rules, so the absence of operators there is not a prediction of the true 3d Ising CFT spectrum. Of note are the large gaps in the lowest-spin parity-odd channels, far above unitarity. 
\subsubsection{Comparison with $\s\e$ data and failures of extremal spectra}
\label{sec:extremal-failures}

We now compare our results to the results of~\cite{Simmons-Duffin:2016wlq} in figures~\ref{fig:sigeps-even},~\ref{fig:sigeps-odd}, and~\ref{fig:sigeps-lowspin}. In~\cite{Simmons-Duffin:2016wlq}, extremal spectra were obtained from the system of crossing equations involving all $\s,\e$ correlators, and were analyzed in a way broadly similar to the present paper.

As seen from the figures, there is generally an excellent agreement between our results and those of~\cite{Simmons-Duffin:2016wlq}, except for a particular trajectory of states just above $\tau\approx 2.5$ in figure~\ref{fig:sigeps-even}. In~\cite{Simmons-Duffin:2016wlq}, this trajectory was identified as the double-twist family $[\e\e]_0$. In our results, we can see a different $[\e\e]_0$ family (at approximately constant $\tau\approx 2.8$), and the trajectory of~\cite{Simmons-Duffin:2016wlq} appears to interpolate between it and another lower-twist trajectory.

This discrepancy presents a problem for the extremal functional method~\cite{El-Showk:2012vjm}: the data shows that it cannot be correct in both the $T\s\e$ and the $\s\e$ systems.\footnote{A possible way out is that the two systems are discovering two different subsets of the spectrum, and one should take the union of the two spectra. However, we believe this is unlikely: the $\s\e$ system is a strict subset of the $T\s\e$ system, and so the latter should be sensitive to more, not to different, states.} It is therefore worthwhile to take a step back and consider the theoretical status of the extremal functional method.

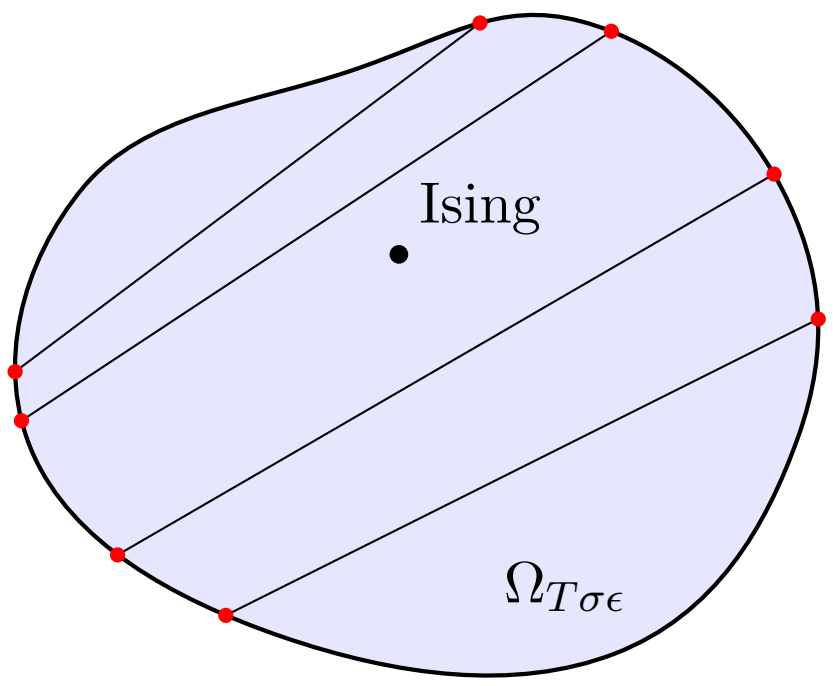
\begin{figure}[ht]
    \centering
    \begin{tikzpicture}[scale=1.1]
        \draw[name path=boundary, thick, fill=blue!10]
        plot [smooth cycle, tension=0.7] coordinates {
                (0,1.6) (1.4,1.9) (2.6,0.9) (2.7,-0.6) (1.6,-1.9) (-0.4,-1.8) (-1.9,-0.7) (-1.6,0.9)
            };
        \node at (1.3,-1.5) {$\O_{T\s\e}$};

        \path[name path=line1] (-4,-3.3) -- (4,0.7);
        \path[name path=line2] (-4,-2.82) -- (4,1.82);
        \path[name path=line3] (-4,-1.84) -- (4,3.44);
        \path[name path=line4] (-4,-1.7) -- (4,4.3);

        \path[name intersections={of=boundary and line1, by={p1a,p1b}}];
        \path[name intersections={of=boundary and line2, by={p2a,p2b}}];
        \path[name intersections={of=boundary and line3, by={p3a,p3b}}];
        \path[name intersections={of=boundary and line4, by={p4a,p4b}}];

        \draw (p1a) -- (p1b);
        \draw (p2a) -- (p2b);
        \draw (p3a) -- (p3b);
        \draw (p4a) -- (p4b);

        \foreach \p in {p1a,p1b,p2a,p2b,p3a,p3b,p4a,p4b}{
                \fill[red] (\p) circle (1.3pt);
            }

        \fill (0.3,0.5) circle (1.6pt) node[above right] {Ising};
    \end{tikzpicture}
    \caption{Schematic picture of the allowed region $\O_{T\s\e}$. Each line represents a one-parameter family of crossing problems along which $c_T$ is extremized; the two dots on each line mark the extremal solutions obtained at its endpoints on $\ptl\O_{T\s\e}$. The 3d Ising CFT sits at a generic interior point.}
    \label{fig:parameter-space-schematic}
\end{figure}

A numerical bootstrap setup such as ours defines an allowed region $\O$ in some parameter space. For instance, our parameter space is 7-dimensional and has the coordinates $(\De_\s,\De_\e, \l_{\s\s\e},\l_{\e\e\e},\l_{TT\e},n_F,n_B)$, and we will denote the allowed region in this space that contains the 3d Ising CFT by $\O_{T\s\e}$. We obtain our extremal spectra by maximizing or minimizing $c_T/c_B=n_F+n_B$ along a sample of lines passing through $\O_{T\s\e}$, thereby obtaining samples of solutions to crossing on the boundary $\ptl \O_{T\s\e}$, see figure~\ref{fig:parameter-space-schematic}. Of course, we would like to be able to do this at $n_\text{max}=\oo$, i.e.\ incorporating the full set of crossing constraints coming from our system of correlators involving $T,\s,\e$. In practice, we have to work at finite $n_\text{max}$ and our data is only an approximation of the true boundary points of $\O_{T\s\e}$.

The true 3d Ising CFT is in the interior of the allowed region $\O_{T\s\e}$. There may be many other solutions to $T\s\e$ crossing that share the true CFT's values of the parameters
$(\De_\s,\De_\e, \l_{\s\s\e},\l_{\e\e\e},\l_{TT\e},n_F,n_B)$, and there certainly are infinitely many solutions corresponding to other points of $\O_{T\s\e}$. We don't know the properties of these solutions. It may very well be that there are solutions with continuous spectrum, or solutions where each true Ising operator is split into multiple nearby operators; these possibilities are likely because the set of solutions is closed under taking convex linear combinations at the same point in the parameter space. In this sense, we expect that both the true Ising solution and the extremal solutions are quite special in the space of all solutions.

The main assumption (referred to as ``the extremal spectrum assumption'' below) of the extremal functional method is that the extremal solutions are representative, in some sense, of the solutions in $\O_{T\s\e}$ that have relatively sparse discrete spectra. In particular, it is hoped that the features shared by all of the extremal solutions are also present in the true 3d Ising CFT spectrum. 

Historically, this was not necessarily seen as a non-trivial assumption. For a period of time, it was believed that the 3d Ising CFT may sit exactly at the boundary of $\O_{T\s\e}$, or in fact that $\O_{T\s\e}$ may itself consist of a single solution---the 3d Ising CFT (often formulated as ``the island may shrink to a point'' as $n_\text{max}\to \oo$).\footnote{Here $T\s\e$ is used as an example; these expectations were not special to the $T\s\e$ system.} In this case, the extremal spectrum assumption would be true tautologically~\cite{El-Showk:2012vjm}. However, the modern view is that allowed regions such as $\O_{T\s\e}$ have non-empty interiors that host true CFTs such as the 3d Ising CFT~\cite{Hercek:2026existence}. Therefore, the extremal spectrum assumption should be seen as non-trivial.

If the extremal spectrum assumption holds, we would expect the solutions at the boundary of $\O_{\s\e}$, i.e.\ of the allowed parameter space for the system of correlators involving only the $\s$ and $\e$ operators, to also be representative of the 3d Ising CFT spectrum. Therefore, we should see a reasonable degree of agreement between the extremal spectra obtained in this paper and those obtained in~\cite{Simmons-Duffin:2016wlq} for the $\s\e$ system.

As explained above, we do not see such an agreement. Importantly, a closer look at the data shows that the discrepancies between the extremal spectra obtained from the $T\s\e$ system and the $\s\e$ system are significantly larger than the statistical uncertainties found in any one system. For example, in the $\Z_2$-even, parity-even, spin $\ell=8$ sector, the $T\sigma\epsilon$ system includes operators with dimensions $10.511860(13)$ and $10.798203(24)$, while the $\sigma\epsilon$ system includes a single operator with dimension $10.562(12)$. Therefore, it is not generally true that the stable features of extremal solutions are representative of true physical spectra, and the extremal spectrum assumption fails.

However, we also know that the extremal functional method in some cases does produce correct estimates for the scaling dimensions of local operators. For instance,~\cite{Reehorst:2021hmp} verified some extremal functional method predictions of~\cite{Simmons-Duffin:2016wlq} using more rigorous methods and found general agreement (some issues were noted, see~\cite{Reehorst:2021hmp} for details; they did not analyze the $[\e\e]_0$ states for which we found a disagreement here). Other states match well with fuzzy sphere computations, see section~\ref{sec:results-other-comparison} and appendix \ref{app:pert-compare}. Finally, we see no disagreement between the $T\s\e$ and $\s\e$ extremal spectra for the majority of the reported states.

What are we to make of this conflicting evidence? We offer the following conjectural resolution. Based on experience with cases when the extremal functionals can be constructed analytically~\cite{Mazac:2016qev,Mazac:2018mdx,Mazac:2018ycv,Ghosh:2023polyakov,Caron-Huot:2020adz}, it seems reasonable to expect that the extremal solutions at the boundaries of allowed regions such as $\O_{T\s\e}$ have (asymptotically at large spin) purely double-twist spectra corresponding to those of the external operators in the system of crossing equations. At the same time, the low-dimension part of the spectrum appears to be more constrained by crossing and therefore is more stable over $\O_{T\s\e}$. The extremal solutions then provide an interpolation between the relatively constrained low-dimension spectrum at low spin and the double-twist spectrum of external operators at large spin. As supporting evidence, the extremal spectrum $[\e\e]_0$ trajectory of~\cite{Simmons-Duffin:2016wlq} was analytically reproduced in that work using the lightcone bootstrap. Some states will be described well by this double-twist picture, and one may expect good accuracy for them from the extremal functional method insofar as the crossing equations have the necessary external operators.

On the other hand, some states are expected to be genuinely multi-twist (or lack a description in terms of constituents altogether), in the sense that the double-twist approximation to their anomalous dimension is not expected to be accurate, see~\cite{Harris:2024nmr,Kravchuk:2024nbody,Fardelli:2025largespin,Henriksson:2023cnh}. This appears to be the case for the $[\e\e]_0$ trajectory, which passes through the region of the spectrum that contains the quadruple-twist $[\s\s\s\s]_0$ operators. By contrast, trajectories such as $[\s\s]_0$ and $[\s\s]_1$ pass through the regions that are expected to be free of higher-twist states and so are more reliably identified by the extremal functional method, see figure~\ref{fig:sigeps-even}.

\begin{table}[t]
\centering\small
\begin{tabular}{llllll}
\hline
$\ell$ & $\mathbb{Z}_2$ & $P$ & \multicolumn{3}{c}{$\Delta$} \\
\hline
 & & & fuzzy sphere \cite{Fardelli:2026zas} & fuzzy sphere \cite{Zhou:2026ugg} & \(n_\text{max}=26\) \\
\hline
$0$ & $+$ & $-$ & ---          & $11.0(4)$ & $10.926226(11)$ \\
$0$ & $+$ & $-$ & ---          & $13.3(6)$ & $14.9192(20)$ \\
$2$ & $+$ & $-$ & $7.41(18)$   & $7.4(2)$  & $7.51366955(53)$ \\
$4$ & $+$ & $-$ & $8.04(2)$    & ---       & $7.90085343(91)$ \\
$4$ & $-$ & $-$ & $6.53(5)$    & ---       & $6.475319269(53)$ \\
$6$ & $-$ & $+$ & $7.73(5)$    & ---       & $7.5018355(19)$ \\
$2$ & $-$ & $-$ & ---          & $9.1(2)$  & $9.09578(37)$ \\
\hline
\end{tabular}
\caption{Comparison of selected operator scaling dimensions between this work and other works. We use the conservative gap assumptions.}
\label{tab:fuzzy-sphere-dimensions}
\end{table}

\begin{table}[t]
\centering\small
\begin{tabular}{llrllll}
\hline
 & $\Delta$ & structure & this work & five-point (a) & five-point (b) & EEC positivity \\
\hline
$\langle TT\epsilon\rangle$          & $1.4126$    & $-\tfrac{16\Delta_\epsilon}{2+\Delta_\epsilon}\,\SPE$ & $0.953315104(55)$ & $0.962(8)$   & ---          & --- \\
$\langle T\epsilon C_4\rangle$      & $5.0226$    & $\TSO{4}$ & $0.2347136652(92)$         & $0.2371(60)$ & $0.2310(75)$ & $[0.110,\,0.243]$ \\
$\langle T\epsilon S_6\rangle$      & $7.0285$    & $\TSO{6}$ & $0.055757585(20)$          & $0.0477(19)$ & $0.0456(19)$ & $\le 0.058$ \\
$\langle T\epsilon S_8\rangle$        & $9.0310$    & $\TSO{8}$ & $0.01376365(68)$           & ---          & ---          & $\le 0.0148$ \\
$\langle TT\epsilon'\rangle$        & $3.8296$    & $\SPE$    & $-15.3293614(39)$          & $-16.92(42)$ & $-16.40(53)$ & --- \\
$\langle T\sigma \Sigma_2\rangle$   & $4.1803$    & $\TSO{2}$ & $1.24508555(17)$           & $1.198(29)$  & ---          & --- \\
$\langle T\sigma \Sigma_3\rangle$   & $4.6380$    & $\TSO{3}$ & $0.664018305(10)$          & $0.660(41)$  & ---          & --- \\
\hline
\end{tabular}
\caption{Comparison of selected OPE coefficients (really, three-point functions) between this work and other works. Operator names are chosen to match~\cite{Poland:2025ide} and are also shown in table~\ref{tab:lowestdim}. Operator dimensions $\De$ are rounded in this table for readability. See main text for tensor structure details. The different five-point bootstrap columns are labeled by (a) and (b) to denote separate results within the same work~\cite{Poland:2025ide}: for (a) $\langle T\epsilon T\rangle$ was independently determined, and for (b) it was fixed to the known four-point bootstrap result. Note that the EEC positivity bounds are one- or two-sided bounds on the true values~\cite{Mecaj:2026kji}.}
\label{tab:ope-comparison}
\end{table}
\subsubsection{Comparison with other numerics}
\label{sec:results-other-comparison}

Given the discussion of the prior section, we're unable to provide a complete accounting of the systematic errors inherent in the extremal functional method. However, it's still meaningful to compare our data with those of other independent methods. The full exhaustive datasets are available on Zenodo at \href{https://doi.org/10.5281/zenodo.25297979}{doi:10.5281/zenodo.25297979}; the error reported is strictly statistical across our samples. The scaling dimensions of all operators with spin \(\ell\leq 10\) in our three datasets are reproduced in tables~\ref{tab:spectrum-Peven_Zeven},~\ref{tab:spectrum-Peven_Zodd},~\ref{tab:spectrum-Podd_Zeven}, and~\ref{tab:spectrum-Podd_Zodd} in appendix~\ref{app:spectrum-tables}. The appendix also includes scaling dimensions and OPE coefficients of select leading operators reproduced in table~\ref{tab:lowestdim}. The bootstrap data in tables~\ref{tab:fuzzy-sphere-dimensions},~\ref{tab:ope-comparison}, and~\ref{tab:lowestdim} is taken from our $n_\text{max}=26$ computations with conservative assumptions, and the reported errors are statistical errors from those spectra. The exceptions are $\De_\s$, $\De_\e$, and the OPE coefficients among $\s$, $\e$, and $T$, which are the values and errors of table~\ref{tab:mainresults}, obtained with aggressive assumptions.

To avoid ambiguity in convention, OPE coefficients are presented as a product with the associated tensor structure (i.e., the full three-point function excluding the kinematic prefactor). Structures written as \(|j_{12},j_{123}\rangle\) are in the \(\SO(3)_r\) basis. For convenience, in the scalar-scalar case we give them in terms of the familiar tensor invariants used elsewhere in the literature \cite{Costa:2011mg}:
\begin{equation}
|0,\ell\rangle = \sqrt{2^{-\ell}\binom{2\ell}{\ell}} V_{3,12}^\ell.
\end{equation}
Structures written in \texttt{\textbackslash texttt} are the conserved structures defined in the ancillary file 
\break\texttt{three\_point\_structures.m} of~\cite{Chang:2024whx}, with abbreviated names for space reasons. The letters indicate the operators as the stress tensor \texttt{T}, the scalar \texttt{s}, or the generic exchanged operator \texttt{O}; the superscript \(\pm\) indicates parity \(P\); and the subscripts indicate \texttt{O}'s spin and the structure's multiplicity index where relevant. As an example, \(\mathtt{TTO}_{4,2}^+\) corresponds to \texttt{GenericParityEven2} with \texttt{j=4}. The full correspondence is in table~\ref{tab:structure-names}.

\begin{table}[t]
\centering
\begin{tabular}{ll@{}p{3em}@{}ll}
\cline{1-2}\cline{4-5}
shorthand & \texttt{three\_point\_structures.m} & & shorthand & \texttt{three\_point\_structures.m} \\
\cline{1-2}\cline{4-5}
$\mathtt{TsO}^{+}_{\ell}$ & \texttt{TSOParityEven} & & $\mathtt{TsO}^{-}_{\ell}$ & \texttt{TSOParityOdd} \\
$\mathtt{TTO}^{+}_{0}$ & \texttt{ScalarParityEven} & & $\mathtt{TTO}^{-}_{0}$ & \texttt{ScalarParityOdd} \\
$\mathtt{TTO}^{+}_{2}$ & \texttt{Spin2ParityEven} & & $\mathtt{TTO}^{-}_{2}$ & \texttt{Spin2ParityOdd} \\
$\mathtt{TTO}^{+}_{\ell,1}$ & \texttt{GenericParityEven1} & & $\mathtt{TTO}^{-}_{\ell}$ & \texttt{GenericParityOdd} \\
\cline{4-5}
$\mathtt{TTO}^{+}_{\ell,2}$ & \texttt{GenericParityEven2} & & & \\
$\mathtt{TTT}_{B}$ & \texttt{StressTensorB} & & & \\
$\mathtt{TTT}_{F}$ & \texttt{StressTensorF} & & & \\
\cline{1-2}
\end{tabular}
\caption{The correspondence between the shorthand tensor structure labels used in this paper and the names that appear with their definitions in \texttt{three\_point\_structures.m}.}
\label{tab:structure-names}
\end{table}

In tables~\ref{tab:fuzzy-sphere-dimensions} and~\ref{tab:ope-comparison} we present a selection of new results comparing determinations of scaling dimensions and OPE coefficients between this work and other works using other methods. While we previously bounded the scaling dimension of the leading parity-odd \(\mathbb{Z}_2\)-even scalar to \(10.8790 \leq\Delta_-\leq10.9293\) with the assumption that the next-to-leading scalar had \(\Delta_-' > 11.5\)~\cite{Chang:2024whx}, in this work we are able to provide a compatible determination without that (mild) assumption. Our determination of 10.926226(11) is very close to the prior upper bound, and remains consistent with the fuzzy sphere determination~\cite{Zhou:2026ugg}. However, our next-to-leading parity-odd scalar has dimension \(14.9192(20)\), much higher than that found by~\cite{Zhou:2026ugg}. We do not expect the gap between the first and second operator to be so large in this sector, so we expect the operator at dimension $\sim 14.9$ represents ``sharing'' of multiple physical states in this region of the spectrum.

The leading parity-odd \(\mathbb{Z}_2\)-even spin-2 operator seen by both~\cite{Fardelli:2026zas,Zhou:2026ugg} is consistent with our result of \(\sim 7.51\) within their uncertainties. There is tension for two operators: the parity-odd \(\mathbb{Z}_2\)-even spin-4 operator, where our scaling dimension of \(\sim 7.90\) is lower than \(8.04(2)\), and the parity-even \(\mathbb{Z}_2\)-odd spin-6 operator, where ours of \(\sim 7.50\) is lower than \(7.73(5)\)~\cite{Fardelli:2026zas}. As can be seen in tables~\ref{tab:spectrum-Podd_Zeven} and~\ref{tab:spectrum-Peven_Zodd}, both of our values are well converged as a function of \(n_\text{max}\), and they are well above the conservative gap assumptions, so it is unlikely that we are seeing derivative order or sharing effect errors. Otherwise, the determinations are fairly consistent.

The OPE coefficients are broadly consistent as well. The largest tension is in comparing with the five-point bootstrap for the \(\langle T\epsilon S_6\rangle\) coefficient, i.e.\ the parity-even \(\mathbb{Z}_2\)-even spin-6 operator \cite{Poland:2025ide}. Our results appear to be close to the upper bounds from EEC positivity.

Beyond the methods compared against already, we compare our results with perturbative $4-\epsilon$ results in appendix~\ref{app:pert-compare}.

\section{Correlator plots}
\label{sec:correlators}

As an application of our spectrum data, we can evaluate the four-point functions of $\s$, $\e$ and $T$ themselves by summing their conformal block decompositions. There are nine non-vanishing families: $\<\s\s\s\s\>$, $\<\e\e\e\e\>$, $\<\s\s\e\e\>$, $\<\e T\e\e\>$, $\<\e T\s\s\>$, $\<TT\e\e\>$, $\<TT\s\s\>$, $\<TTT\e\>$ and $\<TTTT\>$. We present the resulting plotted correlators, with every tensor structure and ordering, on an interactive website \correlatorsite. Here we briefly describe how the plots were computed and show a few examples.

\begin{figure}[t]
    \centering
    \includegraphics{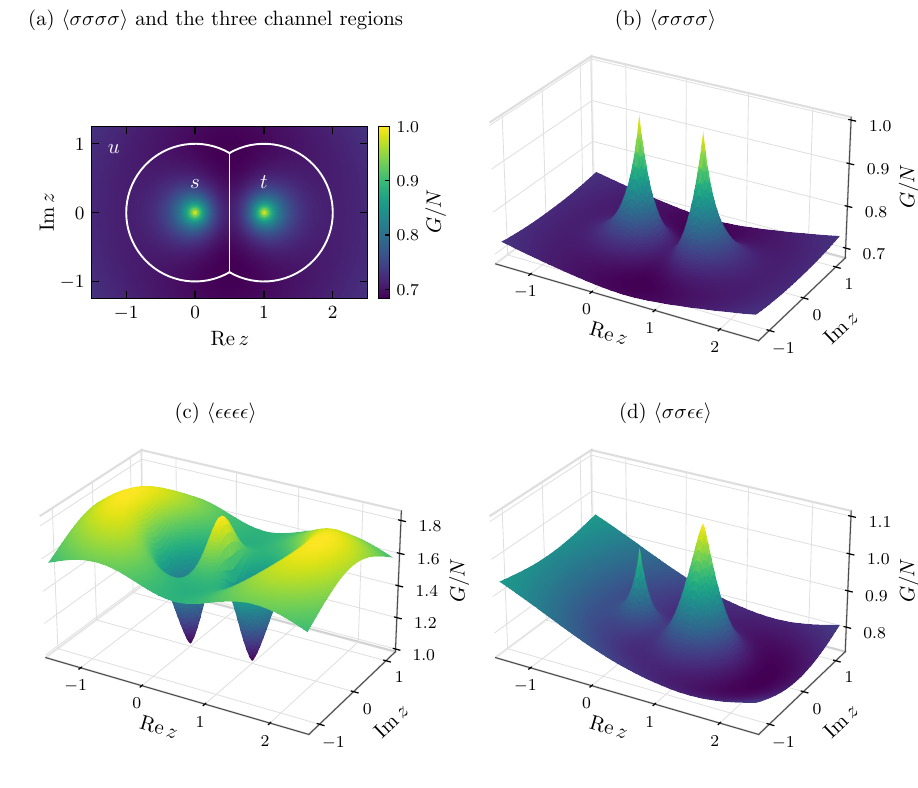}
    \caption{Four-point functions of scalars, divided by the normalizing functions $N$ described in the text. (a) Top view of $\<\s\s\s\s\>$, with the regions in which the $s$-, $t$- and $u$-channel expansions are used. (b) $\<\s\s\s\s\>$ and (c) $\<\e\e\e\e\>$, as ratios to the sum of the three Wick contractions. The minimum of (b) is $0.6827$, at $z=e^{\pm i\pi/3}$. (d) $\<\s(0)\s(z)\e(1)\e(\oo)\>$.}
    \label{fig:correlators-scalars}
\end{figure}

We place the four operators at $0,z,1,\oo$ in a plane, and plot against $\mathrm{Re}\,z$ and $\mathrm{Im}\,z$, following~\cite{Rychkov:2016mrc}. At each $z$ we sum the conformal block expansion in the OPE channel that converges fastest. This is the channel with the smallest $|\rho(w)|$ among $s=(12)(34)$, $t=(14)(23)$ and $u=(13)(24)$, where $\rho(w)=w/(1+\sqrt{1-w})^2$ is the radial coordinate~\cite{Hogervorst:2013sma} and $w=z$, $1-z$ and $1/z$, respectively. The three regions are shown in figure~\ref{fig:correlators-scalars}(a). They meet at $z=e^{\pm i\pi/3}$, where $|\rho|=2-\sqrt3$ takes its largest value, so the expansion converges quickly everywhere.

All the plots use a single extremal spectrum from the $n_\text{max}=26$ dataset with conservative assumptions, at $(\De_\s,\De_\e)=(0.5181488016,1.4126252458)$. Using \texttt{blocks\_3d}~\cite{Erramilli:2020rlr}, we compute the conformal blocks from their expansion in the radial coordinate $r=|\rho|$, to order $r^{24}$ for the scalar correlators and to order $r^{20}$ for the correlators with stress tensors.

For a stress tensor we use a null polarization, $T(x,e)=T_{\mu\nu}(x)e^\mu e^\nu$, where $T$ is the unit-normalized stress tensor of section~\ref{sec:extraction}. We take $e(s)=s_1^2(1,i,0)-s_2^2(1,-i,0)+2s_1s_2(0,0,1)$, where the third direction is normal to the plane of the four points, and the coefficient of $s_1^{2+q}s_2^{2-q}$ is the component of helicity $q$ under rotations about that normal. After taking into account reflection in the plane, the reality of $T$, and the permutations of the points that preserve $z$, a correlator with one, two, three or four stress tensors consists of $3$, $13$, $63$ or $97$ independent real functions of $z$, respectively. The website shows all of them.

The correlators are singular at $z=0,1,\oo$, so we plot $G/N$, where $G$ is the correlator and $N$ is a simple positive function with the same singularities. For four identical scalars, $N$ is the sum of the three Wick contractions, so that $G/N=1$ in a Gaussian theory~\cite{Rychkov:2016mrc}. For $\<\s\s\e\e\>$ we use
\be
N=|z|^{-2\De_\s}\,|1-z|^{-\De_\e}\left(\frac{1+|z|^2+|1-z|^2}{2}\right)^{\De_\e},
\ee
which removes the leading power at each collision. For the correlators with one, two, three and four stress tensors we use, respectively,
\be
N_1&=|z|^{-3}+|1-z|^{-3}+|z(1-z)|^{-3}, & N_2&=|z|^{-6}+|1-z|^{-3}+|z|^{-3},\nn\\
N_3&=|z|^{\De_\e-6}+|1-z|^{\De_\e-6}+|z|^{-3}, & N_4&=1+|z|^{-6}+|1-z|^{-6}.
\ee

\begin{figure}[t]
    \centering
    \includegraphics{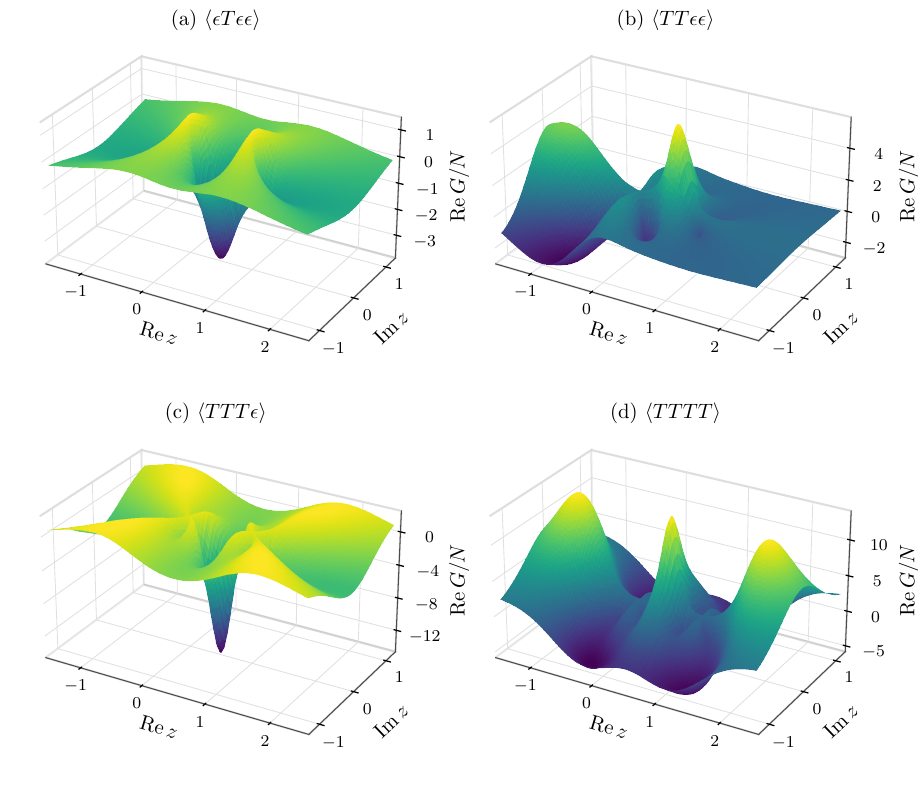}
    \caption{Four-point functions with stress tensors: the real part of the component in which every stress tensor is contracted with the in-plane null vector $e=(1,i,0)$, divided by $N_m$. (a) $\<\e(0)T(z)\e(1)\e(\oo)\>$, (b) $\<T(0)T(z)\e(1)\e(\oo)\>$, (c) $\<T(0)T(z)T(1)\e(\oo)\>$, (d) $\<T(0)T(z)T(1)T(\oo)\>$. At $z=0$ and $z=1$ the limit of such a component depends on the direction of approach.}
    \label{fig:correlators-stress}
\end{figure}

Figure~\ref{fig:correlators-scalars} shows the three scalar correlators, and figure~\ref{fig:correlators-stress} shows one component of a correlator with one, two, three and four stress tensors.

We have checked the results in several ways. Firstly, on the boundary between two regions, the two channel expansions should agree. In units of $N$, they agree to within $1.5\times10^{-5}$ for the correlators with at most two stress tensors, and to within $4\times10^{-4}$ for $\<TTT\e\>$ and $\<TTTT\>$, where the largest differences are near $z=e^{\pm i\pi/3}$. Secondly, the conformal Ward identities relate the flux of $T$ through a sphere to the conformal variations of the operators inside it; they hold to about $10^{-6}$ or better. Finally, surfaces computed from different extremal spectra of the $n_\text{max}=26$ datasets differ by at most $2\times10^{-5}$ for correlators with at most two stress tensors, and by at most $3\times10^{-4}$ for $\<TTT\e\>$ and $\<TTTT\>$.

\section{The EEC}

As another application of our spectrum data, we use them to compute the energy-energy correlator (EEC) \cite{Basham:1978bw} for the 3d Ising CFT. EECs have recently received considerable interest due to their many connections to both formal theory and collider physics (see \cite{Moult:2025nhu} for a review). They are natural observables in collider events that measure the distribution of energy at infinity, and can be written as the matrix elements of the energy flow operator $\cE(\hat n)$,
\be\label{eq:EEC_def}
\<\Psi'|\cE(\hat n_1)\cE(\hat n_2)|\Psi\>.
\ee
Here, the energy flow operator/energy detector $\cE(\hat n)$ (defined below in \eqref{eq:ANEC_def_CFT}) measures the energy flux in the direction $\hat n$ on the celestial sphere $S^1$. In this section, we will compute this observable in the 3d Ising CFT for $|\Psi\>$ and $|\Psi'\>$ given by $|\s\>$, $|\e\>$, or $|T\>$.

\subsection{General properties}\label{sec:eec_general}
In CFTs, we can describe this observable using the light transform, a conformally-invariant integral transform along a null line defined by \cite{Kravchuk:2018htv}
\be
\wL[\cO](X,Z) \equiv \int d\a\, \cO(Z-\a X,-X),
\ee
where we use the embedding-space formalism, and $(X,Z)$ gives the initial point and the direction of the null integral. The energy flow operator $\cE(\hat n)$ is then given by the light transform of the stress tensor placed at spatial infinity,
\be\label{eq:ANEC_def_CFT}
\cE(\hat n) = 2\wL[T](X_{\oo},Z_{\oo}),
\ee
where $X_{\oo}=(0,1,0), Z_{\oo}=(0,0,z)$, and the null vector $z=(1,\hat n)$ gives the direction of the energy detector $\cE(\hat n)$. As a result, the EEC defined in \eqref{eq:EEC_def} depends on the same set of CFT data as the $\<\Psi' TT \Psi\>$ four-point function, and for $\Psi,\Psi'=\s,\e, T$, these are exactly the four-point functions studied in this paper.

Let us enumerate the EECs we would like to compute. First, it is natural to consider the EEC in momentum eigenstates. The energy detector $\cE(\hat n)$ commutes with the momentum generator, and thus the initial and final states must have the same momentum. We will often abuse notation and write
\be
\<\Psi'(p')|\cE(\hat n_1)\cE(\hat n_2)|\Psi(p)\> =(2\pi)^3\de^{(3)}(p-p') \<\Psi'(p)|\cE(\hat n_1)\cE(\hat n_2)|\Psi(p)\>.
\ee
By Lorentz symmetry, the EECs in scalar states created by $\s$ and $\e$ can be written as
\be
\frac{\<\s(p)|\cE(\hat n_1)\cE(\hat n_2)|\s(p)\>}{\<\s(p)|\s(p)\>} &=\p{\frac{Q}{2\pi}}^2 \cF_\s(\z), \nn \\
\frac{\<\e(p)|\cE(\hat n_1)\cE(\hat n_2)|\e(p)\>}{\<\e(p)|\e(p)\>} &= \p{\frac{Q}{2\pi}}^2 \cF_\e(\z),
\ee
where we have set $p=(Q,0)$. We see that the EEC can be described by a function of the Lorentz-invariant cross-ratio $\z$, which is defined by
\be
\z=\frac{1-\hat n_1\.\hat n_2}{2} \in [0,1].
\ee
The endpoint $\z \to 0$ corresponds to the collinear limit where the two detectors approach each other, and the other endpoint $\z \to 1$ corresponds to the back-to-back limit where the two detectors have opposite directions on the celestial sphere.

For the stress tensor state, we will contract $T_{\mu\nu}$ with a polarization tensor $\varepsilon^{\mu\nu}$, which only has components perpendicular to $p=(Q,0)$ due to conservation. There are two independent polarizations, and we will pick $\varepsilon_1 =\frac{\hat x \hat x - \hat y \hat y}{\sqrt{2}}, \varepsilon_2 =\frac{\hat x \hat y + \hat y \hat x}{\sqrt{2}}$. Additionally, we set $\hat n_1 = \cos(\th/2) \hat x + \sin(\th/2) \hat y,~\hat n_2 = \cos(\th/2) \hat x - \sin(\th/2) \hat y $. The advantage of this frame is that the EEC between $|T(p,\varepsilon_1)\>$ and $|T(p,\varepsilon_2)\>$ is zero. Therefore, the stress-tensor state EECs can be written as
\be\label{eq:EEC_Tstate_def}
\frac{\<T(p,\varepsilon_1)|\cE(\hat n_1)\cE(\hat n_2)|T(p,\varepsilon_1)\>}{\<T(p,\varepsilon_1)|T(p,\varepsilon_1)\>} &=\p{\frac{Q}{2\pi}}^2 \cF^{(1)}_T(\z), \nn \\
\frac{\<T(p,\varepsilon_2)|\cE(\hat n_1)\cE(\hat n_2)|T(p,\varepsilon_2)\>}{\<T(p,\varepsilon_2)|T(p,\varepsilon_2)\>} &=\p{\frac{Q}{2\pi}}^2\cF^{(2)}_T(\z).
\ee

Finally, we can also consider the EEC between states created by two different operators. Due to the $\Z_2$ symmetry, the only non-vanishing case is $\e$ and $T$. In fact, only the $|T(p,\varepsilon_1)\>$ state can interfere with $|\e\>$, and we have
\be
\frac{\<\e(p)|\cE(\hat n_1)\cE(\hat n_2)|T(p,\varepsilon_1)\>}{\sqrt{\<\e(p)|\e(p)\>\<T(p,\varepsilon_1)|T(p,\varepsilon_1)\>}} &=\p{\frac{Q}{2\pi}}^2e^{\frac{(\De_\e-1)i\pi}{2}}\cG(\z),
\ee
where we have written the phase factor separately so that $\cG(\z)$ is real.

In summary, the EECs in states created by $\s,\e, T$ are completely encoded in the five functions $\cF_{\s}, \cF_{\e}, \cF_{T}^{(1)}, \cF_T^{(2)}$, and $\cG$. 

For our purposes, it will be convenient to consider the partial wave expansion of the EEC. In 3d, it is simply given by
\be\label{eq:F_partialwave_decomposition}
\cF_{\cO}(\z) = F_{\cO,0} + 2 \sum_{s=1,2,\ldots} F_{\cO,s} \cos(s\th),\quad \cO=\s,\e,
\ee
where $\th = \cos^{-1}(1-2\z)$. For $\cF_{T}^{(1,2)}(\z)$ and $\cG(\z)$, we denote their partial wave coefficients as $F_{T,s}^{(1,2)}$ and $G_s$.

These functions obey Ward identities that follow from the fact that integrating the energy detector over the celestial sphere gives the momentum generator \cite{Hofman:2008ar},
\be
\int D^{d-2}z\, z^{\mu} \cE(z) = P^{\mu}.
\ee
For example, for the EEC in scalar states created by $\s,\e$, the above identity implies
\be
\int_0^{1} \frac{d\z}{\pi\sqrt{\z(1-\z)}}\, \cF_{\s,\e}(\z) = 1,\quad \int_0^{1} \frac{d\z}{\pi\sqrt{\z(1-\z)}}\, (1-2\z)\cF_{\s,\e}(\z) = 0.
\ee
In terms of the partial wave expansion \eqref{eq:F_partialwave_decomposition}, the Ward identities become
\be\label{eq:EEC_Ward_partialwavecoeffs_1}
F_{\s,0} = F_{\e,0} = 1,\qquad F_{\s,1} = F_{\e,1} =0.
\ee
For the functions $\cF_{T}^{(1,2)}(\z)$ and $\cG(\z)$, the constraints from the Ward identities are given by
\be\label{eq:EEC_Ward_partialwavecoeffs_2}
F^{(1)}_{T,0} + F^{(2)}_{T,0} &= 2,\qquad\qquad\qquad F^{(1)}_{T,1} = F^{(2)}_{T,1} =0, \nn \\
 F^{(1)}_{T,2} - F^{(2)}_{T,2} &= 2\frac{n_B-n_F}{n_B+n_F},\qquad F^{(1)}_{T,3} = F^{(2)}_{T,3}, \nn \\
 G_0=G_2&=0,\qquad\qquad\qquad G_1 =  \frac{\sqrt{c_T}\l_{TT\e}12\pi^2\sqrt{6\G(2\De_\e-1)}}{\G(2+\frac{\De_\e}{2})\G(\De_\e + 3)\G(3-\frac{\De_\e}{2})}\equiv \kappa.
\ee

The EEC satisfies additional general constraints that we can check with our data. These constraints include pointwise positivity, which follows from the average null energy condition (ANEC) and commutativity of the ANEC operator \cite{Faulkner:2016mzt, Hartman:2016lgu, Kologlu:2019bco}. Pointwise EEC positivity implies that the five functions we consider must satisfy
\be\label{eq:pointwise_positivity_constraints}
\cF_\s(\z) \geq 0,\quad \begin{pmatrix} \cF_\e(\z) & \cG(\z) & 0 \\ \cG(\z) & \cF^{(1)}_T(\z) & 0 \\ 0 & 0 & \cF_T^{(2)}(\z) \end{pmatrix} \succeq 0.
\ee
Additionally, unitarity implies positivity of individual partial wave coefficients \cite{Fox:1978vw}. For the $\s$ state, this implies $F_{\s,s} \geq 0$ for all $s$. For the $\e$ and $T$ states, positivity of their Gram matrix gives a matrix constraint for every integer $s$,
\be\label{eq:EEC_unitarity_matrix}
M_s\equiv\begin{pmatrix}
F_{\e,s} & G_{s-1} & G_{s+1}\\[2pt]
G_{s-1} & F^{(1)}_{T,s-2}+F^{(2)}_{T,s-2} & F^{(1)}_{T,s}-F^{(2)}_{T,s}\\[2pt]
G_{s+1} & F^{(1)}_{T,s}-F^{(2)}_{T,s} & F^{(1)}_{T,s+2}+F^{(2)}_{T,s+2}
\end{pmatrix}\succeq 0,
\ee
where the partial wave coefficients with negative index are defined by $F_{-s}=F_s$ and $G_{-s}=G_s$. In particular, we have $F_{\e,s}\geq0$ and $F^{(1)}_{T,s}+F^{(2)}_{T,s}\geq0$ for all $s$.

Recently, more general constraints have been considered in \cite{Belin:2026wkc,Mecaj:2026kji}. For example, the event distribution formula of \cite{Belin:2026wkc} implies that for the EEC in a scalar state, one has $F_2 + F_3 \leq 1$. Extending this result to general partial waves and to the system of $\e$ and $T$, we find
\be\label{eq:EEC_event_bound}
F_{\s,s}+F_{\s,s+1}\leq 1\quad (s\geq 1),\qquad
M_s+M_{s-1}\preceq
\begin{pmatrix}
1 & \kappa & \kappa\\[2pt]
\kappa & 2 & 2\frac{n_B-n_F}{n_B+n_F}\\[2pt]
\kappa & 2\frac{n_B-n_F}{n_B+n_F} & 2
\end{pmatrix},
\ee
where $\kappa$ is defined in \eqref{eq:EEC_Ward_partialwavecoeffs_2}, $M_s$ is the matrix defined in \eqref{eq:EEC_unitarity_matrix}, and the second condition holds for every integer $s$.\footnote{For $s=1$, the first row and column of the matrix condition in \eqref{eq:EEC_event_bound} are satisfied identically due to the Ward identities \eqref{eq:EEC_Ward_partialwavecoeffs_1} and \eqref{eq:EEC_Ward_partialwavecoeffs_2}, and the same is true for the second row and column for $s=2,3$. Moreover, the conditions with $s\leq0$ are equivalent to the ones with $s\geq1$.} The diagonal entries of the matrix condition are $F_{\e,s}+F_{\e,s+1}\leq1$ and $\sum_{i=1,2}\p{F^{(i)}_{T,s}+F^{(i)}_{T,s+1}}\leq2$ for $s\geq1$.

\subsection{Review: the light-ray OPE and $t$-channel block expansion}

\subsubsection{The light-ray OPE}
Let us now review the methods for computing EECs in nonperturbative CFTs. The first method is based on an expansion around the $\z \to 0$ limit, where the two energy detectors approach each other.  In this limit, the product $\cE \times \cE$ is described by the light-ray OPE, established in general CFTs in \cite{Kologlu:2019mfz,Chang:2020qpj}. The operators appearing in the OPE are light-ray operators \cite{Kravchuk:2018htv} that depend on the analytic continuation of the CFT data to $J=3$.\footnote{More generally, there can be light-ray operators with non-trivial transverse representations under $\SO(d-2)$ that depend on CFT data with other values of $J$ \cite{Chang:2020qpj}. However, in 3d such terms do not exist.} Consider first the EEC in the $\s$-state described by $\cF_\s$. The light-ray OPE implies that it admits the following expansion in the $\z\to 0$ limit:
\be\label{eq:LROPE_EEC_sigma}
\cF_\s (\z)  = c_T \sum_i p_{i}K^{(\De_\s)}_{\De_i} f_{\De_i}(\z).
\ee
Here, $i$ labels the even-spin Regge trajectories, $\De_i$ is the scaling dimension of the Regge trajectory analytically continued to $J=3$, and $p_i$ is the product of the $\l_{\s\s\cO}$ coefficient and the $\l_{TT\cO}$ coefficient of the tensor structure $H_{13}^2 H_{23}^2 V_3^{J-4}$ of the Regge trajectory analytically continued to $J=3$. In our three-point convention, $p_i$ can be written as
\be\label{eq:pi_def}
p_i = \l_{\s\s \cO_i}\, q_i,\quad q_i=\frac{\De_i(\De_i-2)(\De_i-4)}{70\sqrt{3}(\De_i-3)^3} \p{-33 \l_{TT\cO_i}^{\mathtt{TTO}^{+}_{\ell,1}} +10 \l_{TT\cO_i}^{\mathtt{TTO}^{+}_{\ell,2}}},
\ee
and $\l_{\s\s\cO}$ is in the $\SO(3)_r$-basis. Note that $\l_{TT\cO_i}$ is in the convention that $T$ is unit-normalized, and therefore we have a factor of $c_T$ in \eqref{eq:LROPE_EEC_sigma}. Also note that the parity-odd structures do not contribute. Additionally, $K^{(\De_\s)}_{\De_i}$ is a kinematic factor,
\be\label{eq:K_scalar_def}
K^{(\De_\s)}_{\De_i} = \frac{\sqrt{10}\pi^4\G(\De_\s)\G(\De_\s-\tfrac{1}{2})\G(\De_i+2)}{32\G(\tfrac{\De_i+3}{2})^2\,\G(\De_\s+\tfrac{3-\De_i}{2})\,\G(\De_\s+\tfrac{\De_i}{2})},
\ee
and $f_{\De_i}(\z)$ is a function completely fixed by symmetry called the celestial block,
\be\label{eq:celestial_block_scalar_def}
f_{\De_i}(\z) = \z^{\frac{\De_i-5}{2}}{}_2F_1(\tfrac{\De_i-1}{2},\tfrac{\De_i-1}{2},\De_i-\tfrac{1}{2},\z).
\ee
Similarly, the light-ray OPE expansion for $\cF_{\e}(\z)$ is given by \eqref{eq:LROPE_EEC_sigma} with $\De_\s$ replaced by $\De_\e$ and $\l_{\s\s\cO_i}$ replaced by $\l_{\e\e\cO_i}$,
\be\label{eq:LROPE_EEC_epsilon}
\cF_\e (\z)  = c_T \sum_i  \l_{\e\e \cO_i}\, q_i K^{(\De_\e)}_{\De_i} f_{\De_i}(\z).
\ee

To describe the light-ray OPE formula for $\cF_T^{(1)},\cF_T^{(2)},\cG$, let us first define the generalized celestial block,
\be\label{eq:celestial_block_helicitychanging_def}
f_{\De}^{(k)}(\z) = \z^{\frac{\De-5}{2}}{}_2F_1(\tfrac{\De-1-k}{2},\tfrac{\De-1+k}{2},\De-\tfrac{1}{2},\z).
\ee
The $f_{\De}^{(k)}(\z)$ block is the celestial block for EEC between states with $\SO(2)$ charge difference $|h-h'|=k$, where $h, h'$ are charges under the $\SO(2)$ that fixes $p$. The block $f_{\De}(\z)$ defined in \eqref{eq:celestial_block_scalar_def} agrees with $f_{\De}^{(0)}(\z)$. In particular, since the $|T\>$ state has $\SO(2)$ charge $\pm 2$, the $\cF_T^{(1,2)}(\z)$ functions contain celestial blocks with $k=0,4$, and $\cG(\z)$ contains celestial blocks with $k=2$.

The light-ray OPE formulas for $\cF_T^{(1)}, \cF_T^{(2)}$, and $\cG$ are given by
\be\label{eq:LROPE_EEC_T}
\cF_T^{(1)}(\z)&=c_T\sum_i q_i K^{(T)}_{\De_i}\p{r_i^{(0)}\, f^{(0)}_{\De_i}(\z)+r_i^{(4)}\, f^{(4)}_{\De_i}(\z)},\nn\\
\cF_T^{(2)}(\z)&=c_T\sum_i q_i K^{(T)}_{\De_i}\p{r_i^{(0)}\, f^{(0)}_{\De_i}(\z)-r_i^{(4)}\, f^{(4)}_{\De_i}(\z)},\nn\\
\cG(\z)&=c_T\sum_i q_i K^{(T\e)}_{\De_i}\,\l_{T\e\cO_i}\, f^{(2)}_{\De_i}(\z).
\ee
Here $i$, $\De_i$ are again the label for the even-spin Regge trajectory and the analytic continuation of scaling dimension to $J=3$. The coefficient $q_i$ is also the same as in \eqref{eq:pi_def}, since it comes from the universal light-ray OPE which is independent of the states. The combinations $r_i^{(0)}$ and $r_i^{(4)}$ come from the one-point functions of the light-ray operator $\mathbb{O}^{+}_{i,J=3}$ in the stress-tensor states and are linear in the same $\<\hat T\hat T\cO_i\>$ coefficients,
\be\label{eq:uv_def}
r_i^{(0)}&=-33 \l_{TT\cO_i}^{\mathtt{TTO}^{+}_{\ell,1}} +10 \l_{TT\cO_i}^{\mathtt{TTO}^{+}_{\ell,2}},\nn\\
r_i^{(4)}&=\frac{21(3\De_i-5) \l_{TT\cO_i}^{\mathtt{TTO}^{+}_{\ell,1}} +70 \l_{TT\cO_i}^{\mathtt{TTO}^{+}_{\ell,2}}}{\De_i-5},
\ee
and $\l_{T\e\cO_i}$ is the coefficient of the structure $\mathtt{TsO}^{+}_{\ell}$ in $\<\hat T\e\cO_i\>$. As in \eqref{eq:pi_def}, all OPE coefficients are those of the unit-normalized $\hat T$, analytically continued to $J=3$. The kinematic factors are
\be\label{eq:K_T_def}
K^{(T)}_{\De}&=\frac{2\sqrt3\,\pi^3}{35}\frac{2^{\De}\cos\p{\frac{\pi\De}{2}}}{(\De-3)^4(\De+2)(\De^2-1)},\nn\\
K^{(T\e)}_{\De}&=-\frac{\pi^4\,2^{\De-\frac32}\,\G(\De+2)\sqrt{\G(2\De_\e-1)}}{(\De-3)^2\,\G(\De+\De_\e+1)\,\G(\tfrac{\De-\De_\e+4}{2})\,\G(\tfrac{\De_\e-\De+4}{2})}.
\ee

\subsubsection{The $t$-channel block expansion}\label{sec:t_channel_block}
Another method for computing the EEC is the $t$-channel block expansion, or the detector-source OPE, first introduced in \cite{Kologlu:2019bco}. The main idea is to insert a complete set of states between the two energy detectors,
\be\label{eq:tchannel_schematic}
\<\Psi'|\cE \cE |\Psi\> = \sum_\cO \sum_{\Psi_\cO}\<\Psi'|\cE|\Psi_{\cO}\>\<\Psi_{\cO}|\cE|\Psi\>,
\ee
where $\sum_\cO$ is over the primary operators in the $T\times \Psi'$ and $T\times \Psi$ OPEs, and $\Psi_\cO$ runs over an orthonormal basis for the descendants of $\cO$. Similar to how inserting the complete set of states leads to the conformal block expansion for the usual four-point function, the above sum also gives a block expansion for the EEC as a sum of OPE coefficients $\l_{T\Psi\cO}\l_{T\Psi'\cO}$ times a ``$t$-channel block.'' For example, for the EEC in the $\s$-state, one gets
\be\label{eq:tchannel_zeta}
\cF_{\s}(\z) = c_T \sum_{\cO} \p{\l^{\mathtt{TsO}^{\pm}_{\ell}}_{T\s \cO}}^2G^{t}_{\s,\cO}(\z).
\ee
It turns out that the $t$-channel block for a single operator $\cO$ can always be decomposed into finitely many partial waves. More precisely, one can show that for EEC between states with $\SO(2)$ charges $h,h'$, the $t$-channel block of an operator with spin $\ell_\cO$ only contributes to partial waves with $s\leq \ell_\cO + \frac{|h+h'|}{2}$. Therefore, a convenient way of expressing the $t$-channel block expansion is to write it in terms of the partial wave decomposition \eqref{eq:F_partialwave_decomposition}. Then, the partial wave coefficients can be written as a sum of the OPE coefficient product $\l_{T\Psi\cO}\l_{T\Psi'\cO}$ over primary operators $\cO$ in the $T\times \Psi'$ and $T\times \Psi$ OPEs. 

As explained in \cite{Kologlu:2019bco}, the $t$-channel blocks in \eqref{eq:tchannel_schematic} can be obtained by first computing each $\<\Psi|\cE|\Psi_\cO\>$ by doing the light transform and Fourier transform, and combining $\<\Psi|\cE|\Psi_\cO\>$ and $\<\Psi_\cO|\cE|\Psi'\>$ by writing each of them as $\SO(d-1)$-projectors. This calculation was done in \cite{Kologlu:2019bco} for the scalar event shapes $\<\phi_4|\wL[\phi_1]\wL[\phi_2]|\phi_3\>$. It was then extended to the EEC in a scalar source in \cite{Mecaj:2025ecl} and to the EEC in a stress tensor source with averaged polarization in \cite{Belin:2026wkc}. Here, we perform this calculation for the 3d EEC in a stress tensor source with general polarization.

We now give the results for the $t$-channel block expansion for $\cF_{\s,\e}, \cF_T^{(1,2)},\cG$, which we will present by writing their partial wave coefficients in terms of sums of OPE coefficients. For the EEC in scalar states given by $\cF_{\s,\e}$, the partial wave coefficients can be obtained by rewriting the results of \cite{Mecaj:2025ecl} in our convention, and we find
\be\label{eq:tchannel_scalar}
F_{\s,s} &= \de_{s,0}+c_T\sum_{\substack{\cO \in \s \times T,\ \cO\neq \s \\ \ell_{\cO} \geq s}} \p{\l^{\mathtt{TsO}^{\pm}_{\ell}}_{T\s \cO}}^2 \p{\cA^{\mathtt{TsO}^{\pm}_{\ell}}_{s}(\De_\cO,\ell_\cO;\De_\s)}^2, \nn \\
F_{\e,s} &= \de_{s,0}+\frac{\kappa^2}{2}\,\de_{s,2}+c_T\sum_{\substack{\cO\in \e \times T,\ \cO\neq \e,T \\ \ell_{\cO} \geq s}} \p{\l^{\mathtt{TsO}^{\pm}_{\ell}}_{T\e \cO}}^2\p{\cA^{\mathtt{TsO}^{\pm}_{\ell}}_{s}(\De_\cO,\ell_\cO;\De_\e)}^2,
\ee
where the sign $\pm$ is the parity $\eta_\cO$ of $\cO$, and $\kappa$ is given above in \eqref{eq:EEC_Ward_partialwavecoeffs_2}. The expressions for $\cA^{\mathtt{TsO}^{\pm}_{\ell}}_s$ are given in appendix \ref{app:EEC_formulas}.

Furthermore, by extending the $t$-channel block computation to the spinning source created by $T$, we obtain
\be\label{eq:tchannel_T}
F_{T,s}^{(1,2)} &= \de_{s,0}\p{1\pm\frac{\kappa^2}{2}}+\de_{s,2}\p{\frac{\kappa^2}{4}\pm\frac{n_B-n_F}{n_B+n_F}}+\de_{s,4}\frac{1}{2}\p{\frac{n_B-n_F}{n_B+n_F}}^2 \nn\\
&\quad+c_T\sum_{\substack{\cO \in T \times T,\\ \cO\neq \e,T \\ \ell_{\cO} \geq s-2}} \sum_{X,Y}\l^{X}_{TT\cO}\l^{Y}_{TT\cO}\left[\frac{\cA^{X}_{2-s}\cA^{Y}_{2-s}+\cA^{X}_{2+s}\cA^{Y}_{2+s}}{2}\pm \eta_\cO\,\cA^{X}_{s}\cA^{Y}_{-s}\right], \nn \\
G_{s} &= \de_{s,1}\,\kappa+\de_{s,3}\frac{\kappa}{2}\frac{n_B-n_F}{n_B+n_F} \nn\\
&\quad-\frac{c_T}{\sqrt 2}\sum_{\substack{\cO \in T \times T,\, \e \times T,\\ \cO\neq \e,T \\ \ell_{\cO} \geq s-1}}\l^{\mathtt{TsO}^{\pm}_{\ell}}_{T\e \cO} \sum_{X}\l^{X}_{TT\cO}\left[\cA^{X}_{1-s}\,\cA^{\mathtt{TsO}^{\pm}_{\ell}}_{1-s}+\cA^{X}_{1+s}\,\cA^{\mathtt{TsO}^{\pm}_{\ell}}_{1+s}\right],
\ee
where $\eta_\cO=\pm 1$ is the parity of the operator $\cO$. In the first equation $F_{T,s}^{(1)}$ corresponds to the plus sign and $F_{T,s}^{(2)}$ corresponds to the minus sign. The expressions for $\cA^{X}_m$ are also given in appendix \ref{app:EEC_formulas}. In the above equations, $\cA^{X}_m,\cA^{\mathtt{TsO}^{\pm}_{\ell}}_m$ should be evaluated at $(\De_\cO,\ell_\cO)$ and $(\De_\cO,\ell_\cO;\De_\e)$, respectively, and $\cA_m$ vanishes for $|m| > \ell_\cO$. For parity-even operators with $\ell\geq 4$, $X,Y$ run over the three-point structures $\mathtt{TTO}^{+}_{\ell,1}$ and $\mathtt{TTO}^{+}_{\ell,2}$. For other cases, they are given by a single structure $\mathtt{TTO}^{-}_{\ell}$ (parity-odd operators), $\mathtt{TTO}^{\pm}_{0}$ (scalars), or $\mathtt{TTO}^{\pm}_{2}$ (generic spin-2 operators). The terms in the first lines are the contributions of $\cO=T$ and $\cO=\e$.

In \eqref{eq:tchannel_scalar} and \eqref{eq:tchannel_T}, we have separately written the contributions from $\s, \e$, and $T$ to the partial wave coefficients. One can then explicitly show that the sum over $\cO$ in \eqref{eq:tchannel_scalar} does not contribute to $F_{\s,s}$ and $F_{\e,s}$ with $s=0,1$, and the sums in \eqref{eq:tchannel_T} do not contribute to $F^{(1)}_{T,0}+F^{(2)}_{T,0}$, $F^{(1,2)}_{T,1}$, $F^{(1)}_{T,2}-F^{(2)}_{T,2}$, $F^{(1)}_{T,3}-F^{(2)}_{T,3}$, and $G_0,G_1,G_2$. As a result, the Ward identities \eqref{eq:EEC_Ward_partialwavecoeffs_1} and \eqref{eq:EEC_Ward_partialwavecoeffs_2} are satisfied exactly by the $t$-channel partial wave coefficients.

An important point about the $t$-channel block expansion in, e.g., \eqref{eq:tchannel_zeta} is that it only converges in a distributional sense (see \cite{Kologlu:2019bco} for more details). As a result, if one naively plots the $\cF(\z)$ function by summing over the partial waves with coefficients predicted by the $t$-channel expansion, the resulting function will be highly oscillatory. In practice, this issue can be addressed by applying a smearing kernel to the EEC such that the contributions from large-$s$ partial waves are suppressed, as was done in \cite{Mecaj:2025ecl, Dempsey:2025yiv}. We give more details on the smearing kernel below in section~\ref{sec:EEC_plots}.

Note that in the partial wave expansion \eqref{eq:F_partialwave_decomposition}, each term is finite near the $\z \to 0$ and $\z \to 1$ limits. On the other hand, we know from the light-ray OPE that the collinear limit must have a singular behavior. To reproduce the singularity, the partial wave coefficients must have a certain large-$s$ asymptotic behavior. The argument is similar to the lightcone bootstrap, and was studied in \cite{Dempsey:2025yiv} for $d=4$. Let us state here the result in 3d. Suppose the EEC has the following leading non-analytic terms in the collinear and back-to-back limits:
\be
\cF(\z) \sim A \z^{a}\quad (\z \to 0),\qquad\qquad \cF(\z) \sim B (1-\z)^{b}\quad (\z \to 1),
\ee
where $a, b >-\frac{1}{2}$. Then, at large $s$ the partial wave coefficients $F_s$ must behave like
\be\label{eq:partialwave_large_s}
F_s \sim \frac{\G(a+\frac12)}{\sqrt{\pi}\,\G(-a)}\,A\,s^{-2a-1} + (-1)^s\,\frac{\G(b+\frac12)}{\sqrt{\pi}\,\G(-b)}\,B\,s^{-2b-1},\qquad s\to\oo.
\ee
Therefore, a non-analytic term in the collinear limit is encoded in a power-law tail of the partial wave coefficients that is common to even and odd $s$, which we will call the collinear tail below. A non-analytic term in the back-to-back limit is encoded in a power-law tail with an additional sign $(-1)^s$, which we will call the back-to-back tail. On the other hand, integer powers of $\z$ and $(1-\z)$ can be produced by finitely many partial waves, and do not produce large-$s$ power-law tails (due to the Gamma functions in the denominator in \eqref{eq:partialwave_large_s}).

\subsection{Back-to-back limit}\label{sec:backtoback}

Let us now consider the back-to-back limit where $\z \to 1$. Unlike the collinear limit, which has a convergent expansion in terms of the celestial blocks, the back-to-back limit of the EEC in a nonperturbative CFT is much less under control. Here, we perform an analysis that lets us compute the leading non-analytic term in the back-to-back limit for EECs in nonperturbative CFTs. The computation follows from the result in \cite{Korchemsky:2019nzm}, which shows that for $\cN=4$ SYM the back-to-back limit of the EEC is governed by the double lightcone limit of the four-point function $\<\Psi' TT\Psi\>$, where $u, v \ll 1$ with fixed $u/v$. The relation to large-spin perturbation theory was later developed in \cite{Chen:2023wah} (see also \cite{Chen:2026lic, Chen:2026imk}). We will apply the same idea to the 3d Ising CFT. 

To explain the idea, let us first consider the scalar event shape for simplicity. For a scalar $\f$, we define the scalar event shape to be
\be\label{eq:scalar_event_shape}
\frac{\<\phi(p)|\wL[\phi](\hat n_1)\wL[\phi](\hat n_2)|\phi(p)\>}{\<\phi(p)|\phi(p)\>} = \frac{1}{Q^2}\,\cH_\phi(\z),
\ee
where $p=(Q,\vec 0)$ and $\wL[\phi](\hat n)\equiv\wL[\phi](\oo,z=(1,\hat n))$.\footnote{The convergence of this scalar event shape requires that the Regge intercept $J_0$ satisfies $J_0 < -1$ \cite{Kologlu:2019bco}, which is not true for the 3d Ising CFT, where $J_0 \approx 0.8$ \cite{Caron-Huot:2020ouj}. Here we only use the scalar event shapes to illustrate the argument, which will not be affected by this issue since it focuses on a different region of the integral. The actual EECs we consider do not have this problem.}  The numerator of \eqref{eq:scalar_event_shape} is the Fourier transform of a Wightman four-point function in which the two detectors are integrated along future null infinity. Let us write the four-point function as
\be\label{eq:g_def}
\<\phi(x_1)\phi(x_2)\phi(x_3)\phi(x_4)\> = \frac{g(u,v)}{(x_{13}^2)^{\De_\phi}(x_{24}^2)^{\De_\phi}},\qquad u=\frac{x_{12}^2x_{34}^2}{x_{13}^2x_{24}^2},\quad v=\frac{x_{14}^2x_{23}^2}{x_{13}^2x_{24}^2},
\ee
where $x_1,x_3$ are the positions of the sources and $x_2,x_4$ are the positions of the detectors, so that in the double lightcone limit $u,v\to0$, each detector is close to the lightcones of both sources.

To see how the back-to-back limit is related to the double lightcone limit, let us write the numerator of \eqref{eq:scalar_event_shape} more explicitly. We place the sources at $x_1=x$ and $x_3=0$. In this discussion, we label all the variables of a detector by its point, so we write $\hat n_2$ and $\hat n_4$ for the directions of the detectors at $x_2$ and $x_4$, which are $\hat n_1$ and $\hat n_2$ in \eqref{eq:scalar_event_shape}. In position space, the detector is $\wL[\phi](\hat n_i)=\lim_{R\to\oo}2R^{\De_\phi}\int_{-\oo}^{\oo}dr_i\,\phi(r_i+R,R\,\hat n_i)$, which is an integral over the retarded time $r_i$ of a point at future null infinity in the direction $\hat n_i$. The point $x_2$ is on the lightcone of the source at $x_3=0$ when $r_2=0$, and on the lightcone of the source at $x_1=x$ when $r_2=L_2$, and similarly for $x_4$, where $L_i\equiv x^0-\hat n_i\.\vec x$. We then write $r_i=L_i\,\rho_i$, so that the detector at $x_i$ crosses the lightcones of the two sources at $\rho_i=0$ and $\rho_i=1$. In terms of these variables, the cross ratios are
\be\label{eq:uv_rho}
u=-\frac{(1-\rho_2)\rho_4 L_2 L_4}{\z\, x^2},\qquad v=-\frac{(1-\rho_4)\rho_2 L_2 L_4}{\z\, x^2},
\ee
where $\z = \frac{1-\hat n_2\.\hat n_4}{2}$. Furthermore, we use $L_2$, $L_4$ and $y$ as the coordinates of $x$, where $y$ is the component of $x$ along the unit vector orthogonal to both null directions $(1,\hat n_2)$ and $(1,\hat n_4)$. In the back-to-back limit where $\z \to 1$, $y$ is the separation of the two sources in the spatial direction transverse to the detectors. In these coordinates, we have $x^2=y^2-L_2L_4/\z$ and $x^0=\frac{L_2+L_4}{2\z}+\sqrt{\frac{1-\z}{\z}}\,y$, and the scalar event shape $\cH_\phi(\z)$ can be written as
\be\label{eq:b2b_fourier}
\cH_\phi(\z)=&\frac{\G(\De_\phi)\,\G(\De_\phi-\frac12)\,Q^{5-2\De_\phi}}{8\pi^{\frac52}\,\z^{\De_\phi+1}}\int dy\,e^{iQ\sqrt{\frac{1-\z}{\z}}y}\int dL_2dL_4\ \frac{e^{\frac{iQ}{2\z}(L_2+L_4)}\,L_2L_4}{\p{y^2-L_2L_4/\z}^{\De_\phi}}\nn \\
&\qquad\qquad\qquad\qquad\quad \int d\rho_2 d\rho_4\ g\left(-\frac{(1-\rho_2)\rho_4 L_2 L_4}{\z y^2-L_2L_4},-\frac{(1-\rho_4)\rho_2 L_2 L_4}{\z y^2-L_2L_4}\right).
\ee

Let us now analyze this integral near $\z=1$. Apart from the phase factor $e^{iQ\sqrt{\frac{1-\z}{\z}}y}$, the rest of the integrand is an even function of $y$. As a result, the integral over any bounded region of $y$ is a power series in $Q^2\,\frac{1-\z}{\z}$, and is analytic at $\z=1$. Therefore, the terms of $\cH_\phi(\z)$ that are non-analytic at $\z=1$ are determined by the behavior of the integrand at large $|y|$ in the Fourier integral in the transverse direction. For instance, a term that decays as $|y|^{-\g}$ gives a term proportional to $(1-\z)^{\frac{\g-1}{2}}$, which comes from the region $|y|\sim\frac{1}{Q\sqrt{1-\z}}$ in the $y$-integral.

Up to this point, the discussion is exact. To determine the behavior at large $|y|$, we will make the following three assumptions. Let us emphasize that we are not able to prove them for a general CFT, so the rest of the argument is not rigorous.
\begin{enumerate}
\item[(i)] At large $|y|$, the Fourier integrals in the lightcone directions over $L_2$ and $L_4$ are dominated by $L_i\sim1/Q$, as suggested by the phases $e^{\frac{iQ}{2\z}L_i}$.
\item[(ii)] In the limit $u,v\to0$, the Wightman function $g(u,v)$ has an expansion in powers of $u$ and $v$ (possibly with logarithms) that is uniform in the ratio $u/v$.\footnote{An expansion of this form in the $u, v \ll 1$ limit was proposed in \cite{Alday:2015ota}. It holds in free theories and, with coefficients that are polynomials in $\log u$ and $\log v$, order by order in the perturbative examples studied there, and it was applied to $\<\s\s\s\s\>$ in the 3d Ising CFT (see also \cite{Alday:2016mxe} for weakly coupled gauge theories).}
\item[(iii)] $g(u,v)$ has no singularities other than the lightcone singularities.
\end{enumerate}
For the EECs considered below, a non-trivial check of the result is its agreement with the large-$s$ behavior of the $t$-channel partial wave coefficients, as we will see later.

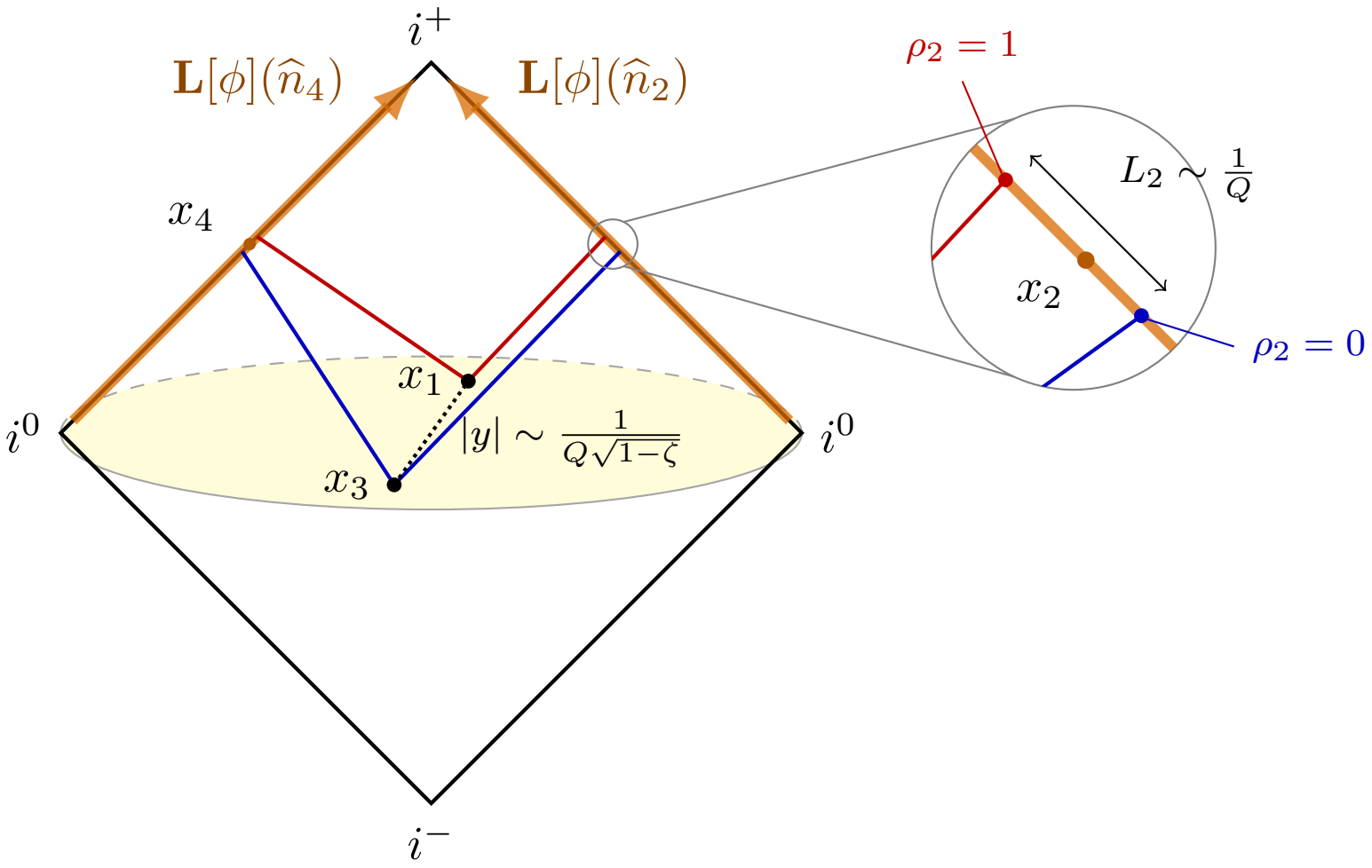
\begin{figure}[t]
\centering
\begin{tikzpicture}[font=\small,scale=0.92]
  \fill[yellow!18] (0,0) ellipse (3 and 0.62);
  \draw[gray!70] (3,0) arc (0:-180:3 and 0.62);
  \draw[gray!70,dashed] (3,0) arc (0:180:3 and 0.62);
  \draw[thick] (0,3)--(3,0)--(0,-3)--(-3,0)--cycle;
  \node[above] at (0,3) {$i^+$}; \node[right] at (3,0) {$i^0$}; \node[left] at (-3,0) {$i^0$}; \node[below] at (0,-3) {$i^-$};
  \draw[orange!85!black,line width=2.2pt,opacity=0.75,-latex] (2.9,0.1)--(0.12,2.88);
  \draw[orange!85!black,line width=2.2pt,opacity=0.75,-latex] (-2.9,0.1)--(-0.12,2.88);
  \node[orange!55!black,anchor=west] at (0.55,2.85) {$\wL[\phi](\hat n_2)$};
  \node[orange!55!black,anchor=east] at (-0.55,2.85) {$\wL[\phi](\hat n_4)$};
  \coordinate (x3) at (-0.3,-0.42); \coordinate (x1) at (0.3,0.42);
  \coordinate (a3) at (1.53,1.47); \coordinate (a1) at (1.41,1.59); \coordinate (b3) at (-1.53,1.47); \coordinate (b1) at (-1.41,1.59);
  \draw[blue!75!black,thick] (x3)--(a3); \draw[blue!75!black,thick] (x3)--(b3);
  \draw[red!75!black,thick] (x1)--(a1); \draw[red!75!black,thick] (x1)--(b1);
  \draw[densely dotted,thick] (x3)--(x1);
  \node[font=\scriptsize,anchor=west] at (0.08,-0.05) {$|y|\sim\frac{1}{Q\sqrt{1-\z}}$};
  \fill (x3) circle (0.06) node[left=1pt] {$x_3$};
  \fill (x1) circle (0.06) node[left=1pt] {$x_1$};
  \node[anchor=east] at (-1.6,1.75) {$x_4$};
  \fill[orange!70!black] (-1.47,1.53) circle (0.05);
  \draw[gray] (1.47,1.53) circle (0.2);
  \draw[gray] (5.2,1.5) circle (1.15);
  \draw[gray,thin] (1.56,1.71)--(4.72,2.545); \draw[gray,thin] (1.56,1.35)--(4.72,0.455);
  \begin{scope}
    \clip (5.2,1.5) circle (1.15);
    \draw[orange!85!black,line width=2.2pt,opacity=0.75] (6.2,0.5)--(4.2,2.5);
    \draw[blue!75!black,thick] (4.3,-0.1)--(5.75,0.95);
    \draw[red!75!black,thick] (3.3,0.6)--(4.65,2.05);
  \end{scope}
  \fill[blue!75!black] (5.75,0.95) circle (0.06); \fill[red!75!black] (4.65,2.05) circle (0.06);
  \fill[orange!70!black] (5.3,1.4) circle (0.07);
  \draw[blue!75!black,thin] (5.8,0.92)--(6.5,0.7); \node[blue!75!black,font=\scriptsize,anchor=west] at (6.5,0.7) {$\rho_2=0$};
  \draw[red!75!black,thin] (4.62,2.1)--(4.3,2.85); \node[red!75!black,font=\scriptsize,anchor=south] at (4.3,2.85) {$\rho_2=1$};
  \node[anchor=north east] at (5.27,1.38) {$x_2$};
  \draw[<->,thin] (5.95,1.15)--(4.85,2.25);
  \node[font=\scriptsize,anchor=south west] at (5.42,1.72) {$L_2\sim\frac1Q$};
\end{tikzpicture}
\caption{\label{fig:b2b_configuration}The configuration of the four points that controls the back-to-back limit, drawn on the Penrose diagram (the shaded disc is the slice $x^0=0$, with the transverse direction drawn as depth). The sources $x_3=0$ and $x_1=x$ are far apart with distance $|y|\sim\frac{1}{Q\sqrt{1-\z}}$ in the transverse direction, and separated only by $O(1/Q)$ in the other directions. Hence, their lightcones (blue and red) reach future null infinity close to each other. Each detector is integrated along future null infinity (orange) and crosses the two lightcones at $\rho_i=0$ and $\rho_i=1$, which are separated only by $L_i\sim1/Q\ll|y|$ in retarded time. In this configuration one has $u,v\sim\frac{L_2L_4}{y^2}\sim 1- \z \ll1$.}
\end{figure}

By assumption (i), the non-analytic terms come from the region where $\frac{y^2}{L_2L_4}$ is of order $\frac{1}{1-\z}$, and thus one has $u,v=O(1-\z)$, as long as $\rho_2$ and $\rho_4$ are of order one. This is the double lightcone limit, and the corresponding configuration is shown in figure~\ref{fig:b2b_configuration}. Note that at fixed $\rho_2,\rho_4$ the detectors are not exactly on the lightcones of the sources. They are away from them by a small retarded time of order $L_i\sim1/Q$, which is much smaller than the separation $|y|\sim\frac{1}{Q\sqrt{1-\z}}$ of the two sources. In this sense, each detector is close to the lightcones of both sources. Moreover, the ratio $\frac{u}{v}=\frac{(1-\rho_2)\,\rho_4}{(1-\rho_4)\,\rho_2}$ takes all real values as $\rho_2$ and $\rho_4$ are integrated, so the integral over this region requires the expansion of $g(u,v)$ at small $u,v$ for all values of $u/v$, which needs assumption (ii). Finally, assumption (iii) implies that the rest of the integration region, where a detector is far from both lightcones, does not give non-analytic terms in the back-to-back limit.

Now that we have argued that the non-analytic terms in the $\z \to 1$ limit must come from the double lightcone limit ($u, v \ll 1$ with fixed $u/v$) of the four-point function, we can consider a term $C\,u^pv^q \in g(u,v)$ in this limit. Performing the two light transforms and the Fourier transform in \eqref{eq:b2b_fourier}, we find
\be\label{eq:dlc_dictionary}
&g(u,v)\ni C\,u^p v^q\quad\Longrightarrow\nn\\
&\cH_\phi(\z)\ni C\,\frac{64\pi^2}{4^{\De_\phi}}\,\frac{\G(\De_\phi)\,\G(\De_\phi-\frac12)\,\G(\frac12-\De_\phi-p-q)}{\G(\De_\phi+p+q)\,\G(-p)^2\,\G(-q)^2}\,(1-\z)^{\De_\phi+p+q-\frac12},
\ee
up to higher powers of $1-\z$. An important feature of \eqref{eq:dlc_dictionary} is the factor $\G(-p)^{-2}\G(-q)^{-2}$, which gives a double zero when $p$ or $q$ is a non-negative integer. Hence, a term contributes only if it is non-analytic in both $u$ and $v$. In particular, the terms $v^q$ and $v^q\log u$ do not contribute, and the first contribution with an integer power of $u$ is
\be\label{eq:dlc_dictionary_log}
&g(u,v)\ni C\,v^q\log^2u\quad\Longrightarrow\nn\\
&\cH_\phi(\z)\ni 2C\,\frac{64\pi^2}{4^{\De_\phi}}\,\frac{\G(\De_\phi)\,\G(\De_\phi-\frac12)\,\G(\frac12-\De_\phi-q)}{\G(\De_\phi+q)\,\G(-q)^2}\,(1-\z)^{\De_\phi+q-\frac12}.
\ee

We now consider the $\<\e|\wL[\e]\wL[\e]|\e\>$ event shape, and explain how to get its leading non-analytic term in the back-to-back limit following the above analysis. By \eqref{eq:dlc_dictionary}, our goal is to estimate the $\<\e\e\e\e\>$ four-point function in the limit $u, v \ll 1$ with $u/v$ fixed. To our knowledge, there is no known rigorous nonperturbative expansion in this limit. In \cite{Chen:2023wah}, the limit was estimated by a twist expansion and a large-spin resummation in the $u \ll v \ll 1$ limit. In other words, one uses assumption (ii) above and obtains the expansion in the $u,v \ll 1$ limit by extending the result in the $u \ll v \ll 1$ limit. In this work, by making the same assumption, we can similarly estimate the behavior of the four-point function using the lightcone bootstrap \cite{Fitzpatrick:2012yx,Komargodski:2012ek, Simmons-Duffin:2016wlq}.

Let us now compute the behavior of $\<\e\e\e\e\>$ in the $u \ll v \ll 1$ limit. The limit $u \to 0$ is dominated by the family with the lowest twist in the $\e\x\e$ OPE, which is $[\s\s]_{0,\ell}$ with twist $2\De_\s$ at large spin,
\be\label{eq:g_eps_family}
g_\e(u,v)\ni u^{\De_\s-\De_\e}\sum_{\ell}\l^2_{\e\e[\s\s]_{0,\ell}}\,k_{\De_\s+\ell}(1-v),\qquad k_h(x)=x^h{}_2F_1(h,h,2h,x).
\ee
The behavior at $v\to0$ is determined by the sum over large spins, which requires the large-$\ell$ behavior of $\l^2_{\e\e[\s\s]_{0,\ell}}$. The lightcone bootstrap determines $\l_{\s\s[\s\s]_{0,\ell}}^2$ from the exchange of the identity in the crossed channel of $\<\s\s\s\s\>$, and the product $\l_{\s\s[\s\s]_{0,\ell}}\l_{\e\e[\s\s]_{0,\ell}}$ from the exchange of $\s$ in the crossed channel of $\<\s\s\e\e\>$. These two results give $\l^2_{\e\e[\s\s]_{0,\ell}}$ at large $\ell$, and the sum \eqref{eq:g_eps_family} becomes
\be\label{eq:C_eps}
g_\e(u,v)\ni C_\e\,(uv)^{\De_\s-\De_\e},\qquad C_\e=\l_{\s\s\e}^4\,\frac{\G(\De_\s)^4\,\G(\De_\e-\De_\s)^4}{\G(\frac{\De_\e}{2})^8}.
\ee
As discussed above, we make the assumption that this result can be extended to the $u, v \ll 1$ limit with fixed $u/v$. Plugging it into \eqref{eq:dlc_dictionary}, we then obtain
\be\label{eq:H_eps}
\cH_\e(\z)\sim \frac{64\pi^2}{4^{\De_\e}}\,\l_{\s\s\e}^4\,\frac{\G(\De_\s)^4\,\G(\De_\e)\,\G(\De_\e-\frac12)\,\G(\De_\e-2\De_\s+\frac12)}{\G(\frac{\De_\e}{2})^8\,\G(2\De_\s-\De_\e)}\,(1-\z)^{2\De_\s-\De_\e-\frac12}.
\ee
Note that for this calculation we only need the leading large-spin OPE coefficients of $[\s\s]_{0,\ell}$, but not its anomalous dimension, and the result depends only on $\De_\s$, $\De_\e$ and $\l_{\s\s\e}$.

Let us also consider another scalar event shape $\<\s|\wL[\s]\wL[\s]|\s\>$, whose behavior is slightly different. In this case, the leading trajectory $[\s\s]_{0,\ell}$ is the double-twist family of the source and the detector themselves. As a result, in the small-$u$ limit, the four-point function $g_\s(u,v)$ has the power $u^{\frac{\g_\ell}{2}}$, where $\g_\ell$ is the anomalous dimension of $[\s\s]_{0,\ell}$. At large spin, we then have
\be
g_\s(u,v)\ni \sum_{\ell}\l^2_{\s\s[\s\s]_{0,\ell}}\p{1+\frac{\gamma_\ell}{2}\log u+\frac{\gamma_\ell^2}{8}\log^2u+\ldots}k_{\De_\s+\ell}(1-v).
\ee
As explained below \eqref{eq:dlc_dictionary}, the first two terms do not contribute to the event shape. (The fact that the first term does not contribute is consistent with the event shape being trivial in generalized free theory.) In other words, the leading non-analytic term is of second order in large-spin perturbation theory coming from the $\log^2u$ term, which is proportional to $\gamma_\ell^2$. At large spin, $\gamma_\ell\approx\sum_{\cO}\gamma_\cO\,\ell^{-\tau_\cO}$, where the sum is over the operators exchanged in the crossed channel, and $\tau_\cO$ is the twist of $\cO$ \cite{Fitzpatrick:2012yx,Komargodski:2012ek}. Using \eqref{eq:dlc_dictionary_log} for this term and another term related by $u\leftrightarrow v$, we find
\be\label{eq:H_sigma}
\cH_\s(\z)\ni \frac{32\pi^2\,\G(\De_\s-\frac12)}{4^{\De_\s}\,\G(\De_\s)}\sum_{\cO,\cO'}\gamma_\cO\gamma_{\cO'}\,\frac{\G\p{\frac{1-\tau_\cO-\tau_{\cO'}}{2}}}{\G\p{\frac{\tau_\cO+\tau_{\cO'}}{2}}}\,(1-\z)^{\frac{\tau_\cO+\tau_{\cO'}-1}{2}}.
\ee

We are now ready to consider the EECs. For the $\e$ and $T$ states, both OPEs $T\x\e$ and $T\x T$ contain the leading double-twist family $[\s\s]_{0,\ell}$. As a result, the calculations for $\cF_\e, \cF_{T}^{(1)}$, and $\cG$ can be generalized straightforwardly from the $\<\e|\wL[\e]\wL[\e]|\e\>$ case. We find that they all have divergences with the same negative exponent $2\De_\s -\frac{3}{2}$,
\be\label{eq:backtoback_leading}
\cF_{\e}(\z) \sim B_\e (1-\z)^{2\De_\s -\frac{3}{2}},\quad \cF_T^{(1)}(\z) \sim B_T (1-\z)^{2\De_\s -\frac{3}{2}},\quad \cG(\z) \sim -\sqrt{B_T B_\e} (1-\z)^{2\De_\s -\frac{3}{2}}.
\ee
The coefficients are determined by the OPE coefficients $\l_{T\e[\s\s]_{0,\ell}}$ and $\l_{TT[\s\s]_{0,\ell}}$ at large spin, which can be obtained from the lightcone bootstrap for $\<\s\s\s\s\>$, $\<T\e\s\s\>$, and $\<TT\s\s\>$. They are given by
\be\label{eq:B_coefficients}
B_\e &= \l_{\s\s\e}^2\,\frac{\De_\s^2\,\G(\De_\s)^4\,\G(\De_\e)\,\G(\De_\e-\frac12)}{\G(\frac{\De_\e}{2})^4}\,\frac{\G(\frac32-2\De_\s)}{\G(2\De_\s-1)} = 0.061479022(17),\nn\\
B_T &= \frac{3\,\De_\s^4\,\G(\De_\s)^4}{2\pi^{\frac{7}{2}}\,c_T}\,\frac{\G(\frac32-2\De_\s)}{\G(2\De_\s-1)} = 0.132852091(27).
\ee
The numerical values are obtained from the bootstrap data given in the first column of table~\ref{tab:mainresults}, and the exponent is $2\De_\s-\frac32=-0.4637023954(66)$.

An equivalent way of deriving the coefficients $B_\e$ and $B_T$ is to use the $t$-channel block expansion. We take the contributions of the $[\s\s]_0$ family to the partial wave coefficients in \eqref{eq:tchannel_scalar} and \eqref{eq:tchannel_T} and compute their large-$s$ behavior. Since the family contains only even spins, the sum over $\ell\geq s$ has a part proportional to $(-1)^s$, which at large $s$ is dominated by operators with $\ell-s=O(1)$ and is therefore determined by the OPE coefficients $\l_{T\e[\s\s]_{0,\ell}}$ and $\l_{TT[\s\s]_{0,\ell}}$ at large spin. Using \eqref{eq:partialwave_large_s}, we find that the result agrees exactly with the back-to-back tail of \eqref{eq:backtoback_leading} with the coefficients \eqref{eq:B_coefficients}.

For the $\cF_T^{(2)}$ function, we find that the four-point tensor structures that give the leading power $(1-\z)^{2\De_\s -\frac{3}{2}}$ in the $\cF_T^{(1)}$ case vanish for the polarization of $\cF_T^{(2)}$.\footnote{In the frame given above \eqref{eq:EEC_Tstate_def}, these four-point structures appear in the EEC, at leading order in $1-\z$, only through $\hat n_1 \.\varepsilon \.\hat n_1 + \hat n_2\.\varepsilon \.\hat n_2$ and $\hat n_1\.\varepsilon \.\hat n_2$, which vanish for $\varepsilon=\varepsilon_2 = \frac{\hat x \hat y + \hat y \hat x}{\sqrt{2}}$.} Furthermore, the non-vanishing tensor structures for the polarization of $\cF_T^{(2)}$ are multiplied by an additional power of $u$ in the double lightcone limit, and thus the exponent of the leading non-analytic term increases by one,\footnote{In the $t$-channel language, the contribution of $[\s\s]_0$ to $F^{(2)}_{T,s}$ is $c_T\big[\frac12\p{a_{2-s}^2+a_{2+s}^2}-a_sa_{-s}\big]$, where $a_m\equiv\sum_X\l^X_{TT[\s\s]_0}\cA^X_m$. At large spin, we find that $\frac{a_{-\ell}}{a_{\ell}}=1-\frac{4(2\De_\s-1)}{\ell}+O(\ell^{-2})$, and the first non-vanishing contribution is suppressed by $1/s^2$. As a result, the back-to-back tail of $F^{(2)}_{T,s}$ is $-2(2\De_\s-1)/s^2$ times the back-to-back tail of $F^{(1)}_{T,s}$. By \eqref{eq:partialwave_large_s}, this agrees with \eqref{eq:backtoback_FT2}.}
\be\label{eq:backtoback_FT2}
\left.\cF_T^{(2)}(\z)\right|_{\text{non-analytic}} \sim \frac{2B_T}{2\De_\s-\frac{1}{2}}(1-\z)^{2\De_\s-\frac{1}{2}},\qquad \frac{2B_T}{2\De_\s-\frac{1}{2}}=0.49544167(10).
\ee
Since the exponent is positive, this term is subleading compared to the analytic terms. Consequently, $\cF_T^{(2)}(\z)$ approaches a constant as $\z\to1$ which is not determined by this analysis.

For the $\s$ state, the leading family in the $T\x\s$ OPE is $[\s T]_{0,\ell}$, the double-twist family of the source and the detector themselves, with twist approaching $\De_\s+1$. This is similar to the $\<\s|\wL[\s]\wL[\s]|\s\>$ case considered above, where the generalized free OPE coefficients and their first-order corrections do not contribute to the EEC. The leading non-analytic term arises at second order in large-spin perturbation theory, from the product of the anomalous dimensions of $[\s T]_{0,\ell}$ due to the exchange of $\s$ and of $T$ in the crossed channels, which can be obtained from the lightcone bootstrap for $\<TT \s\s\>$. In particular, the exchange of $T$ in the channel $\s\s\to TT$ gives $\g^{(T)}_\ell\propto\ell^{-1}$ \cite{Li:2015itl}, and the exchange of $\s$ in the channel $\s T\to T\s$ gives $\g^{(\s)}_\ell\propto(-1)^\ell\ell^{-\De_\s}$ (see section~5.3 of \cite{Simmons-Duffin:2016wlq} for the analogous statements for scalar operators). The leading non-vanishing contribution comes from resumming the $\g^{(T)}_\ell\g^{(\s)}_\ell$ term, and the result is
\be\label{eq:backtoback_sigma}
\left.\cF_\s(\z)\right|_{\text{non-analytic}} \sim B_\s (1-\z)^{\De_\s-\frac{1}{2}},
\ee
where
\be\label{eq:B_sigma}
B_\s = \frac{3\,\De_\s^3\,\G(\De_\s)^2}{\pi^3\,c_T}\,\frac{2n_B}{n_B+n_F}\,\frac{\G(\frac12-\De_\s)}{\G(\De_\s-\frac12)} = -8.83477998(29).
\ee
However, this result is much less useful than \eqref{eq:backtoback_leading}. The exponent $\De_\s-\frac12=0.0181488023(33)$ is positive and very small, so over any accessible range of $\z$ the term \eqref{eq:backtoback_sigma} is indistinguishable from a constant plus $-B_\s(\De_\s-\tfrac12)\log\frac{1}{1-\z}$. Moreover, it is followed by subleading terms with nearby exponents, which behave in the same way. For example, the $[\s C_4]$ trajectory gives an exponent $\De_\s -1 +\frac{\tau_{C_4}}{2} \approx 0.029$, where $C_4$ is the leading spin-4 operator. Higher-order contributions from the anomalous dimension of $[\s T]_{0,\ell}$ can also give similar terms. We have not determined the coefficients of these subleading terms, and we do not resolve these issues in this work. As a result, our prediction for $\cF_\s$ very close to $\z=1$ has a large uncertainty, as we will see later in section~\ref{sec:EEC_plots}.

\subsection{Results}\label{sec:EEC_plots}

We are now ready to compute the EECs of the 3d Ising CFT in the $\s, \e, T$ states. We do so by combining the light-ray OPE, the $t$-channel block expansion, and the back-to-back analysis discussed above. To recap, the light-ray OPE gives an expansion around the $\z \to 0$ collinear limit, the $t$-channel block expansion gives the partial wave coefficients, and the back-to-back method predicts the leading non-analytic term in the $\z \to 1$ back-to-back limit. Below, we present a way of combining them in which each method is used where it is reliable.

However, each method has its own limitations. The light-ray OPE requires the analytic continuation of the CFT data to $J=3$. Since we only have the spectrum at even integer $J$, we need to estimate the $J=3$ data by doing an interpolation. Moreover, while it is easy to identify the leading Regge trajectory in the spectrum, it is not clear how to identify the subleading trajectories, which makes the subleading light-ray OPE contributions harder to obtain. The $t$-channel block expansion gives each partial wave coefficient as an infinite sum over the spectrum. Since we only have a finite part of the spectrum, the values we obtain are not exact, and they become less accurate for higher-$s$ partial waves. The back-to-back limit analysis gives the leading non-analytic term in the $\z \to 1$ limit, but we do not know the subleading non-analytic terms or the analytic terms (which for $\cF_\s$ and $\cF_T^{(2)}$ are larger than the non-analytic terms). We try to include the effects of these limitations, as well as several choices we make in the calculation, in a conservative error estimate, which we describe in appendix \ref{app:errors}. Still, our results should be viewed as non-rigorous estimates for the EECs.

\paragraph{The $t$-channel ansatz.} The main idea is as follows. We first construct an ansatz that reproduces the known leading collinear and back-to-back behavior, and impose that the partial wave coefficients of the ansatz agree with the prediction from the $t$-channel expansion. Taking the $\e$-state EEC as an example, we construct the following ansatz for the $\cF_\e(\z)$ function:
\be\label{eq:ansatz_epsilon_EEC}
C^{(t)}_\e(\z) = \cF_{\e,\text{lead}}(\z)+B_\e(1-\z)^{2\De_\s-\frac32}+\sum_{s=0}^{N}\p{2-\de_{s,0}}\,k_s\,R_{\e,s}\cos(s\th),
\ee
where $\th=\cos^{-1}(1-2\z)$. In the ansatz, we put in by hand the expected behavior near the collinear and back-to-back limits. The first term is the contribution of the leading Regge trajectory to the light-ray OPE \eqref{eq:LROPE_EEC_epsilon},
\be\label{eq:F_eps_lead}
\cF_{\e,\text{lead}}(\z) = c_T\, \l_{\e\e \cO_*}\, q_*\, K^{(\De_\e)}_{\De_*}\, f_{\De_*}(\z),
\ee
where $\l_{\e\e \cO_*}, q_*$, and $\De_*$ denote the OPE coefficients and the scaling dimension of the leading even-spin Regge trajectory, which contains the stress tensor at $J=2$ and the double-twist operators $[\s\s]_{0,J}$ at $J=4,6,\ldots$, analytically continued to $J=3$. These quantities are obtained by interpolating the even-spin spectrum data in $J$. For the scaling dimension, we find $\De_* = 4.015909(54)$, and for the coefficients we have $c_T\, \l_{\e\e \cO_*}\, q_*\, K^{(\De_\e)}_{\De_*}=0.012287(63)$. (More details are given in appendix~\ref{app:errors}.) The second term is the leading back-to-back term \eqref{eq:backtoback_leading}, with $B_\e$ given in \eqref{eq:B_coefficients}. The third term in the ansatz is a sum over partial waves up to $s=N$, with a factor $k_s$ that implements the smearing that suppresses large-$s$ partial wave contributions. We choose the smearing kernel such that $k_s$ is given by
\be\label{eq:smearing_kernel}
k_s = \frac{c_1^2\,e^{-\frac12\p{c_2 s/N}^2}-c_2^2\,e^{-\frac12\p{c_1 s/N}^2}}{c_1^2-c_2^2}\x
\begin{cases}
1, & s\leq \frac{N}{2},\\[2pt]
\p{1+\exp\p{\frac{1}{1-x_s}-\frac{1}{x_s}}}^{-1}, & \frac{N}{2}<s\leq N,
\end{cases}
\ee
with $x_s=\frac{s-N/2}{N/2+1}$, $(c_1,c_2)=(3.5,2.5)$, and $N=30$ for $\cF_\e$.

Furthermore, in the sum over partial waves, we fix the coefficients $R_{\e,s}$ by imposing that the partial wave coefficients of $C^{(t)}_\e(\z)$ (without smearing) agree with the prediction from the $t$-channel block expansion given in \eqref{eq:tchannel_scalar}. So, we have
\be\label{eq:R_eps_def}
R_{\e,s} = F_{\e,s} - \int_0^\pi\frac{d\th}{\pi}\,\cos(s\th)\left[\cF_{\e,\text{lead}}(\z)+B_\e(1-\z)^{2\De_\s-\frac32}\right].
\ee
Here, $F_{\e,s}$ is computed from \eqref{eq:tchannel_scalar} using the $n_\text{max}=26$ dataset with conservative assumptions described in section~\ref{sec:extraction}. We identify each stable cluster, compute its contribution to \eqref{eq:tchannel_scalar} for each spectrum, and sum the medians of these contributions over all the operators with spin $\ell_\cO\leq48$. The contribution of the operators with higher spin is estimated by an extrapolation in spin. The integral in \eqref{eq:R_eps_def} is the partial wave coefficient of the first two terms of the ansatz, which can be computed exactly.

For the other four functions, we use the same ansatz with the following changes. For $\cF_T^{(1)}$, $\cF_T^{(2)}$ and $\cG$, the first term is replaced by the contribution of the leading Regge trajectory to the corresponding light-ray OPE formulas given in \eqref{eq:LROPE_EEC_T}, and their coefficients are obtained by interpolating to $J=3$ their ratios to the coefficient in $\cF_\e$. The back-to-back term is given by \eqref{eq:backtoback_leading} for $\cF_T^{(1)}$ and $\cG$, and by \eqref{eq:backtoback_FT2} for $\cF_T^{(2)}$, and we take $N=24$ in these three cases. 

For $\cF_\s$, we take $N=21$, and the leading light-ray OPE term is given by \eqref{eq:LROPE_EEC_sigma}. Unlike the other cases, we choose to allow the back-to-back term to contain a subleading contribution,\footnote{In the language of the previous subsection, the additional term comes from the next order of large-spin perturbation theory for $[\s T]_{0,\ell}$. In particular, the $(\g^{(\s)}_\ell)^3\log^3u$ term is suppressed by $\ell^{-(2\De_\s-1)}$ relative to the leading term, which raises the exponent by $\De_\s-\frac12$.}
\be\label{eq:ansatz_sigma_b2b}
B_\s(1-\z)^{\De_\s-\frac12}+(1-\z)^{2\De_\s-1}\p{b_1+b_2\log\frac{1}{1-\z}},
\ee
with $B_\s$ given in \eqref{eq:B_sigma}. The reason for introducing this additional term is that the back-to-back tail of the leading term $B_\s(1-\z)^{\De_\s-\frac12}$ alone differs a lot from the part of $F_{\s,s}$ with $(-1)^s$, which even has the opposite sign for $8 \leq s \leq N$. (In contrast, for EECs with back-to-back divergences such as $\cF_\e, \cF_T^{(1)}, \cG$, the difference is less than $0.5 \%$ in this range.) This is because the exponents in the leading and subleading terms differ only by $\De_\s-\frac12$, which makes the two terms nearly degenerate, and they cannot be easily separated. With the additional subleading term, the remainder coefficient $R_{\s,s}$ is given by
\be\label{eq:R_sigma_def}
R_{\s,s} = F_{\s,s} - \int_0^\pi\frac{d\th}{\pi}\,\cos(s\th)&\left[\cF_{\s,\text{lead}}(\z)+B_\s(1-\z)^{\De_\s-\frac{1}{2}}\right. \nn \\
&\left.+(1-\z)^{2\De_\s-1}\p{b_1+b_2\log\frac{1}{1-\z}}\right].
\ee
We then determine $b_1$ and $b_2$ by a weighted least-squares fit that minimizes $R_{\s,s}$ for $8<s\leq N$.

\paragraph{The collinear region.} The ansatz \eqref{eq:ansatz_epsilon_EEC} provides a good approximation for the EEC which agrees with the leading term of the light-ray OPE \eqref{eq:LROPE_EEC_epsilon}, the $t$-channel block expansion \eqref{eq:tchannel_scalar} (modulo smearing), and the back-to-back prediction \eqref{eq:backtoback_leading}. However, we find that the approximation becomes worse and worse as we approach the $\z \to 0$ collinear limit. The reason is that the light-ray OPE predicts that the leading collinear divergence is $\z^{\frac{\De_* - 5}{2}} \sim \z^{-0.492}$, which corresponds to a very slow $s^{-0.0159}$ decay for the partial wave coefficient, and one needs partial waves with large $s$ to produce this divergence at small $\z$. On the other hand, the ansatz involves only partial waves up to $s=N$, and thus becomes very sensitive to the leading light-ray term, and we observe that the error of $\cF_{\e,\text{lead}}(\z)$ gets amplified by up to a factor of about $35$ at small $\z$.\footnote{The error of $\cF_{\e,\text{lead}}(\z)$ comes from both the interpolation to $J=3$ and the mismatch between the collinear tail of $\cF_{\e,\text{lead}}(\z)$ and the $t$-channel partial wave coefficients at large $s$. See appendix \ref{app:errors} for more details.} Roughly speaking, the approximation becomes bad for $\th \lesssim O(1)/N$.\footnote{The same effect also exists near $\z=1$, but the effect is much smaller since the exponent $2\De_\s-\frac{3}{2}$ is further away from $-\frac{1}{2}$.} On the other hand, we also know that the light-ray OPE is the accurate description of the EEC in the collinear limit. Therefore, for small enough $\z$, we decide to simply not impose the $t$-channel block expansion, and just use the light-ray OPE formula.

More precisely, near the collinear limit we consider
\be\label{eq:F_eps_LR}
\cF_{\e,\text{LR}}(\z) = \cF_{\e,\text{lead}}(\z)+\cS_\e(\z),
\ee
where $ \cF_{\e,\text{lead}}(\z)$ is the same leading light-ray OPE contribution, and $\cS_\e(\z)$ is the contribution of all the subleading Regge trajectories in \eqref{eq:LROPE_EEC_epsilon}. Away from very small $\z$, we find that it is important to include these subleading contributions. However, as discussed earlier, we cannot reliably identify the subleading Regge trajectories in our spectrum. Therefore, to obtain $\cS_\e(\z)$, we simply consider the total contribution of all the operators not on the leading trajectory for a given $J$, and interpolate that to $J=3$. To be more precise, we define
\be\label{eq:subleading_interpolation}
\cT_\e(J,\z) = c_T\sum_{\substack{\text{subleading $\cO$} \\ \ell_\cO = J}}\l_{\e\e\cO}\,q^{(J)}_{\cO}\,\frac{N_\e(\tau_\cO,3)}{N_\e(\tau_\cO,J)}\,K^{(\De_\e)}_{\tau_\cO+3}\,f_{\tau_\cO+3}(\z),\quad \cS_\e(\z) = \left.\frac{\cT_\e(J,\z)}{J-2}\right|_{J\to 3}.
\ee
Here, $q^{(J)}_\cO$ is the generalization of $q_i$ in \eqref{eq:pi_def} to general spin $J$, which is the coefficient of the tensor structure $H_{13}^2H_{23}^2V_3^{J-4}$ in $\<\hat T\hat T\cO\>$. The function $\cT_\e(J,\z)$ is defined such that its value at $J=3$ agrees with the contributions from the subleading trajectories in the light-ray OPE formula \eqref{eq:LROPE_EEC_epsilon}. In the summand, we have additionally introduced a ratio $N_\e(\tau,3)/N_\e(\tau,J)$ such that $\cT_\e(J,\z)$ is a slowly-varying function of $J$, which reduces the error from the interpolation. The normalization factor $N_\e(\tau,J)$ is modeled by the OPE coefficients of mean field theory and of the free scalar theory. Moreover, it turns out that $q^{(J)}_\cO$ vanishes identically for spin-2 operators, and we build in this zero by interpolating $\cT_\e(J,\z)/(J-2)$ from the lowest even spins $J=4,6,8,\ldots$ to $J=3$, using polynomial and rational interpolations. The same procedure is used for the other four functions. More details can be found in appendix~\ref{app:errors}.

\paragraph{The switch-over region.} Finally, we stitch together the $t$-channel ansatz \eqref{eq:ansatz_epsilon_EEC} and the light-ray OPE \eqref{eq:F_eps_LR} in the following way: let $\z_s$ be the largest $\z<0.3$ at which the error of $\cF_{\e,\text{LR}}$ is not larger than the error of $C^{(t)}_\e$. We then choose a switch-over region whose endpoints are given by $\z_\text{up}=\min(2\z_s,0.3)$ and $\z_\text{lo}=\z_\text{up}/4$. Within this window, we interpolate between $\cF_{\e,\text{LR}}$ and $C^{(t)}_\e$ with a smooth step function in $\log\z$,
\be\label{eq:switch_function}
w(\z)=\p{1+\exp\p{\frac{1}{1-x}-\frac{1}{x}}}^{-1},\qquad x=\frac{\log(\z/\z_\text{lo})}{\log(\z_\text{up}/\z_\text{lo})},
\ee
which decreases from $1$ at $\z=\z_\text{lo}$ to $0$ at $\z=\z_\text{up}$. Our final estimate for the EEC in the $\e$ state is then given by
\be\label{eq:F_eps_final}
\cF_\e(\z) =
\begin{cases}
\cF_{\e,\text{LR}}(\z), & \z\leq\z_\text{lo},\\[2pt]
w(\z)\,\cF_{\e,\text{LR}}(\z)+\p{1-w(\z)}\,C^{(t)}_\e(\z), & \z_\text{lo}<\z<\z_\text{up},\\[2pt]
C^{(t)}_\e(\z), & \z\geq\z_\text{up}.
\end{cases}
\ee
The other four functions are constructed in the same way.

\begin{figure}[t]
\centering
\includegraphics[width=\textwidth]{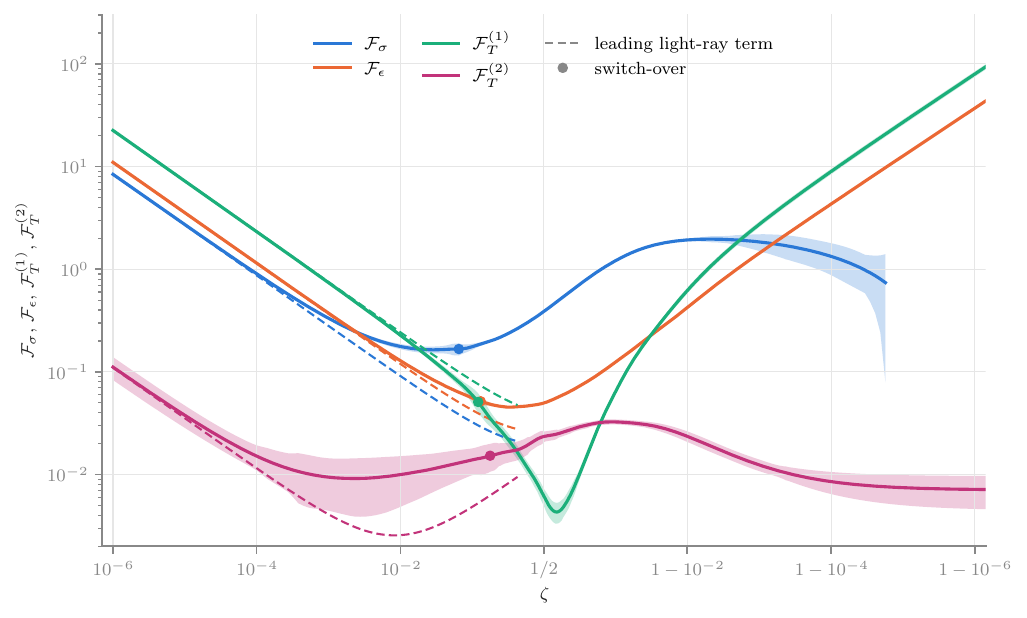}
\caption{\label{fig:EEC_curves}The functions $\cF_\s$, $\cF_\e$, $\cF_T^{(1)}$, $\cF_T^{(2)}$ with their error bands (shaded). The vertical axis is plotted in $\log$ scale. The horizontal axis is linear in $\log\frac{\z}{1-\z}$, so that in the collinear limit it goes like $\log(\z)$, and in the back-to-back limit it goes like $-\log(1-\z)$. The dashed lines show the leading term of the light-ray OPE alone for $\z<0.3$, and the dots mark the centers of the switch-over regions. Near the collinear limit, all the curves have the same slope $\frac{\De_{*}-5}{2}$ due to the universal light-ray OPE. Near the back-to-back limit, $\cF_\e$ and $\cF_T^{(1)}$ have slope $-2\De_\s + \frac{3}{2}$, while $\cF_T^{(2)}$ approaches a constant. $\cF_\s$ also approaches a constant, but only extremely slowly, due to the small exponent $\De_\s-\frac{1}{2}$ in \eqref{eq:backtoback_sigma}, so this is not visible in the plot. It is not shown for $1-\z<1.6\x10^{-5}$, where its relative error becomes larger than $100\%$.}
\end{figure}

\begin{figure}[t]
\centering
\includegraphics[width=0.8\textwidth]{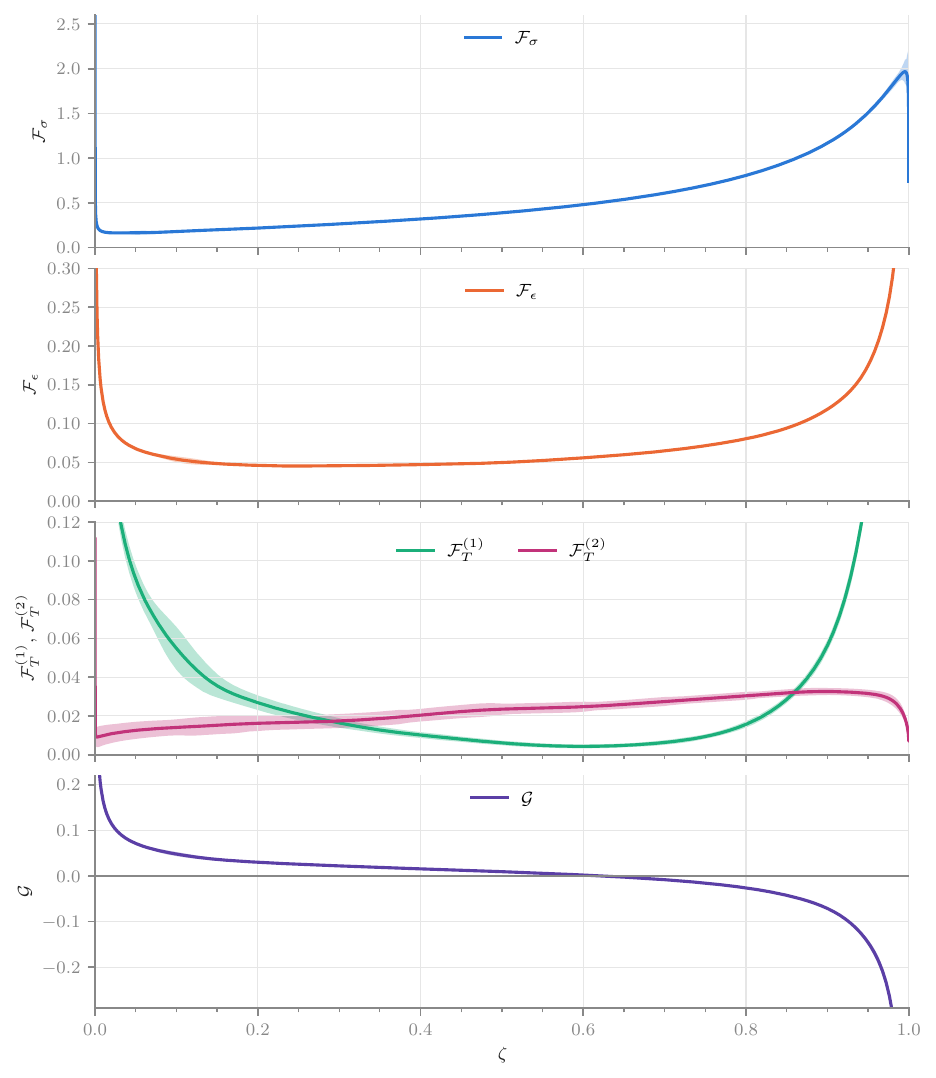}
\caption{\label{fig:EEC_curves_linear}The five functions,  $\cF_\s$, $\cF_\e$, $\cF_T^{(1)}$, $\cF_T^{(2)}$, and $\cG$, with their error bands on a linear scale in $\z$. All five functions have the same power-law divergence at $\z=0$ ($\cF_T^{(2)}$ with a very small coefficient), and $\cF_\e$, $\cF_T^{(1)}$ and $\cG$ diverge at $\z=1$.}
\end{figure}

\paragraph{The EEC curves.} Our results for the five functions, with their error bands, are shown in figure~\ref{fig:EEC_curves} and figure~\ref{fig:EEC_curves_linear}. In figure~\ref{fig:EEC_curves}, we plot the four positive functions, $\cF_\s, \cF_\e, \cF_T^{(1,2)}$, where the horizontal axis is in the $\log\frac{\z}{1-\z}$ scale, such that power-law divergences become straight lines in both the collinear and the back-to-back limits. In figure~\ref{fig:EEC_curves_linear}, we plot all five functions in linear scale. Let us comment on some of their features.

In the collinear limit, all five functions have the same power law $\z^{\frac{\De_*-5}{2}}$ due to the universal light-ray OPE, which is independent of the state. The leading coefficient, however, depends on the state. Interestingly, we find that for $\cF_T^{(2)}$ this coefficient is surprisingly small (more than $200$ times smaller than the coefficient of $\cF_T^{(1)}$) because of a huge cancellation between the coefficients of the $f_{\De_*}^{(0)}$ and $f_{\De_*}^{(4)}$ celestial blocks. As a result, in $\cF_T^{(2)}$ the subleading light-ray terms are larger than the leading term for $\z \gtrsim 6\times 10^{-4}$, which also makes the error band of $\cF_T^{(2)}$ near the collinear region much bigger than those of the other functions.

In the back-to-back limit, the behavior depends on the state. For $\cF_\e$, $\cF_T^{(1)}$ and $\cG$ we know the leading singularity \eqref{eq:backtoback_leading}, and all three functions diverge with the same power $2\De_\s-\frac{3}{2}$. For $\cF_T^{(2)}$ the leading term vanishes, and the first non-analytic term \eqref{eq:backtoback_FT2} has a positive exponent $2\De_\s-\frac{1}{2}$, so it is less important than the analytic terms. Hence, $\cF_T^{(2)}$ approaches a constant in the $\z \to 1$ limit. Numerically, the positive exponent $2\De_\s-\frac{1}{2}$ is far enough from $0$ that from the $t$-channel ansatz we are able to obtain $\cF_T^{(2)}(1)=0.0071(26)$. For $\cF_\s$, the non-analytic term \eqref{eq:backtoback_sigma} has a very small positive exponent $\De_\s-\frac{1}{2}$, and it is followed by other terms with nearby exponents. In this case the partial wave coefficients do not determine the constant term at $\z=1$, and the error grows as $\z\to1$. We therefore only show the curve for $1-\z\geq 1.6\x10^{-5}$, where the relative error is below $100\%$.

It is interesting to compare these results with the EEC in conformal gauge theories such as $\cN=4$ SYM (see e.g.\ \cite{Moult:2025nhu,Dempsey:2025yiv}). At zero coupling, the source creates two free particles, and the EEC is a sum of two $\de$-functions at $\z=0$ and $\z=1$. At weak coupling they become narrow peaks, and the EEC is small at generic angles. At strong coupling, on the other hand, the energy is distributed uniformly on the celestial sphere \cite{Hofman:2008ar}, and the EEC is constant up to small corrections, which in our normalization corresponds to $\cF(\z)=1$. The 3d Ising CFT has no small parameter, but its EECs in the $\e$ state ($\cF_\e$) and one of the $T$ states ($\cF_T^{(1)}$) resemble the weakly-coupled case: they are concentrated near the collinear and back-to-back limits, and are much smaller at generic angles. The reason is that the exponents at both endpoints are close to $-\frac12$, the value at which the power laws turn into $\de$-functions. One difference from gauge theories is that the back-to-back divergence here is a pure power law, while in gauge theories it is controlled by Sudakov double logarithms and eventually goes to a constant \cite{Dokshitzer:1999sh, Belitsky:2013ofa, Korchemsky:2019nzm, Chen:2026lic}. On the other hand, for $\cF_\s$ and $\cF_T^{(2)}$, the behaviors are different. Neither of them has a back-to-back peak, and the EECs are more slowly-varying functions of the angle. For $\cF_T^{(2)}$, we also see that the collinear divergence starts to dominate at a much smaller value of $\z$ due to its small coefficient. It would be interesting to understand better the causes of these different features of $\cF_\s$ and $\cF_T^{(2)}$.

Finally, we have checked that our results satisfy the general constraints discussed in section \ref{sec:eec_general}. The Ward identities \eqref{eq:EEC_Ward_partialwavecoeffs_1} and \eqref{eq:EEC_Ward_partialwavecoeffs_2} hold exactly for the $t$-channel partial wave coefficients, but they are not built into the final curves, which use the light-ray OPE at small $\z$. Computing the partial wave coefficients with $s\leq3$ of the final curves, we find that all the Ward identities are satisfied within the estimated errors. 

\begin{figure}[t]
\centering
\includegraphics[width=0.7\textwidth]{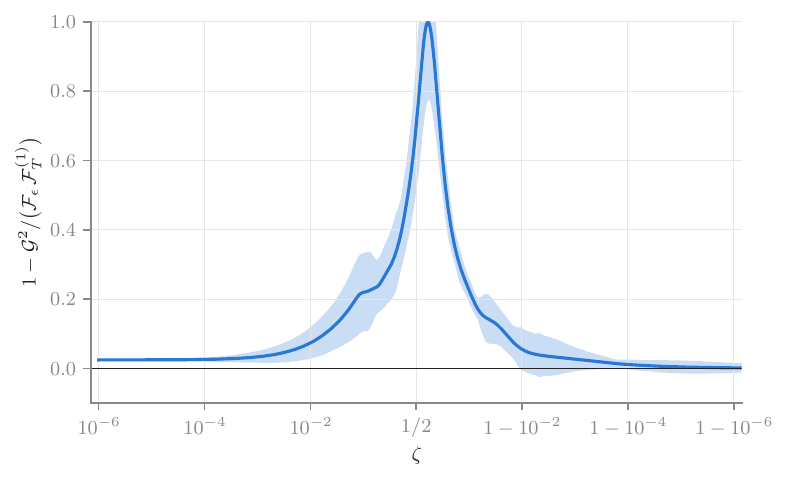}
\caption{\label{fig:EEC_positivity}The combination $1-\cG^2/(\cF_\e\cF_T^{(1)})$ with its error band, on the horizontal scale of figure~\ref{fig:EEC_curves}. Pointwise positivity of the EEC requires it to be non-negative. The error band is obtained by applying each variation of appendix~\ref{app:errors} to the three functions at the same time. The curve reaches $1$ at the zero of $\cG$, approaches $0.024$ as $\z\to0$, and goes to zero as $\z\to1$.}
\end{figure}

For pointwise positivity \eqref{eq:pointwise_positivity_constraints}, the functions $\cF_\s$, $\cF_\e$, $\cF_T^{(1)}$ and $\cF_T^{(2)}$ are positive including their error bands, as can be seen in figure~\ref{fig:EEC_curves}. The remaining condition is $\cF_\e\cF_T^{(1)}\geq\cG^2$, and in figure~\ref{fig:EEC_positivity} we plot the combination $1-\cG^2/(\cF_\e\cF_T^{(1)})$, and find that it is indeed positive for all $\z$. It is close to $1$ near $\z\approx0.625$, where $\cG$ changes sign, and it becomes small near both endpoints. In the collinear limit, it approaches $0.024(3)$, which can be computed from the leading light-ray OPE coefficients of $\cF_\e, \cF_T^{(1)}$, and $\cG$. In the back-to-back limit it goes to zero, since the leading terms \eqref{eq:backtoback_leading} saturate the condition exactly. Near $\z=1$, the result is sensitive to the subleading back-to-back terms, which we do not control, and for $\z>0.99$ the error band extends slightly below zero. It would be interesting to see if we can shrink the error band further by directly imposing pointwise positivity when constructing the curves. Conversely, one could ask whether imposing the positivity of $1-\cG^2/(\cF_\e\cF_T^{(1)})$ in the back-to-back limit can lead to useful constraints on the CFT data.

We have also checked that the partial wave coefficients of the final curves satisfy the unitarity conditions $F_{\s,s}\geq0$ and $M_s\succeq0$ in \eqref{eq:EEC_unitarity_matrix}. For $s=1$, $F_{\s,1}$ and the first two rows and columns of $M_1$ vanish by the Ward identities. The conditions \eqref{eq:EEC_event_bound} are satisfied as well. The constraints for scalar states are closest to being saturated at $s=2$, where $F_{\s,2}+F_{\s,3}=0.798(7)$ and $F_{\e,2}+F_{\e,3}=0.958(3)$. For the matrix condition in \eqref{eq:EEC_event_bound}, the smallest eigenvalue of the difference of the two sides is positive for all $s$. In units of its error, it is closest to zero at $s=1$ where the smallest eigenvalue is $0.024(23)$.

\section{Discussion}

In this work, we used the extremal functional method to estimate the spectrum of the 3d Ising CFT from the $\{\s,\e,T\}$ system, fed those estimates back into the bootstrap as self-consistent gap assumptions, and pushed the computation to derivative order $\Lambda=51$. The result is a set of determinations of the leading scaling dimensions and OPE coefficients that are nearly an order of magnitude more precise than those of~\cite{Chang:2024whx}, together with a collection of extremal spectra that we used to compute four-point functions and energy-energy correlators. Along the way, we learned some lessons about what the numerical bootstrap can and cannot presently tell us about the spectrum of a CFT.

The first lesson is that extremal spectra should be interpreted with care. Operators with low dimension appear to be robust: for $\De\lesssim 10$, our spectra agree between $n_\text{max}=22$ and $n_\text{max}=26$, they agree with the $\{\s,\e\}$ system~\cite{Simmons-Duffin:2016wlq} at the level of $0.3\%$ or better, and they mostly agree with fuzzy sphere results where those are available. The leading-twist trajectories are robust as well. The trouble occurs at subleading twist. The trajectory identified as $[\e\e]_0$ in~\cite{Simmons-Duffin:2016wlq} sits in between two trajectories of the $\{\s,\e,T\}$ system, which appear to be $[\e T]_0$ and $[\e\e]_0$, and the difference is much larger than the statistical spread within either system. A natural interpretation is that when several trajectories mix, and the system of correlators at hand cannot tell them apart, the numerical bootstrap does not resolve the individual operators. Instead, it finds a smaller number of effective operators that reproduce their combined, or ``average,'' contribution to the crossing equations. We see no reason why the $\{\s,\e,T\}$ system should be immune to this problem. The same region of the spectrum should contain multi-twist operators like $[\s\s\s\s]_0$, which presumably mix with the double-twist trajectories that we do see, and which four-point functions of $\s$, $\e$, and $T$ may never completely resolve.

We re-emphasize that the extremal functional method is not rigorous. The 3d Ising CFT lives in the interior of the allowed region, while extremal spectra come from its boundary. In section~\ref{sec:extremal-failures}, we conjectured that extremal spectra interpolate between a well-constrained spectrum at low dimension and the double-twist towers of the external operators at large spin. It would be very interesting to make this precise, and more generally to find a criterion for when an operator in an extremal spectrum can be trusted. In the meantime, agreement between different systems of correlators is a useful (though not foolproof) diagnostic, and individual operators can be checked using rigorous methods, as in~\cite{Reehorst:2021hmp}. It would also be interesting to revisit the lightcone bootstrap analysis of~\cite{Simmons-Duffin:2016wlq} with $[\e T]_0$ and $[TT]_0$ included in the twist Hamiltonian, now that we have numerical data for these families, and to compare with the Lorentzian inversion formula~\cite{Caron-Huot:2017vep} in the spirit of~\cite{Caron-Huot:2020ouj,Liu:2020tpf}. To truly resolve multi-twist operators, we may need much larger systems of correlators, or perhaps higher-point functions~\cite{Poland:2023vpn,Harris:2024nmr}.

A more encouraging lesson is that extremal spectra, noisy as they are, can be put to work. Placing gaps slightly below our estimates for the lowest operator in each channel with spin $\ell\leq 5$ shrinks the island by roughly a factor of four at fixed derivative order. This is a bigger gain than we get from increasing the derivative order from $\Lambda=43$ to $\Lambda=51$, which gives another factor of two. Of course, the resulting determinations are only as trustworthy as the assumptions that go into them, and it would be nice to justify our gaps rigorously, for example by bounding them directly using navigator methods~\cite{Reehorst:2021ykw}. One could also imagine iterating: compute an island, extract spectra, tighten the gaps, and repeat. Here there is a tension. Gaps that sit close to physical operators are good for shrinking the island, but they are bad for extracting spectra, since they trigger the sharing effect. This is why our spectrum estimates come from conservative assumptions, even though our most precise island comes from aggressive ones. It would be interesting to understand whether one can have both.

Our spectra also let us estimate energy-energy correlators in the 3d Ising CFT, by combining the light-ray OPE near the collinear limit, the $t$-channel block expansion in the bulk, and a computation of the leading behavior in the back-to-back limit. These estimates raise several natural questions. Firstly, can we understand the back-to-back limit more systematically? We used only the leading non-analytic term, whose derivation from the double lightcone limit of the four-point function relies on assumptions that we have not proven. For $\cF_\s$, this term is followed by others with nearly degenerate exponents, whose coefficients we have not determined. For both $\cF_\s$ and $\cF_T^{(2)}$, the analysis does not fix the constant term at $\z=1$. Secondly, can we estimate the subleading-twist contributions to the light-ray OPE, even though we cannot easily resolve individual Regge trajectories? This is the same difficulty that we encountered in the local operator spectrum. We expect that the EEC, like the crossing equations, is mostly sensitive to suitably averaged data. Instead of estimating the EEC from an approximate spectrum, it would be interesting to bound it directly, following~\cite{Dempsey:2025yiv}.

\section*{Acknowledgements}

We thank Alexandre Homrich for initial collaboration on the 3d Ising EEC computation. We thank Hao Chen, Liam Fitzpatrick, Yin-Chen He, Johan Henriksson, Emanuel Katz, Wei Li, Dalimil Maz\'a\v c, Ian Moult, Slava Rychkov, Balt van Rees, Matthew T. Walters, and Hua Xing Zhu for discussions. This material is based upon work supported by the U.S.\ Department of Energy, Office of Science, Office of
High Energy Physics, under Award Numbers DE-SC0011632 (DSD) and DE-SC0017660 (DP). The work of RSE is supported by Simons Foundation grant 915279 (IHES), Department of Energy grant DE-SC0007859, and a Leinweber Postdoctoral Fellowship from the University of Michigan. The work of PK is funded by UK Research and Innovation (UKRI) under the UK government's Horizon Europe funding Guarantee [grant number EP/X042618/1] and by the Science and Technology Facilities Council [grant number ST/X000753/1]. CHC is supported by a Kadanoff fellowship at the University of Chicago. This work used:
\begin{itemize}
    \item The Expanse cluster at the San Diego Supercomputing Center (SDSC) through allocation PHY190023 from the Advanced Cyberinfrastructure Coordination Ecosystem: Services \& Support (ACCESS) program, which is supported by National Science Foundation grants \#2138259, \#2138286, \#2138307, \#2137603, and \#2138296. 
    \item The DiRAC Memory Intensive service Cosma8 at Durham University, managed by the Institute for Computational Cosmology on behalf of the STFC DiRAC HPC Facility (www.dirac.ac.uk). The DiRAC service at Durham was funded by BEIS, UKRI and STFC capital funding, Durham University and STFC operations grants. DiRAC is part of the UKRI Digital Research Infrastructure.
\end{itemize}

\section*{Human/AI Statement}

As mentioned in the introduction, the numerical bootstrap computations in this work were performed by the human authors in 2025, without the use of AI tools. Initial analysis of the extremal spectra was carried out by hand including clustering and identification of operators. Ideas for computing the EEC using a combination of the light-ray OPE and the $t$-channel block expansion were developed by the human authors.

However, our subsequent work compiling and processing the results was done with significant AI assistance, in particular from Claude Opus 4.8, Opus 5.5, and Fable 5.2. AI was used to compute the EEC in the light-ray OPE region, and in the bulk using the $t$-channel expansion, and to stitch them together to give the curves in section~\ref{sec:EEC_plots}. AI performed an analysis of the back-to-back region of the EEC and its relationship to the double lightcone limit of correlators, resulting in the functional form used in our fits. AI prepared the plots of the four-point functions and the website \correlatorsite\ hosting them. AI was used for the final clustering analysis of the extremal spectra, to prepare plots and tables for the draft, and for light editing.

\section*{Data Availability Statement}

The extremal spectra underlying this work, together with the outputs of our clustering and alignment analyses, are openly available on Zenodo at \href{https://doi.org/10.5281/zenodo.25297979}{doi:10.5281/zenodo.25297979}, and interactive plots of the four-point functions of $\s$, $\e$, and $T$, and of the extremal spectra, are available at \correlatorsite.

\newpage
\appendix

\section{Tables of operators}
\label{app:spectrum-tables}

In this appendix we list the operators with spin $\ell\leq 10$ in our extremal spectra, one table per sector of space parity and $\Z_2$ charge. Each row is a single operator, identified across the datasets as described in section~\ref{sec:extraction}. The columns are:
\begin{itemize}
    \item $\ell$: the spin;
    \item $\De_{22}$, $\De_{26}$: the scaling dimension in the conservative $n_\text{max}=22$ and $n_\text{max}=26$ datasets, and $\De_{26}^{\rm a}$: in the aggressive $n_\text{max}=26$ dataset. The value is the mean over the samples of the dataset and the number in parentheses is the standard deviation, in units of the last quoted digits. Only operators with standard deviation below $0.03$ are listed. For $\s$ and $\e$ these are the external dimensions of the samples, and $\De_T=3$ exactly;
    \item $\De_{\s\e}$: the scaling dimension and error from the $\s,\e$ system~\cite{Simmons-Duffin:2016wlq};
    \item traj.: the Regge trajectory to which we assign the operator;
    \item description: the name of the operator in~\cite{Simmons-Duffin:2016wlq}, if it has one, followed by our tentative interpretation.
\end{itemize}
A dash means that the operator was not found in the corresponding dataset.

Table~\ref{tab:lowestdim}, at the end of this appendix, lists selected operators together with their OPE coefficients, in the notation explained in section~\ref{sec:results-other-comparison}.

\begingroup
\footnotesize
\setlength{\tabcolsep}{3pt}
\edef\spectrumtablerule{\the\arrayrulewidth}
\ifdefined\captionsetup\captionsetup{position=below}\fi  
\begin{longtable}{|c|llll|l>{\raggedright\arraybackslash}p{3.4cm}|}
\hline
$\ell$ & $\De_{22}$ & $\De_{26}$ & $\De_{26}^{\rm a}$ & $\De_{\s\e}$ & traj. & description \\
\hline
\endhead
\endfoot
\hline
\caption{Operators with $\ell\leq10$ in the parity-even $\mathbb{Z}_2$-even sector; notation as described in the text.}\label{tab:spectrum-Peven_Zeven}\\
\endlastfoot
0 & 1.41262529(16) & 1.412625252(23) & 1.412625251(26) & 1.412625(10) &  & $\e$ \\*
\hhline{|~|----|--|}\noalign{\nobreak}
 & 3.8296117(33) & 3.82961043(45) & 3.82961042(73) & 3.82968(23) & $[\sigma\sigma]_1$ & $\e'$; $\phi^4$ or $[\sigma,\sigma]_{1,0}$ \\*
\hhline{|~|----|--|}\noalign{\nobreak}
 & 6.88534(85) & 6.88502(10) & 6.88493(11) & 6.8956(43) &  & $\phi^6$ \\*
\hhline{|~|----|--|}\noalign{\nobreak}
 & 7.231089(29) & 7.2310833(49) & 7.2310811(60) & 7.2535(51) &  & $\square^2\phi^4$ \\*
\hhline{|~|----|--|}\noalign{\nobreak}
 & 8.371801(15) & 8.3718005(46) & 8.3717946(45) & -- &  &  \\*
\hhline{|~|----|--|}\noalign{\nobreak}
 & -- & 10.303(11) & 10.290(19) & -- &  &  \\*
\hhline{|~|----|--|}\noalign{\nobreak}
 & 11.1379(41) & 11.1355(26) & 11.1342(33) & -- &  &  \\
\noalign{\global\arrayrulewidth=0.8pt}\hhline{-------}
\noalign{\global\arrayrulewidth=\spectrumtablerule\penalty0}
2 & 3 & 3 & 3 & 3 & $[\sigma\sigma]_0$ & $T_{\mu\nu}$ \\*
\hhline{|~|----|--|}\noalign{\nobreak}
 & 5.5093423(17) & 5.50934274(47) & 5.5093446(19) & 5.50915(44) & $[\sigma\sigma]_1$ & $T'_{\mu\nu}$; $\partial^2\phi^4$ or $[\sigma,\sigma]_{1,2}$ \\*
\hhline{|~|----|--|}\noalign{\nobreak}
 & 7.0753310(88) & 7.0753275(73) & 7.0753347(28) & 7.0758(58) &  & $\partial^2 \square\phi^4$ \\*
\hhline{|~|----|--|}\noalign{\nobreak}
 & 8.6018(45) & 8.6012(31) & 8.5984(31) & -- &  &  \\*
\hhline{|~|----|--|}\noalign{\nobreak}
 & 9.14683(35) & 9.14661(24) & 9.14647(18) & -- &  &  \\*
\hhline{|~|----|--|}\noalign{\nobreak}
 & 10.21562(43) & 10.21530(32) & 10.21491(47) & -- &  &  \\*
\hhline{|~|----|--|}\noalign{\nobreak}
 & 10.979(11) & 10.9676(67) & 10.9644(55) & -- &  &  \\*
\hhline{|~|----|--|}\noalign{\nobreak}
 & -- & 12.050(13) & 12.048(22) & -- &  &  \\*
\hhline{|~|----|--|}\noalign{\nobreak}
 & 13.093(19) & -- & 13.069(24) & -- &  &  \\
\noalign{\global\arrayrulewidth=0.8pt}\hhline{-------}
\noalign{\global\arrayrulewidth=\spectrumtablerule\penalty0}
3 & 9.490(29) & 9.468(25) & -- & -- &  &  \\*
\hhline{|~|----|--|}\noalign{\nobreak}
 & -- & 11.366(21) & -- & -- &  &  \\*
\hhline{|~|----|--|}\noalign{\nobreak}
 & -- & 13.715(28) & 13.688(19) & -- &  &  \\
\noalign{\global\arrayrulewidth=0.8pt}\hhline{-------}
\noalign{\global\arrayrulewidth=\spectrumtablerule\penalty0}
4 & 5.022621929(19) & 5.0226219175(36) & 5.0226219170(37) & 5.022665(28) & $[\sigma\sigma]_0$ & $C_{\mu\nu\rho\s}$; $\partial^4\phi^2$ or $[\sigma,\sigma]_{0,4}$ \\*
\hhline{|~|----|--|}\noalign{\nobreak}
 & 6.41783967(60) & 6.41783757(37) & 6.41783696(35) & 6.42065(64) & $[\epsilon T]_0?$ & $\partial^4\phi^4$ \\*
\hhline{|~|----|--|}\noalign{\nobreak}
 & 7.3829851(38) & 7.3829819(10) & 7.3829842(26) & 7.38568(28) & $[\sigma\sigma]_1$ & $\partial^4\phi^4$ or $[\sigma,\sigma]_{1,4}$ \\*
\hhline{|~|----|--|}\noalign{\nobreak}
 & 8.169244(40) & 8.1692547(37) & 8.169260(13) & -- &  &  \\*
\hhline{|~|----|--|}\noalign{\nobreak}
 & -- & -- & -- & 8.9410(99) &  &  \\*
\hhline{|~|----|--|}\noalign{\nobreak}
 & 9.02538(13) & 9.025373(44) & 9.025439(96) & -- &  &  \\*
\hhline{|~|----|--|}\noalign{\nobreak}
 & 9.685(10) & 9.6668(97) & 9.677(15) & -- &  &  \\*
\hhline{|~|----|--|}\noalign{\nobreak}
 & 10.0392(50) & 10.027(12) & 10.0399(12) & -- &  &  \\*
\hhline{|~|----|--|}\noalign{\nobreak}
 & 10.6697(32) & 10.6703(56) & 10.6760(53) & -- &  &  \\*
\hhline{|~|----|--|}\noalign{\nobreak}
 & 11.093(10) & 11.096(11) & 11.0915(46) & -- &  &  \\*
\hhline{|~|----|--|}\noalign{\nobreak}
 & 12.046(22) & 12.0345(84) & 12.027(13) & -- &  &  \\*
\hhline{|~|----|--|}\noalign{\nobreak}
 & -- & 14.197(25) & -- & -- &  &  \\
\noalign{\global\arrayrulewidth=0.8pt}\hhline{-------}
\noalign{\global\arrayrulewidth=\spectrumtablerule\penalty0}
5 & 9.86361(64) & 9.86352(41) & 9.86317(25) & -- &  &  \\*
\hhline{|~|----|--|}\noalign{\nobreak}
 & 11.560(22) & 11.563(13) & 11.553(14) & -- &  &  \\
\noalign{\global\arrayrulewidth=0.8pt}\hhline{-------}
\noalign{\global\arrayrulewidth=\spectrumtablerule\penalty0}
6 & 7.028459955(52) & 7.028459958(21) & 7.0284599675(95) & 7.028488(16) & $[\sigma\sigma]_0$ & $\partial^6\phi^2$ or $[\sigma,\sigma]_{0,6}$ \\*
\hhline{|~|----|--|}\noalign{\nobreak}
 & 8.475249(30) & 8.475220(15) & 8.475223(13) & 8.4957(75) & $[\epsilon T]_0?$ & $\partial^6\phi^4$ \\*
\hhline{|~|----|--|}\noalign{\nobreak}
 & 8.796426(76) & 8.796420(26) & 8.796401(26) & -- & $[\epsilon\epsilon]_0$ & $\partial^6\phi^4$ or $[\epsilon,\epsilon]_{0,6}$ \\*
\hhline{|~|----|--|}\noalign{\nobreak}
 & 9.316906(87) & 9.316869(17) & 9.316908(56) & 9.32032(34) & $[\sigma\sigma]_1$ & $\partial^6\phi^4$ or $[\sigma,\sigma]_{1,6}$ \\*
\hhline{|~|----|--|}\noalign{\nobreak}
 & 10.12942(26) & 10.12913(11) & 10.12905(13) & -- &  &  \\*
\hhline{|~|----|--|}\noalign{\nobreak}
 & 10.2756(17) & 10.2721(33) & 10.2709(31) & -- &  &  \\*
\hhline{|~|----|--|}\noalign{\nobreak}
 & -- & -- & -- & 10.975(13) &  &  \\*
\hhline{|~|----|--|}\noalign{\nobreak}
 & -- & 10.991(16) & 11.017(18) & -- &  &  \\*
\hhline{|~|----|--|}\noalign{\nobreak}
 & 12.393(16) & 12.390(23) & 12.383(18) & -- &  &  \\*
\hhline{|~|----|--|}\noalign{\nobreak}
 & -- & 12.579(23) & -- & -- &  &  \\*
\hhline{|~|----|--|}\noalign{\nobreak}
 & 12.649(22) & 12.689(13) & 12.672(23) & -- &  &  \\*
\hhline{|~|----|--|}\noalign{\nobreak}
 & 12.756(27) & -- & -- & -- &  &  \\*
\hhline{|~|----|--|}\noalign{\nobreak}
 & -- & -- & 13.174(28) & -- &  &  \\*
\hhline{|~|----|--|}\noalign{\nobreak}
 & 14.108(25) & 14.076(18) & 14.083(29) & -- &  &  \\*
\hhline{|~|----|--|}\noalign{\nobreak}
 & -- & 17.526(29) & -- & -- &  &  \\
\noalign{\global\arrayrulewidth=0.8pt}\hhline{-------}
\noalign{\global\arrayrulewidth=\spectrumtablerule\penalty0}
7 & 9.368364(37) & 9.368269(12) & 9.368223(20) & -- & $[\epsilon T]_0$ & $\partial^7\phi^4$ \\*
\hhline{|~|----|--|}\noalign{\nobreak}
 & 11.631(12) & 11.5875(62) & 11.574(13) & -- &  &  \\*
\hhline{|~|----|--|}\noalign{\nobreak}
 & -- & 12.303(29) & -- & -- &  &  \\*
\hhline{|~|----|--|}\noalign{\nobreak}
 & -- & 13.956(25) & 13.928(27) & -- &  &  \\
\noalign{\global\arrayrulewidth=0.8pt}\hhline{-------}
\noalign{\global\arrayrulewidth=\spectrumtablerule\penalty0}
8 & 9.0310160(15) & 9.0310145(14) & 9.03101382(83) & 9.031023(30) & $[\sigma\sigma]_0$ & $\partial^8 \phi^2$ or $[\sigma,\sigma]_{0,8}$ \\*
\hhline{|~|----|--|}\noalign{\nobreak}
 & 10.065084(42) & 10.065021(37) & 10.065027(18) & -- & $[TT]_0$ & $\partial^8\phi^4$ \\*
\hhline{|~|----|--|}\noalign{\nobreak}
 & 10.511940(25) & 10.511860(13) & 10.511872(13) & -- & $[\epsilon T]_0?$ & $\partial^8\phi^4$ \\*
\hhline{|~|----|--|}\noalign{\nobreak}
 & -- & -- & -- & 10.562(12) &  &  \\*
\hhline{|~|----|--|}\noalign{\nobreak}
 & 10.798209(63) & 10.798203(24) & 10.798216(37) & -- & $[\epsilon\epsilon]_0$ & $\partial^8\phi^4$ or $[\epsilon,\epsilon]_{0,8}$ \\*
\hhline{|~|----|--|}\noalign{\nobreak}
 & 11.274467(54) & 11.274523(25) & 11.274534(28) & 11.2751(24) & $[\sigma\sigma]_1$ & $\partial^8\phi^4$ or $[\sigma,\sigma]_{1,8}$ \\*
\hhline{|~|----|--|}\noalign{\nobreak}
 & 12.0533(66) & 12.0387(74) & 12.0546(34) & -- & $[TT]_1$ &  \\*
\hhline{|~|----|--|}\noalign{\nobreak}
 & 12.199(11) & 12.170(14) & 12.1967(76) & -- &  &  \\*
\hhline{|~|----|--|}\noalign{\nobreak}
 & 12.349(12) & 12.3343(71) & 12.3455(59) & -- &  &  \\*
\hhline{|~|----|--|}\noalign{\nobreak}
 & 12.951(27) & 12.9798(99) & -- & -- &  &  \\*
\hhline{|~|----|--|}\noalign{\nobreak}
 & -- & 14.160(24) & -- & -- &  &  \\*
\hhline{|~|----|--|}\noalign{\nobreak}
 & -- & 14.199(23) & 14.171(11) & -- &  &  \\*
\hhline{|~|----|--|}\noalign{\nobreak}
 & 14.275(24) & -- & -- & -- &  &  \\*
\hhline{|~|----|--|}\noalign{\nobreak}
 & -- & 14.4800(87) & -- & -- &  &  \\*
\hhline{|~|----|--|}\noalign{\nobreak}
 & -- & -- & 14.482(30) & -- &  &  \\*
\hhline{|~|----|--|}\noalign{\nobreak}
 & 14.538(19) & -- & -- & -- &  &  \\
\noalign{\global\arrayrulewidth=0.8pt}\hhline{-------}
\noalign{\global\arrayrulewidth=\spectrumtablerule\penalty0}
9 & 11.36972(39) & 11.36982(13) & 11.37009(16) & -- & $[\epsilon T]_0$ &  \\*
\hhline{|~|----|--|}\noalign{\nobreak}
 & 13.665(23) & 13.629(13) & 13.650(21) & -- &  &  \\
\noalign{\global\arrayrulewidth=0.8pt}\hhline{-------}
\noalign{\global\arrayrulewidth=\spectrumtablerule\penalty0}
10 & 11.03240178(52) & 11.03240149(35) & 11.03240157(32) & 11.0324141(99) & $[\sigma\sigma]_0$ & $\partial^{10}\phi^2$ \\*
\hhline{|~|----|--|}\noalign{\nobreak}
 & 12.06849(13) & 12.068351(86) & 12.06843(23) & -- & $[TT]_0$ &  \\*
\hhline{|~|----|--|}\noalign{\nobreak}
 & 12.5328(14) & 12.5362(78) & 12.5383(62) & -- & $[\epsilon T]_0?$ &  \\*
\hhline{|~|----|--|}\noalign{\nobreak}
 & -- & -- & -- & 12.5659(57) &  &  \\*
\hhline{|~|----|--|}\noalign{\nobreak}
 & 12.816(11) & 12.801(15) & 12.805(12) & -- & $[\epsilon\epsilon]_0$ &  \\*
\hhline{|~|----|--|}\noalign{\nobreak}
 & 13.24458(59) & 13.24441(43) & 13.24471(16) & 13.2410(10) & $[\sigma\sigma]_1$ &  \\*
\hhline{|~|----|--|}\noalign{\nobreak}
 & 14.071(20) & 14.0476(48) & 14.058(24) & -- & $[TT]_1$ &  \\*
\hhline{|~|----|--|}\noalign{\nobreak}
 & -- & 14.213(10) & -- & -- &  &  \\*
\hhline{|~|----|--|}\noalign{\nobreak}
 & -- & 14.477(24) & -- & -- &  &  \\*
\hhline{|~|----|--|}\noalign{\nobreak}
 & 16.577(26) & 16.520(20) & 16.493(30) & -- &  &  \\
\end{longtable}
\endgroup

\begingroup
\footnotesize
\setlength{\tabcolsep}{3pt}
\edef\spectrumtablerule{\the\arrayrulewidth}
\ifdefined\captionsetup\captionsetup{position=below}\fi  
\begin{longtable}{|c|llll|l>{\raggedright\arraybackslash}p{3.4cm}|}
\hline
$\ell$ & $\De_{22}$ & $\De_{26}$ & $\De_{26}^{\rm a}$ & $\De_{\s\e}$ & traj. & description \\
\hline
\endhead
\endfoot
\hline
\caption{Operators with $\ell\leq10$ in the parity-even $\mathbb{Z}_2$-odd sector; notation as described in the text.}\label{tab:spectrum-Peven_Zodd}\\
\endlastfoot
0 & 0.518148807(13) & 0.5181488020(19) & 0.5181488019(21) & 0.5181489(10) &  & $\s$ \\*
\hhline{|~|----|--|}\noalign{\nobreak}
 & 5.289997(33) & 5.2899864(27) & 5.2899870(80) & 5.2906(11) &  & $\s'$; $\phi^5$ \\*
\hhline{|~|----|--|}\noalign{\nobreak}
 & 8.6334(62) & 8.6234(26) & 8.6247(15) & -- &  &  \\*
\hhline{|~|----|--|}\noalign{\nobreak}
 & -- & -- & 10.088(23) & -- &  &  \\
\noalign{\global\arrayrulewidth=0.8pt}\hhline{-------}
\noalign{\global\arrayrulewidth=\spectrumtablerule\penalty0}
1 & 9.3113(36) & 9.3016(29) & 9.2972(26) & -- &  &  \\
\noalign{\global\arrayrulewidth=0.8pt}\hhline{-------}
\noalign{\global\arrayrulewidth=\spectrumtablerule\penalty0}
2 & 4.18030642(44) & 4.180306370(56) & 4.180306392(75) & 4.180305(18) & $[\sigma\epsilon]_0$ & $\partial^2\phi^3$ \\*
\hhline{|~|----|--|}\noalign{\nobreak}
 & 6.98600(85) & 6.986636(87) & 6.986656(58) & 6.9873(53) &  & $\partial^2\phi^5$ \\*
\hhline{|~|----|--|}\noalign{\nobreak}
 & 8.615(11) & 8.6009(20) & 8.5992(25) & -- &  &  \\*
\hhline{|~|----|--|}\noalign{\nobreak}
 & -- & 10.4684(34) & 10.460(12) & -- &  &  \\
\noalign{\global\arrayrulewidth=0.8pt}\hhline{-------}
\noalign{\global\arrayrulewidth=\spectrumtablerule\penalty0}
3 & 4.637955730(64) & 4.637955720(11) & 4.637955723(12) & 4.63804(88) & $[\sigma \epsilon]_0$ & $\partial^3\phi^3$ \\*
\hhline{|~|----|--|}\noalign{\nobreak}
 & 7.559267(64) & 7.559199(12) & 7.5591799(87) & -- &  & $\partial^3\phi^5$ \\*
\hhline{|~|----|--|}\noalign{\nobreak}
 & 9.0572(15) & 9.0577(16) & 9.0574(17) & -- &  & $\partial^3\square\phi^5$ \\*
\hhline{|~|----|--|}\noalign{\nobreak}
 & 10.912(29) & -- & 10.928(12) & -- &  &  \\*
\hhline{|~|----|--|}\noalign{\nobreak}
 & 11.212(14) & 11.212(15) & 11.230(10) & -- &  &  \\
\noalign{\global\arrayrulewidth=0.8pt}\hhline{-------}
\noalign{\global\arrayrulewidth=\spectrumtablerule\penalty0}
4 & 6.11266104(25) & 6.112660940(57) & 6.112660926(66) & 6.112674(19) & $[\sigma\epsilon]_0$ & $\partial^4\phi^3$ \\*
\hhline{|~|----|--|}\noalign{\nobreak}
 & 7.979204(89) & 7.979138(48) & 7.979125(46) & -- &  & $\partial^4\phi^5$ \\*
\hhline{|~|----|--|}\noalign{\nobreak}
 & 8.82871(30) & 8.828786(53) & 8.82873(13) & -- &  & $\partial^4\phi^5$ \\*
\hhline{|~|----|--|}\noalign{\nobreak}
 & -- & 9.870(16) & 9.873(28) & -- &  &  \\*
\hhline{|~|----|--|}\noalign{\nobreak}
 & -- & 10.534(29) & 10.536(27) & -- &  &  \\*
\hhline{|~|----|--|}\noalign{\nobreak}
 & -- & -- & 11.917(27) & -- &  &  \\
\noalign{\global\arrayrulewidth=0.8pt}\hhline{-------}
\noalign{\global\arrayrulewidth=\spectrumtablerule\penalty0}
5 & 6.70978636(50) & 6.70978663(14) & 6.70978631(31) & 6.709778(27) & $[\sigma \epsilon]_0$ & $\partial^5\phi^3$ \\*
\hhline{|~|----|--|}\noalign{\nobreak}
 & 8.3250(30) & 8.32704(34) & 8.3259(12) & -- & $[\sigma T]_1$ & $\partial^5\phi^5$ \\*
\hhline{|~|----|--|}\noalign{\nobreak}
 & 9.5106(13) & 9.50973(19) & 9.50999(99) & -- &  & $\partial^5\phi^5$ \\*
\hhline{|~|----|--|}\noalign{\nobreak}
 & -- & 11.152(18) & -- & -- &  &  \\
\noalign{\global\arrayrulewidth=0.8pt}\hhline{-------}
\noalign{\global\arrayrulewidth=\spectrumtablerule\penalty0}
6 & 7.5018379(14) & 7.5018355(18) & 7.501836409(54) & -- & $[\sigma T]_0$ & $\partial^6\phi^3$ \\*
\hhline{|~|----|--|}\noalign{\nobreak}
 & 8.08099025(40) & 8.08099087(50) & 8.08099017(24) & 8.08097(25) & $[\sigma\epsilon]_0$ & $\partial^6\phi^3$ \\*
\hhline{|~|----|--|}\noalign{\nobreak}
 & 9.97579(94) & 9.97603(31) & 9.97534(80) & -- &  &  \\*
\hhline{|~|----|--|}\noalign{\nobreak}
 & -- & 10.7189(92) & 10.730(24) & -- &  &  \\
\noalign{\global\arrayrulewidth=0.8pt}\hhline{-------}
\noalign{\global\arrayrulewidth=\spectrumtablerule\penalty0}
7 & 8.7471318(29) & 8.74712806(62) & 8.74712818(94) & 8.747293(56) & $[\sigma \epsilon]_0$ &  \\*
\hhline{|~|----|--|}\noalign{\nobreak}
 & 10.38249(69) & 10.38095(53) & 10.38074(65) & -- & $[\sigma T]_1$ &  \\*
\hhline{|~|----|--|}\noalign{\nobreak}
 & 10.915(19) & 10.8934(33) & 10.8845(81) & -- &  &  \\*
\hhline{|~|----|--|}\noalign{\nobreak}
 & 11.503(15) & 11.5023(27) & 11.5000(35) & -- &  &  \\*
\hhline{|~|----|--|}\noalign{\nobreak}
 & 12.710(22) & -- & -- & -- &  &  \\*
\hhline{|~|----|--|}\noalign{\nobreak}
 & -- & 13.342(24) & -- & -- &  &  \\
\noalign{\global\arrayrulewidth=0.8pt}\hhline{-------}
\noalign{\global\arrayrulewidth=\spectrumtablerule\penalty0}
8 & 9.50096317(92) & 9.50096332(46) & 9.5009627(23) & -- & $[\sigma T]_0$ &  \\*
\hhline{|~|----|--|}\noalign{\nobreak}
 & 10.0617978(18) & 10.0617972(35) & 10.0617962(28) & 10.0623(29) & $[\sigma\epsilon]_0$ &  \\*
\hhline{|~|----|--|}\noalign{\nobreak}
 & 12.000(29) & 11.989(12) & 12.006(16) & -- &  &  \\*
\hhline{|~|----|--|}\noalign{\nobreak}
 & -- & -- & 12.671(11) & -- &  &  \\
\noalign{\global\arrayrulewidth=0.8pt}\hhline{-------}
\noalign{\global\arrayrulewidth=\spectrumtablerule\penalty0}
9 & 10.5265608(83) & 10.5265668(68) & 10.5265638(91) & -- & $[\sigma T]_0$ &  \\*
\hhline{|~|----|--|}\noalign{\nobreak}
 & 10.7708475(40) & 10.7708561(19) & 10.7708546(39) & 10.77075(36) & $[\sigma \epsilon]_0$ &  \\*
\hhline{|~|----|--|}\noalign{\nobreak}
 & 12.430(11) & 12.418(12) & 12.4128(47) & -- & $[\sigma T]_1$ &  \\*
\hhline{|~|----|--|}\noalign{\nobreak}
 & -- & -- & 12.575(28) & -- &  &  \\*
\hhline{|~|----|--|}\noalign{\nobreak}
 & -- & 13.4533(92) & 13.443(13) & -- &  &  \\*
\hhline{|~|----|--|}\noalign{\nobreak}
 & -- & 14.742(28) & -- & -- &  &  \\
\noalign{\global\arrayrulewidth=0.8pt}\hhline{-------}
\noalign{\global\arrayrulewidth=\spectrumtablerule\penalty0}
10 & 11.50073742(31) & 11.500737039(90) & 11.50073711(13) & -- & $[\sigma T]_0$ &  \\*
\hhline{|~|----|--|}\noalign{\nobreak}
 & 12.0485637(31) & 12.0485625(16) & 12.0485610(18) & 12.0492(18) & $[\sigma\epsilon]_0$ &  \\*
\hhline{|~|----|--|}\noalign{\nobreak}
 & 13.942(24) & -- & -- & -- &  &  \\*
\hhline{|~|----|--|}\noalign{\nobreak}
 & -- & -- & 14.583(18) & -- &  &  \\*
\hhline{|~|----|--|}\noalign{\nobreak}
 & 14.590(22) & -- & -- & -- &  &  \\
\end{longtable}
\endgroup

\begingroup
\footnotesize
\setlength{\tabcolsep}{3pt}
\edef\spectrumtablerule{\the\arrayrulewidth}
\ifdefined\captionsetup\captionsetup{position=below}\fi  
\begin{longtable}{|c|llll|l>{\raggedright\arraybackslash}p{3.4cm}|}
\hline
$\ell$ & $\De_{22}$ & $\De_{26}$ & $\De_{26}^{\rm a}$ & $\De_{\s\e}$ & traj. & description \\
\hline
\endhead
\endfoot
\hline
\caption{Operators with $\ell\leq10$ in the parity-odd $\mathbb{Z}_2$-even sector; notation as described in the text.}\label{tab:spectrum-Podd_Zeven}\\
\endlastfoot
0 & 10.926349(50) & 10.926226(10) & 10.93282(66) & -- &  & $\partial^3\square^3\phi^4$ \\*
\hhline{|~|----|--|}\noalign{\nobreak}
 & 14.9342(32) & 14.9192(19) & 14.9413(27) & -- &  &  \\
\noalign{\global\arrayrulewidth=0.8pt}\hhline{-------}
\noalign{\global\arrayrulewidth=\spectrumtablerule\penalty0}
2 & 7.5136769(27) & 7.51366955(51) & 7.513775(23) & -- &  & $\partial^5\phi^4$ \\*
\hhline{|~|----|--|}\noalign{\nobreak}
 & 9.2285444(77) & 9.2285057(46) & 9.228534(12) & -- &  &  \\*
\hhline{|~|----|--|}\noalign{\nobreak}
 & 11.348(14) & -- & -- & -- &  &  \\*
\hhline{|~|----|--|}\noalign{\nobreak}
 & -- & 12.984(16) & 12.964(23) & -- &  &  \\*
\hhline{|~|----|--|}\noalign{\nobreak}
 & -- & 14.814(15) & -- & -- &  &  \\
\noalign{\global\arrayrulewidth=0.8pt}\hhline{-------}
\noalign{\global\arrayrulewidth=\spectrumtablerule\penalty0}
3 & 8.80459(12) & 8.804635(24) & 8.804638(13) & -- &  & $\partial^6\phi^4$ \\
\noalign{\global\arrayrulewidth=0.8pt}\hhline{-------}
\noalign{\global\arrayrulewidth=\spectrumtablerule\penalty0}
4 & 7.9008510(25) & 7.90085343(88) & 7.9008542(13) & -- &  & $\partial^5\phi^4$ \\*
\hhline{|~|----|--|}\noalign{\nobreak}
 & 9.561333(37) & 9.561251(30) & 9.561311(31) & -- &  &  \\*
\hhline{|~|----|--|}\noalign{\nobreak}
 & 11.20806(59) & 11.20788(35) & 11.20899(72) & -- &  &  \\*
\hhline{|~|----|--|}\noalign{\nobreak}
 & 11.5940(74) & 11.5883(44) & 11.5947(37) & -- &  &  \\*
\hhline{|~|----|--|}\noalign{\nobreak}
 & 13.484(30) & -- & 13.509(23) & -- &  &  \\
\noalign{\global\arrayrulewidth=0.8pt}\hhline{-------}
\noalign{\global\arrayrulewidth=\spectrumtablerule\penalty0}
5 & 8.260764(11) & 8.260784(13) & 8.260768(18) & -- & $[\epsilon T]_0$ & $\partial^6\phi^4$ \\*
\hhline{|~|----|--|}\noalign{\nobreak}
 & 10.2710(21) & 10.2685(31) & 10.2711(20) & -- &  &  \\*
\hhline{|~|----|--|}\noalign{\nobreak}
 & 10.756(11) & 10.758(24) & 10.7820(75) & -- &  &  \\*
\hhline{|~|----|--|}\noalign{\nobreak}
 & -- & 12.027(16) & 12.0217(64) & -- &  &  \\*
\hhline{|~|----|--|}\noalign{\nobreak}
 & 14.424(19) & 14.319(18) & -- & -- &  &  \\
\noalign{\global\arrayrulewidth=0.8pt}\hhline{-------}
\noalign{\global\arrayrulewidth=\spectrumtablerule\penalty0}
6 & 9.0394346(49) & 9.0394063(37) & 9.0394002(58) & -- & $[TT]_0$ &  \\*
\hhline{|~|----|--|}\noalign{\nobreak}
 & 9.864935(64) & 9.864857(20) & 9.864871(21) & -- &  &  \\*
\hhline{|~|----|--|}\noalign{\nobreak}
 & 11.0714(43) & 11.0580(24) & 11.0449(39) & -- &  &  \\*
\hhline{|~|----|--|}\noalign{\nobreak}
 & 11.670(11) & 11.6581(43) & 11.6516(52) & -- &  &  \\*
\hhline{|~|----|--|}\noalign{\nobreak}
 & -- & 12.359(26) & -- & -- &  &  \\*
\hhline{|~|----|--|}\noalign{\nobreak}
 & -- & 13.4015(96) & -- & -- &  &  \\*
\hhline{|~|----|--|}\noalign{\nobreak}
 & -- & 13.568(22) & 13.550(23) & -- &  &  \\
\noalign{\global\arrayrulewidth=0.8pt}\hhline{-------}
\noalign{\global\arrayrulewidth=\spectrumtablerule\penalty0}
7 & 10.28095(29) & 10.2802(11) & 10.27992(29) & -- & $[\epsilon T]_0$ &  \\*
\hhline{|~|----|--|}\noalign{\nobreak}
 & 10.7726(70) & 10.7779(25) & 10.7788(11) & -- &  &  \\*
\hhline{|~|----|--|}\noalign{\nobreak}
 & -- & 12.1157(93) & 12.1142(35) & -- &  &  \\*
\hhline{|~|----|--|}\noalign{\nobreak}
 & -- & -- & 14.224(19) & -- &  &  \\
\noalign{\global\arrayrulewidth=0.8pt}\hhline{-------}
\noalign{\global\arrayrulewidth=\spectrumtablerule\penalty0}
8 & 11.05434(18) & 11.05417(27) & 11.05415(27) & -- & $[TT]_0$ &  \\*
\hhline{|~|----|--|}\noalign{\nobreak}
 & 11.379(20) & 11.334(21) & 11.343(20) & -- &  &  \\*
\hhline{|~|----|--|}\noalign{\nobreak}
 & 11.8416(72) & 11.826(14) & 11.834(18) & -- &  &  \\*
\hhline{|~|----|--|}\noalign{\nobreak}
 & 13.128(11) & 13.1063(50) & 13.1014(47) & -- &  &  \\*
\hhline{|~|----|--|}\noalign{\nobreak}
 & -- & 13.876(23) & 13.809(30) & -- &  &  \\*
\hhline{|~|----|--|}\noalign{\nobreak}
 & 14.926(19) & 14.800(13) & 14.785(29) & -- &  &  \\*
\hhline{|~|----|--|}\noalign{\nobreak}
 & -- & 15.741(22) & -- & -- &  &  \\
\noalign{\global\arrayrulewidth=0.8pt}\hhline{-------}
\noalign{\global\arrayrulewidth=\spectrumtablerule\penalty0}
9 & 11.962(28) & 11.9789(81) & 11.963(10) & -- & $[TT]_0$ &  \\*
\hhline{|~|----|--|}\noalign{\nobreak}
 & 12.2918(46) & 12.2951(11) & 12.2933(12) & -- & $[\epsilon T]_0$ &  \\*
\hhline{|~|----|--|}\noalign{\nobreak}
 & -- & 14.366(26) & -- & -- &  &  \\
\noalign{\global\arrayrulewidth=0.8pt}\hhline{-------}
\noalign{\global\arrayrulewidth=\spectrumtablerule\penalty0}
10 & 13.0589(16) & 13.0578(14) & 13.0570(11) & -- & $[TT]_0$ &  \\*
\hhline{|~|----|--|}\noalign{\nobreak}
 & 13.817(28) & 13.832(12) & -- & -- &  &  \\*
\hhline{|~|----|--|}\noalign{\nobreak}
 & -- & -- & 15.136(12) & -- &  &  \\*
\hhline{|~|----|--|}\noalign{\nobreak}
 & -- & -- & 15.806(25) & -- &  &  \\
\end{longtable}
\endgroup

\begingroup
\footnotesize
\setlength{\tabcolsep}{3pt}
\edef\spectrumtablerule{\the\arrayrulewidth}
\ifdefined\captionsetup\captionsetup{position=below}\fi  
\begin{longtable}{|c|llll|l>{\raggedright\arraybackslash}p{3.4cm}|}
\hline
$\ell$ & $\De_{22}$ & $\De_{26}$ & $\De_{26}^{\rm a}$ & $\De_{\s\e}$ & traj. & description \\
\hline
\endhead
\endfoot
\hline
\caption{Operators with $\ell\leq10$ in the parity-odd $\mathbb{Z}_2$-odd sector; notation as described in the text.}\label{tab:spectrum-Podd_Zodd}\\
\endlastfoot
2 & 9.09588(61) & 9.09578(36) & 9.09603(35) & -- &  & $\partial^5\phi^5$ \\*
\hhline{|~|----|--|}\noalign{\nobreak}
 & 10.861(24) & 10.858(25) & 10.870(23) & -- &  &  \\
\noalign{\global\arrayrulewidth=0.8pt}\hhline{-------}
\noalign{\global\arrayrulewidth=\spectrumtablerule\penalty0}
3 & 9.530(15) & 9.509(11) & -- & -- &  &  \\*
\hhline{|~|----|--|}\noalign{\nobreak}
 & 10.445(22) & -- & -- & -- &  &  \\
\noalign{\global\arrayrulewidth=0.8pt}\hhline{-------}
\noalign{\global\arrayrulewidth=\spectrumtablerule\penalty0}
4 & 6.475319318(97) & 6.475319269(51) & 6.475319284(61) & -- & $[\sigma T]_0$ & $\partial^5\phi^3$ \\*
\hhline{|~|----|--|}\noalign{\nobreak}
 & 9.4169(45) & 9.4120(54) & 9.4149(20) & -- &  &  \\
\noalign{\global\arrayrulewidth=0.8pt}\hhline{-------}
\noalign{\global\arrayrulewidth=\spectrumtablerule\penalty0}
5 & 9.86241(31) & 9.86165(24) & 9.86177(31) & -- &  &  \\*
\hhline{|~|----|--|}\noalign{\nobreak}
 & 11.8840(81) & 11.834(20) & 11.846(19) & -- &  &  \\
\noalign{\global\arrayrulewidth=0.8pt}\hhline{-------}
\noalign{\global\arrayrulewidth=\spectrumtablerule\penalty0}
6 & 8.4833335(43) & 8.4833371(21) & 8.4833370(25) & -- & $[\sigma T]_0$ & $\partial^7\phi^3$ \\
\noalign{\global\arrayrulewidth=0.8pt}\hhline{-------}
\noalign{\global\arrayrulewidth=\spectrumtablerule\penalty0}
7 & 9.51644(12) & 9.516462(90) & 9.516500(29) & -- & $[\sigma T]_0$ &  \\
\noalign{\global\arrayrulewidth=0.8pt}\hhline{-------}
\noalign{\global\arrayrulewidth=\spectrumtablerule\penalty0}
8 & 10.4892600(17) & 10.4892620(32) & 10.4892590(56) & -- & $[\sigma T]_0$ &  \\*
\hhline{|~|----|--|}\noalign{\nobreak}
 & 12.231(23) & -- & -- & -- &  &  \\
\noalign{\global\arrayrulewidth=0.8pt}\hhline{-------}
\noalign{\global\arrayrulewidth=\spectrumtablerule\penalty0}
9 & 11.516580(48) & 11.516582(31) & 11.516584(18) & -- & $[\sigma T]_0$ &  \\
\noalign{\global\arrayrulewidth=0.8pt}\hhline{-------}
\noalign{\global\arrayrulewidth=\spectrumtablerule\penalty0}
10 & 12.4938079(79) & 12.4938136(39) & 12.4938148(22) & -- & $[\sigma T]_0$ &  \\
\end{longtable}
\endgroup

\begin{table}[htbp]
    \vspace*{-1.5cm}
\centering\small\setlength{\tabcolsep}{3pt}
\makebox[\textwidth][c]{\resizebox{7in}{!}{\begin{tabular}{lllllllll}
\hline
$\mathcal{O}$ & $\mathbb{Z}_2$ & $P$ & $\ell$ & $\Delta_{26}$ & $\langle\sigma\sigma\mathcal{O}\rangle$ & $\langle\epsilon\epsilon\mathcal{O}\rangle$ & $\langle T\epsilon\mathcal{O}\rangle$ & $\langle TT\mathcal{O}\rangle$ \\
\hline
$\epsilon$ & $+$ & $+$ & $0$ & $1.412625255(40)$ & $\phantom{-}1.051853740(14)\,\Vn{0}$ & $\phantom{-}1.532443035(74)\,\Vn{0}$ & ${-}1.451970472(45)\,|2,2\rangle$ & $\phantom{0}{-}6.31385818(47)\,\SPE$ \\
$\epsilon'$ & $+$ & $+$ & $0$ & $3.82961043(47)$ & $\phantom{-}0.053030954(16)\,\Vn{0}$ & $\phantom{-}1.53642354(15)\,\Vn{0}$ & \phantom{$-$}--- & ${-}15.3293614(39)\,\SPE$ \\
 & $+$ & $+$ & $0$ & $6.88502(10)$ & $\phantom{-}0.000742647(30)\,\Vn{0}$ & $\phantom{-}0.1323707(75)\,\Vn{0}$ & \phantom{$-$}--- & $\phantom{0}{-}5.6249(12)\,\SPE$ \\
 & $+$ & $+$ & $0$ & $7.2310833(50)$ & $\phantom{-}0.000143650(29)\,\Vn{0}$ & $\phantom{-}0.1804709(59)\,\Vn{0}$ & \phantom{$-$}--- & ${-}29.20671(24)\,\SPE$ \\
 & $+$ & $+$ & $0$ & $8.3718005(47)$ & $\phantom{-}0.0000588051(69)\,\Vn{0}$ & $\phantom{-}0.0902335(15)\,\Vn{0}$ & \phantom{$-$}--- & $\phantom{-}20.03718(10)\,\SPE$ \\
$T$ & $+$ & $+$ & $2$ & $3$ & ${-}0.5325805681(50)\,\Vn{2}$ & ${-}1.451970472(45)\,\Vn{2}$ & $\phantom{-}1.18651206(12)\,\TSO{2}$ & $\phantom{0}\phantom{-}0.9334445660(96)\,(c_T/c_B)^{-3/2}\,\TTTB$ \\
 & & & & & & & & $\phantom{0}\phantom{-}0.0130941095(43)\,(c_T/c_B)^{-3/2}\,\TTTF$ \\
$T'$ & $+$ & $+$ & $2$ & $5.50934274(48)$ & ${-}0.017271591(24)\,\Vn{2}$ & ${-}1.1275853(18)\,\Vn{2}$ & $\phantom{-}2.4137556(31)\,\TSO{2}$ & $\phantom{0}\phantom{-}1.3909382(20)\,\StwoPE$ \\
 & $+$ & $+$ & $2$ & $7.0753275(75)$ & $\phantom{-}0.000778749(33)\,\Vn{2}$ & $\phantom{-}0.3575812(29)\,\Vn{2}$ & $\phantom{-}2.138065(40)\,\TSO{2}$ & $\phantom{0}{-}1.905289(27)\,\StwoPE$ \\
 & $+$ & $+$ & $2$ & $8.6012(32)$ & ${-}0.0002970(12)\,\Vn{2}$ & ${-}0.07652(25)\,\Vn{2}$ & $\phantom{-}0.19925(93)\,\TSO{2}$ & $\phantom{0}{-}0.1944(14)\,\StwoPE$ \\
$C_4$ & $+$ & $+$ & $4$ & $5.0226219175(37)$ & ${-}0.1322183079(13)\,\Vn{4}$ & ${-}0.474776503(29)\,\Vn{4}$ & $\phantom{-}0.2347136652(92)\,\TSO{4}$ & $\phantom{0}\phantom{-}0.659446302(15)\,\GPEa{4}$ \\
 & & & & & & & & $\phantom{0}{-}1.206893323(33)\,\GPEb{4}$ \\
 & $+$ & $+$ & $4$ & $6.41783757(38)$ & ${-}0.0037350991(29)\,\Vn{4}$ & $\phantom{-}0.21102755(14)\,\Vn{4}$ & $\phantom{-}0.81760066(47)\,\TSO{4}$ & $\phantom{0}{-}0.86969342(31)\,\GPEa{4}$ \\
 & & & & & & & & $\phantom{0}\phantom{-}3.5958473(13)\,\GPEb{4}$ \\
 & $+$ & $+$ & $4$ & $7.3829819(11)$ & ${-}0.0045480985(23)\,\Vn{4}$ & ${-}0.43656675(69)\,\Vn{4}$ & $\phantom{-}0.6296781(15)\,\TSO{4}$ & $\phantom{0}\phantom{-}1.3789671(90)\,\GPEa{4}$ \\
 & & & & & & & & $\phantom{0}\phantom{-}3.122580(19)\,\GPEb{4}$ \\
 & $+$ & $+$ & $4$ & $8.1692547(38)$ & $\phantom{-}0.000236769(12)\,\Vn{4}$ & $\phantom{-}0.0803402(24)\,\Vn{4}$ & $\phantom{-}0.3032202(47)\,\TSO{4}$ & $\phantom{0}\phantom{-}7.836361(43)\,\GPEa{4}$ \\
 & & & & & & & & $\phantom{-}24.48418(15)\,\GPEb{4}$ \\
$S_6$ & $+$ & $+$ & $6$ & $7.028459958(22)$ & ${-}0.0331583503(66)\,\Vn{6}$ & ${-}0.13947116(15)\,\Vn{6}$ & $\phantom{-}0.055757585(20)\,\TSO{6}$ & $\phantom{0}\phantom{-}0.239814068(74)\,\GPEa{6}$ \\
 & & & & & & & & $\phantom{0}{-}0.64650115(21)\,\GPEb{6}$ \\
 & $+$ & $+$ & $6$ & $8.475220(15)$ & ${-}0.000973810(55)\,\Vn{6}$ & $\phantom{-}0.0902894(49)\,\Vn{6}$ & $\phantom{-}0.223728(12)\,\TSO{6}$ & $\phantom{0}{-}0.217410(18)\,\GPEa{6}$ \\
 & & & & & & & & $\phantom{0}\phantom{-}1.00725(11)\,\GPEb{6}$ \\
 & $+$ & $+$ & $6$ & $8.796420(27)$ & $\phantom{-}0.000263006(42)\,\Vn{6}$ & ${-}0.019266(11)\,\Vn{6}$ & $\phantom{-}0.078821(16)\,\TSO{6}$ & $\phantom{0}\phantom{-}0.628914(52)\,\GPEa{6}$ \\
 & & & & & & & & $\phantom{0}{-}3.00507(32)\,\GPEb{6}$ \\
$S_8$ & $+$ & $+$ & $8$ & $9.0310145(14)$ & ${-}0.00831816(46)\,\Vn{8}$ & ${-}0.0390961(23)\,\Vn{8}$ & $\phantom{-}0.01376365(68)\,\TSO{8}$ & $\phantom{0}\phantom{-}0.0847263(42)\,\GPEa{8}$ \\
 & & & & & & & & $\phantom{0}{-}0.307820(15)\,\GPEb{8}$ \\
\hline
$\mathcal{O}$ & $\mathbb{Z}_2$ & $P$ & $\ell$ & $\Delta$ & $\langle\sigma\epsilon\mathcal{O}\rangle$ & $\langle T\sigma\mathcal{O}\rangle$ & & \\
\hline
$\sigma$ & $-$ & $+$ & $0$ & $0.5181488023(33)$ & $\phantom{-}1.051853740(14)\,\Vn{0}$ & ${-}0.5325805681(50)\,|2,2\rangle$ & & \\
$\sigma'$ & $-$ & $+$ & $0$ & $5.2899864(28)$ & $\phantom{-}0.05724888(10)\,\Vn{0}$ & \phantom{$-$}--- & & \\
 & $-$ & $+$ & $0$ & $8.6234(27)$$^{\star}$ & $\phantom{-}0.0030944(47)\,\Vn{0}$ & \phantom{$-$}--- & & \\
$\Sigma_2$ & $-$ & $+$ & $2$ & $4.180306370(57)$ & ${-}0.635495376(70)\,\Vn{2}$ & $\phantom{-}1.24508555(17)\,\TSO{2}$ & & \\
 & $-$ & $+$ & $2$ & $6.986636(90)$ & ${-}0.0284467(24)\,\Vn{2}$ & $\phantom{-}0.0615169(31)\,\TSO{2}$ & & \\
 & $-$ & $+$ & $2$ & $8.6009(21)$$^{\star}$ & $\phantom{-}0.0050791(62)\,\Vn{2}$ & $\phantom{-}0.03396(11)\,\TSO{2}$ & & \\
$\Sigma_3$ & $-$ & $+$ & $3$ & $4.637955720(12)$ & ${-}0.2497915678(51)\,\Vn{3}$ & $\phantom{-}0.664018305(10)\,\TSO{3}$ & & \\
 & $-$ & $+$ & $3$ & $7.559199(13)$ & $\phantom{-}0.004574170(99)\,\Vn{3}$ & $\phantom{-}0.06604617(31)\,\TSO{3}$ & & \\
 & $-$ & $+$ & $4$ & $6.112660940(58)$ & $\phantom{-}0.205970605(11)\,\Vn{4}$ & ${-}0.154536335(11)\,\TSO{4}$ & & \\
 & $-$ & $+$ & $4$ & $7.979138(49)$ & $\phantom{-}0.00462408(54)\,\Vn{4}$ & $\phantom{-}0.0414042(29)\,\TSO{4}$ & & \\
 & $-$ & $+$ & $4$ & $8.828786(55)$ & ${-}0.0090524(22)\,\Vn{4}$ & $\phantom{-}0.016778(12)\,\TSO{4}$ & & \\
 & $-$ & $+$ & $5$ & $6.70978663(15)$ & ${-}0.084493388(12)\,\Vn{5}$ & $\phantom{-}0.091390403(29)\,\TSO{5}$ & & \\
 & $-$ & $+$ & $5$ & $8.32704(35)$$^{\star}$ & ${-}0.00362377(22)\,\Vn{5}$ & $\phantom{-}0.0167325(52)\,\TSO{5}$ & & \\
 & $-$ & $+$ & $6$ & $7.5018355(19)$ & ${-}0.00168088(12)\,\Vn{6}$ & $\phantom{-}0.03882541(45)\,\TSO{6}$ & & \\
 & $-$ & $+$ & $6$ & $8.08099087(51)$ & $\phantom{-}0.06040556(11)\,\Vn{6}$ & ${-}0.02912037(20)\,\TSO{6}$ & & \\
 & $-$ & $+$ & $7$ & $8.74712806(65)$ & $\phantom{-}0.025371464(40)\,\Vn{7}$ & ${-}0.017644178(31)\,\TSO{7}$ & & \\
\hline
$\mathcal{O}$ & $\mathbb{Z}_2$ & $P$ & $\ell$ & $\Delta$ & $\langle T\epsilon\mathcal{O}\rangle$ & & & \\
\hline
 & $+$ & $+$ & $3$ & $9.468(25)$$^{\star}$ & $\phantom{-}0.610(58)\,\TSO{3}$ & & & \\
 & $+$ & $+$ & $5$ & $9.86352(42)$ & $\phantom{-}0.27281(13)\,\TSO{5}$ & & & \\
 & $+$ & $+$ & $7$ & $9.368269(13)$ & $\phantom{-}0.0576298(12)\,\TSO{7}$ & & & \\
\hline
$\mathcal{O}$ & $\mathbb{Z}_2$ & $P$ & $\ell$ & $\Delta$ & $\langle T\epsilon\mathcal{O}\rangle$ & $\langle TT\mathcal{O}\rangle$ & & \\
\hline
$\epsilon^-$ & $+$ & $-$ & $0$ & $10.926226(11)$ & \phantom{$-$}--- & $\phantom{-}1.6081433(47)\,\SPO$ & & \\
$T^-$ & $+$ & $-$ & $2$ & $7.51366955(53)$ & $\phantom{-}0.38275738(20)\,\TSOo{2}$ & $\phantom{-}7.3218618(27)\,\StwoPO$ & & \\
 & $+$ & $-$ & $3$ & $8.804635(24)$ & $\phantom{-}0.2377717(75)\,\TSOo{3}$ & \phantom{$-$}--- & & \\
$C^-$ & $+$ & $-$ & $4$ & $7.90085343(91)$ & ${-}0.17238032(17)\,\TSOo{4}$ & $\phantom{-}1.7904715(54)\,\GPO{4}$ & & \\
 & $+$ & $-$ & $5$ & $8.260784(13)$ & ${-}0.0670420(11)\,\TSOo{5}$ & $\phantom{-}1.503488(35)\,\GPO{5}$ & & \\
\hline
$\mathcal{O}$ & $\mathbb{Z}_2$ & $P$ & $\ell$ & $\Delta$ & $\langle T\sigma\mathcal{O}\rangle$ & & & \\
\hline
 & $-$ & $-$ & $2$ & $9.09578(37)$ & $\phantom{-}0.0071636(23)\,\TSOo{2}$ & & & \\
$\sigma^-_4$ & $-$ & $-$ & $4$ & $6.475319269(53)$ & $\phantom{-}0.0899586437(47)\,\TSOo{4}$ & & & \\
 & $-$ & $-$ & $6$ & $8.4833371(22)$ & $\phantom{-}0.019996342(80)\,\TSOo{6}$ & & & \\
\hline
\end{tabular}}}
\caption{Selected operators in the spectrum reported with their OPE coefficients. See main text for details on notation. Dimensions with *s move by more than \(10^{-3}\) across \(n_\text{max}=22\) to \(26\) and therefore should not be considered fully converged.}
\label{tab:lowestdim}
\end{table}

\section{Comparing to $4-\epsilon$ perturbative results}
\label{app:pert-compare}

\begin{figure}[h]
    \centering
    \includegraphics{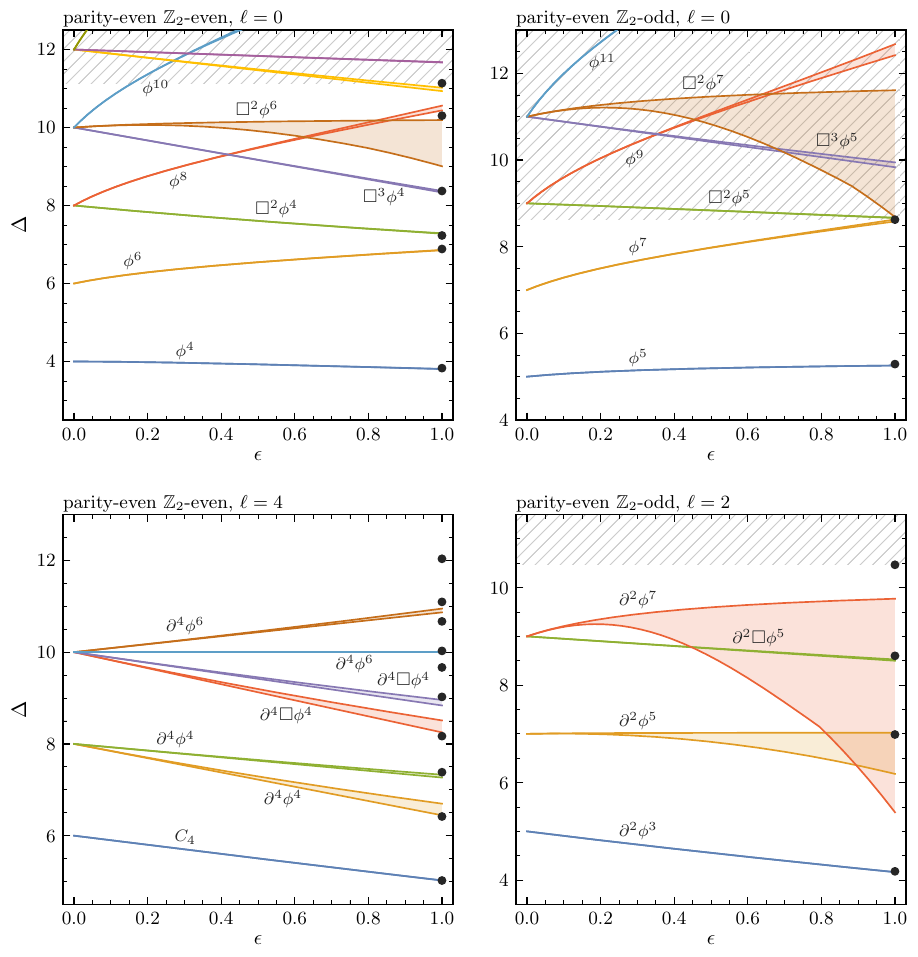}
    \caption{Comparison of our numerical spectrum results (solid dots on the right) with the best-known perturbative \(4-\epsilon\) results. The \(\epsilon\)-expansion results of~\cite{FCZhang_1982,Derkachov:1997gc,Derkachov:1997pf,Schnetz:2016fhy,Schnetz:2022nsc,Henriksson:2025hwi} compiled by~\cite{Henriksson:2022rnm} as well as~\cite{Chen:2026ycw} are Pad\'e resummed with the central pole-free approximants to provide a range of scaling dimensions. The gray hatching indicates regions above where we are confident in our numerical results, see section~\ref{sec:extraction} for more details. The statistical error bars of our numerical results are much smaller than what is visible at this scale.}\label{fig:pert-compare}
\end{figure}

As part of our analysis we compared our numerical spectrum results with the best-known perturbative \(4-\epsilon\) results to attempt to identify and label the operators. A small selection of comparison plots is in figure~\ref{fig:pert-compare}.\footnote{The perturbative results are mostly as reviewed in~\cite{Henriksson:2022rnm}, though with an updated results file: \url{https://github.com/johhen1/ON-model/blob/57cc41dd59525b9f75e5f9587316c56043d777bb/ONdata.m}. We thank Johan Henriksson for maintaining this resource and sharing it with us.} Remarkably, the leading operators in each channel have excellent agreement between the Pad\'e-resummed perturbative results and our own numerical bootstrap results. However, as we go to higher dimension and denser parts of the spectrum, the picture becomes less clear. For example, what are we to make of the level crossing of the \(\phi^8\) scalar? Perhaps there is some avoided level crossing that we are missing, or perhaps it is a multi-twist operator that is missing from the numerical bootstrap spectrum as was observed in~\cite{Henriksson:2022gpa}.

\section{The Ising EEC calculation}\label{app:EEC_all}
\subsection{$t$-channel block formula}\label{app:EEC_formulas}

In this appendix, we present some formulas that are used for summing the ``$t$-channel'' block expansion reviewed in section \ref{sec:t_channel_block}, which we use to compute the EEC in section~\ref{sec:EEC_plots}. Some of the relevant blocks were computed in \cite{Kologlu:2019bco,Mecaj:2025ecl}, and here we give formulas in our tensor structure conventions.

One ingredient in the $t$-channel blocks is the Fourier transform of the two-point function, which is given by \cite{Erramilli:2019njx,Erramilli:2020rlr,Kologlu:2019bco}
\be\label{eq:norm_def}
\<\cO_{m'}(p)|\cO_m(p)\>&=\de_{mm'}\,Q^{2\De-3}\,\cN_{\De,\ell,m},\nn\\
\cN_{\De,\ell,m}&=\frac{2^{4-2\De-\ell}\,\pi^{\frac52}\,(2\ell)!\;\G(\De-1+|m|)\,\G(\De-1-|m|)}{\G(\De-\tfrac12)\,\G(\De-1)\,\G(\De+\ell)\,\G(\De-1-\ell)\,(\ell-|m|)!\,(\ell+|m|)!}.
\ee
Here, $m$ is the charge under the $\SO(2)$ that fixes $p$, and an operator with spin $\ell$ only has the components $|m| \leq \ell$. Also, the formulas below for $\cA_m$ hold only in this range, and $\cA_m = 0$ for $|m| > \ell$.

The $t$-channel blocks also depend on the auxiliary functions $C^\pm_j(\De,\ell;\De_\f)$ given by
\be\label{eq:C_plus}
C^{+}_{j}(\De,\ell;\De_\phi)&=\frac{6\pi^{\frac92}\,(j+1)\,\ell!}{2^{\De_\phi+\De+2j-2}\,(\ell-j)!\;\G(\tfrac{\De_\phi-\tau+5}{2})\,\G(a_+)\,\G(b_+)}\nn\\
&\quad\times\Bigg[\frac{(\De+1)_j}{\G(\tfrac{\De_\phi+\De+\ell-1}{2})}\,{}_4F_3\!\p{\begin{smallmatrix}j-\ell,\;j+2,\;\De+j+1,\;j+\frac12\\[2pt] a_+,\;b_+,\;2j+1\end{smallmatrix};1}\nn\\
&\qquad-\frac{2j\,(\De_\phi-\De-\ell)\,(\De+1)_{j-1}}{\ell\;\G(\tfrac{\De_\phi+\De+\ell-3}{2})}\,{}_5F_4\!\p{\begin{smallmatrix}j-\ell,\;j+2,\;\De+j,\;j+\frac12,\;j+1\\[2pt] a_+,\;b_+,\;2j+1,\;j\end{smallmatrix};1}\nn\\
&\qquad+\frac{4j(j-1)\,(\tfrac{\De_\phi-\De-\ell}{2})_2\,(\De+1)_{j-2}}{3\,\ell(\ell-1)\;\G(\tfrac{\De_\phi+\De+\ell-5}{2})}\,{}_5F_4\!\p{\begin{smallmatrix}j-\ell,\;j+2,\;\De+j-1,\;j+\frac12,\;j+1\\[2pt] a_+,\;b_+,\;2j+1,\;j-1\end{smallmatrix};1}\Bigg],
\ee
with $\tau=\De-\ell$, $a_+=\frac{\tau-\De_\phi+5}{2}+j$ and $b_+=\frac{\tau+\De_\phi+2}{2}+j$, and
\be\label{eq:C_minus}
C^{-}_{j}(\De,\ell;\De_\phi)&=\frac{3\pi^{\frac92}\,j(j+1)\,(\ell-1)!}{2^{\De_\phi+\De+2j-3}\,(\ell-j)!\;\G(\tfrac{\De_\phi-\tau+4}{2})\,\G(a_-)\,\G(b_-)}\nn\\
&\quad\times\Bigg[\frac{(\De+1)_{j-1}}{\G(\tfrac{\De_\phi+\De+\ell-2}{2})}\,{}_4F_3\!\p{\begin{smallmatrix}j-\ell,\;j+2,\;\De+j,\;j+\frac12\\[2pt] a_-,\;b_-,\;2j+1\end{smallmatrix};1}\nn\\
&\qquad-\frac{(j-1)\,(\De_\phi-\De-\ell+1)\,(\De+1)_{j-2}}{3(\ell-1)\;\G(\tfrac{\De_\phi+\De+\ell-4}{2})}\,{}_5F_4\!\p{\begin{smallmatrix}j-\ell,\;j+2,\;\De+j-1,\;j+\frac12,\;j\\[2pt] a_-,\;b_-,\;2j+1,\;j-1\end{smallmatrix};1}\Bigg],
\ee
with $a_-=\frac{\tau-\De_\phi+4}{2}+j$ and $b_-=\frac{\tau+\De_\phi+1}{2}+j$. All the hypergeometric series terminate.

Recall that we notate the ``source'' operator that creates the state in the event shape by $\Psi$.
For $\Psi=\phi$ with $\phi=\s,\e$, the structures are $\mathtt{TsO}^{\pm}_{\ell}$ with $\ell\geq2$. The functions $\cA^{\mathtt{TsO}^{\pm}_{\ell}}_m$ vanish for $|m|\leq1$, in agreement with the Ward identities, and for $2\leq |m|\leq \ell$ they are given by \cite{Mecaj:2025ecl}
\be\label{eq:A_scalar_closed}
\cA^{\mathtt{TsO}^{+}_{\ell}}_m(\De,\ell;\De_\phi)&=-\frac{(\tau-\De_\phi-3)(\tau-\De_\phi-1)}{3\tau^2}\sqrt{2^{-\ell}\tbinom{2\ell}{\ell+2}}\;\frac{C^{+}_{|m|}(\De,\ell;\De_\phi)}{\sqrt{\cN_{\De_\phi,0,0}\,\cN_{\De,\ell,m}}},\nn\\
\cA^{\mathtt{TsO}^{-}_{\ell}}_m(\De,\ell;\De_\phi)&=-\mathrm{sgn}(m)\,\frac{\tau-\De_\phi-2}{\tau}\sqrt{2^{1-\ell}(2\ell+1)\tbinom{2\ell}{\ell+2}}\;\frac{C^{-}_{|m|}(\De,\ell;\De_\phi)}{\sqrt{\cN_{\De_\phi,0,0}\,\cN_{\De,\ell,m}}},
\ee
where $\tau=\De-\ell$. For the exchange of a spin-2 operator, $m=\pm 2$ are the only non-vanishing contributions, and they read
\be\label{eq:A_scalar_spin2}
\cA^{\mathtt{TsO}^{+}_{2}}_{\pm2}(\De,2;\De_\phi)&=-\frac{2^{\De+\De_\phi-1}\,\pi^{\frac32}}{(\De-2)^2}\,\frac{\sqrt{(\De+1)\,\G(\De-\frac12)\G(\De-1)\G(\De_\phi-\frac12)\G(\De_\phi)}}{\G(\frac{\De-\De_\phi+3}{2})\,\G(\frac{\De_\phi-\De+3}{2})\,\G(\De+\De_\phi)},\nn\\
\cA^{\mathtt{TsO}^{-}_{2}}_{\pm2}(\De,2;\De_\phi)&=\pm\frac{3\sqrt{10}\;2^{\De+\De_\phi-3}\,\pi^{\frac32}}{\De-2}\,\frac{\sqrt{(\De+1)\,\G(\De-\frac12)\G(\De-1)\G(\De_\phi-\frac12)\G(\De_\phi)}}{\G(\frac{\De-\De_\phi+4}{2})\,\G(\frac{\De_\phi-\De+4}{2})\,\G(\De+\De_\phi)}.
\ee

For $\Psi=T$, the structures are those of $\<\hat T\hat T\cO\>$ in table~\ref{tab:structure-names}: $\mathtt{TTO}^{\pm}_{0}$ for $\ell=0$, $\mathtt{TTO}^{\pm}_{2}$ for $\ell=2$, $\mathtt{TTO}^{+}_{\ell,1}$ and $\mathtt{TTO}^{+}_{\ell,2}$ for even $\ell\geq 4$, and $\mathtt{TTO}^{-}_{\ell}$ for $\ell\geq4$. We have computed the functions $\cA^{X}_m(\De,\ell)$ for all of these structures. Remarkably, they are given by the same functions $C^{\pm}_{j}$ that appear for the scalar states, evaluated at $\De_\phi=1$ and with shifted $\De$ and $\ell$:
\be\label{eq:A_T_closed}
\cA^{X}_m(\De,\ell)=
\begin{cases}
\mu^{X}_{-}(\De,\ell)\,\dfrac{C^{\pm}_{2-m}(\De+2,\ell+2;1)}{\sqrt{\cN_{3,2,2}\,\cN_{\De,\ell,m}}}, & -\ell \leq m\leq 0,\\[10pt]
0, & m=1,2,3,\\[4pt]
\mu^{X}_{+}(\De,\ell)\,\dfrac{C^{\pm}_{m-2}(\De-2,\ell-2;1)}{\sqrt{\cN_{3,2,2}\,\cN_{\De,\ell,m}}}, & 4 \leq m\leq \ell,
\end{cases}
\ee
where $\cN_{3,2,2} = \pi^2/48$, and $C^\pm$ is $C^+$ for the parity-even structures and $C^-$ for the parity-odd ones.

For the parity-even structures with $\ell\geq4$, the constants are
\be\label{eq:mu_generic}
\mu^{\mathtt{TTO}^{+}_{\ell,1}}_{-}&=-\sqrt{2^{-\ell}\tbinom{2\ell}{\ell+2}}\;\frac{(\tau-4)(\De+\ell)(\De+\ell+2)\p{(\ell^2+\ell+6)\De-2(\ell^2+\ell+3)}}{16\,\tau^3\,(\De+\ell-1)\,(\ell^2+\ell+3)},\nn\\
\mu^{\mathtt{TTO}^{+}_{\ell,2}}_{-}&=-\sqrt{2^{-\ell}\tbinom{2\ell}{\ell+2}}\;\frac{\ell(\ell+1)\,(\tau-4)(\De+\ell)(\De+\ell+2)}{8\,\tau^3\,(\De+\ell-1)\,(\ell^2+\ell+6)},\nn\\
\mu^{\mathtt{TTO}^{+}_{\ell,1}}_{+}&=\sqrt{2^{-\ell}\tbinom{2\ell}{\ell+2}}\;\frac{\ell(\tau-4)\p{(\ell^4+2\ell^3+33\ell^2+32\ell+132)\De-10(\ell^2+\ell+3)(\ell^2+\ell+10)}}{16\tau^3(\ell+2)(\ell+3)(\ell+4)(\De+\ell-4)(\De+\ell-2)(\De+\ell-1)(\ell^2+\ell+3)},\nn\\
\mu^{\mathtt{TTO}^{+}_{\ell,2}}_{+}&=\sqrt{2^{-\ell}\tbinom{2\ell}{\ell+2}}\;\frac{\ell(\tau-4)\p{\ell^4+2\ell^3+35\ell^2+34\ell+48-8(\ell^2+\ell+3)\De}}{8\tau^3(\ell+2)(\ell+3)(\ell+4)(\De+\ell-4)(\De+\ell-2)(\De+\ell-1)(\ell^2+\ell+6)},
\ee
and for the parity-odd structures with $\ell\geq4$,
\be\label{eq:mu_odd}
\mu^{\mathtt{TTO}^{-}_{\ell}}_{-}&=\sqrt{2^{-\ell}\tbinom{2\ell}{\ell+2}\tfrac{2\ell+1}{\ell-1}}\;\frac{(\tau-3)(\De+\ell+1)(\De+\ell+3)}{\ell\,\tau^3}&&(\ell\text{ even}),\nn\\
\mu^{\mathtt{TTO}^{-}_{\ell}}_{+}&=\sqrt{2^{-\ell}(2\ell+1)\tbinom{2\ell}{\ell+2}}\;\frac{\tau-3}{(\ell+3)(\ell+4)\,\tau^3\,(\De+\ell-3)(\De+\ell-1)}&&(\ell\text{ odd}),
\ee
while $\mu^{\mathtt{TTO}^{-}_{\ell}}_{+}=0$ for even $\ell$ and $\mu^{\mathtt{TTO}^{-}_{\ell}}_{-}=0$ for odd $\ell$. 

For the exchanges of operators with $\ell=0$ and $\ell=2$, the series in \eqref{eq:C_plus} and \eqref{eq:C_minus} have at most three terms, and we can write the result directly. A scalar operator only has the matrix element with $m=0$,
\be\label{eq:A_T_scalar_exchange}
\cA^{\mathtt{TTO}^{+}_{0}}_0(\De,0)&=\frac{3\sqrt3\,\pi^{\frac94}}{8}\,\frac{\sqrt{\G(\De-\frac12)\,\G(\De)}}{\De^2\,\G(3-\frac\De2)\,\G(\frac\De2)\,\G(\frac{\De+3}{2})\,\G(\frac\De2+2)},\nn\\
\cA^{\mathtt{TTO}^{-}_{0}}_0(\De,0)&=-\frac{3\sqrt3\,\pi^{\frac94}}{4}\,\frac{\sqrt{\G(\De-\frac12)\,\G(\De)}}{\De\,\G(\frac{7-\De}{2})\,\G(\frac{\De+1}{2})\,\G(\frac{\De+3}{2})\,\G(\frac\De2+2)},
\ee
and a spin-2 operator has the matrix elements with $m=0,-1,-2$,
\be\label{eq:A_T_spin2_exchange}
\cA^{\mathtt{TTO}^{+}_{2}}_m(\De,2)&=\frac{6\sqrt3\,\pi^{\frac94}\,\sqrt{\G(\De-\frac12)\,\G(\De+2)}}{\De(\De-2)^2\,\G(3-\frac\De2)\,\G(\frac\De2)\,\G(\frac{\De+3}{2})\,\G(\frac\De2+2)}\times
\begin{cases}
\sqrt{\frac{\De-3}{6(\De-2)}}, & m=0,\\[4pt]
\frac{4}{\De-2}\sqrt{\frac{\De-3}{\De-1}}, & m=-1,\\[4pt]
\frac{20}{(\De-2)\sqrt{\De(\De-1)}}, & m=-2,
\end{cases}\nn\\
\cA^{\mathtt{TTO}^{-}_{2}}_m(\De,2)&=\frac{3\sqrt3\,\pi^{\frac94}\,\sqrt{\G(\De-\frac12)\,\G(\De+2)}}{4(\De-2)^2\,\G(\frac{7-\De}{2})\,\G(\frac{\De+3}{2})^2\,\G(\frac\De2+2)}\times
\begin{cases}
\sqrt{\frac{(\De-2)(\De-3)}{6}}, & m=0,\\[4pt]
4\sqrt{\frac{\De-3}{\De-1}}, & m=-1,\\[4pt]
\frac{20}{\sqrt{\De(\De-1)}}, & m=-2.
\end{cases}
\ee

\subsection{Details of the EEC curves and error estimates}\label{app:errors}

In this appendix we give more details on the construction of the EEC curves in section~\ref{sec:EEC_plots}, and describe how their (non-rigorous) error bands are constructed. We use the notation of that section, and write $\cF_\text{lead}$, $\cS$, $\cF_\text{LR}$ and $C^{(t)}$ for the leading light-ray term \eqref{eq:F_eps_lead}, the subleading light-ray term \eqref{eq:subleading_interpolation}, their sum \eqref{eq:F_eps_LR}, and the $t$-channel ansatz \eqref{eq:ansatz_epsilon_EEC} of any of the five functions.

\paragraph{The leading light-ray term.} We first need the CFT data of the leading Regge trajectory at $J=3$, which lies between the stress tensor at $J=2$ and the double-twist operator $[\s\s]_{0,4}$. To obtain its dimension, for each spectrum we fit $\tau-2\De_\s$, where $\tau$ is the twist of the leading trajectory at even spins $2\leq J\leq J_\text{max}$, to a sum of inverse powers of $\sqrt{(J+\De_\s)(J+\De_\s-1)}$. We use $J_\text{max}=16,24,30$ and three sets of powers, $(1,\De_\e,2)$, $(1,\De_\e,2,3)$ and $(1,2,3,4)$, and take medians over the spectra. The value of $\De_*$ given in section~\ref{sec:EEC_plots} is the median of these nine fits evaluated at $J=3$. To estimate its error, we test the accuracy of each fit by repeating it with the spin $J=4$ or $J=6$ removed, and comparing its prediction for the twist at the removed spin with the actual value. We keep the fits for which the two differ by less than $0.5\%$ of the anomalous dimension $|\tau-2\De_\s|$. The error of $\De_*$ is then half of the range of the kept fits at $J=3$, combined in quadrature with the largest difference found in this test, plus the standard deviation of the fitted value over the spectra (the largest among the fits).

For the coefficient, we continue the product $\l_{\e\e\cO}\p{-33 \l_{TT\cO}^{\mathtt{TTO}^{+}_{\ell,1}} +10 \l_{TT\cO}^{\mathtt{TTO}^{+}_{\ell,2}}}$ appearing in \eqref{eq:pi_def} from $J=2,4,6,\ldots$ to $J=3$ using Thiele's rational interpolation, with several choices of the number of interpolation nodes and of the interpolated variable. We keep the interpolants that pass the following test on the twist-one trajectory of the free scalar theory, where the answer is known: they reproduce the value at $J=3$, and the values at $J=4$ and $J=6$ when these nodes are left out, to $0.5\%$. We then take the median of the selected interpolants on the Ising data. The error is half of the range of the selected interpolants, combined in quadrature with their largest error at $J=3$ on the free scalar trajectory. This gives the coefficient of $\cF_{\e,\text{lead}}$ quoted in section~\ref{sec:EEC_plots}, and in the same way we find
\be\label{eq:leading_coefficients}
\cF_{\s,\text{lead}}(\z) = 0.009372(54)\,f_{\De_*}(\z).
\ee
For the stress-tensor states, the coefficients of $f^{(0)}_{\De_*}$ and $f^{(4)}_{\De_*}$ in $\cF_T^{(1)}$ and of $f^{(2)}_{\De_*}$ in $\cG$ are obtained by continuing their ratios to the coefficient in $\cF_\e$, which depend weakly on $J$ and are fixed by the Ward identities at $J=2$. This gives the ratios $1.02807(40)$, $1.01810(71)$ and $\sqrt2\x 0.9991(13)$ at $J=3$, respectively. Their errors are half of the range of the interpolants, combined in quadrature with their largest error in predicting the value at $J=4$ or $J=6$ when this node is left out (the free scalar theory cannot be used for this test, since the ratios are trivial there). In $\cF_T^{(2)}$ the coefficients of the two blocks have opposite signs, see \eqref{eq:LROPE_EEC_T}, and nearly cancel, which leads to the very small coefficient of the leading collinear divergence mentioned in section~\ref{sec:EEC_plots}.

\paragraph{The subleading light-ray term.} In \eqref{eq:subleading_interpolation}, the operators that are not on the leading trajectory are in practice those with twist $\tau_\cO\geq1.6$, and each of them is assigned the term that it would contribute to the light-ray OPE if it were the $J=3$ member of a Regge trajectory with the same twist. The coefficient $q^{(J)}_\cO$ is a linear combination of $\l_{TT\cO}^{\mathtt{TTO}^{+}_{\ell,1}}$ and $\l_{TT\cO}^{\mathtt{TTO}^{+}_{\ell,2}}$ whose coefficients are rational functions of $\De_\cO$ and $J$, normalized such that it reduces to $q_i$ at $J=3$. The ratio $N_\e(\tau,3)/N_\e(\tau,J)$ accounts for the typical dependence of the OPE coefficients on spin at fixed twist. We take $N_\e=\sqrt{M_{\De_\e}\,M_T}$, where
\be\label{eq:MFT_density}
M_{\De_\phi}(\tau,J) = \frac{2\,J!}{(\frac12)_J}\,\frac{\G(\bar h)^2\,\G(\bar h+\De_\phi-1)}{\G(\De_\phi)^2\,\G(2\bar h-1)\,\G(\bar h-\De_\phi+1)},\qquad \bar h=\frac{\tau}{2}+J,
\ee
is the large-spin density of squared OPE coefficients $\l_{\phi\phi\cO}^2$ of mean field theory, and $M_T(\tau,J)$ plays the same role for $\p{q^{(J)}_\cO}^2$. Since the latter involves $\<TT\cO\>$, we model it on the free scalar theory, and $M_T(\tau,J)$ is the square of $q^{(J)}_\cO$ evaluated with the $\<TT\cO\>$ OPE coefficients of the twist-one current with the same $\bar h$ (i.e.\ of spin $\bar h-\frac12$, continued in spin), multiplied by $g(\tau,J)/g(1,\bar h-\frac12)$ with $g(\tau,J)=\frac{\G(J+\frac32)\G(J+\tau-1)}{\G(J+1)\G(J+\tau-\frac32)}$. The interpolation of $\cT_\e(J,\z)/(J-2)$ to $J=3$ is done separately for each spectrum, using polynomial interpolants through the first $2$--$6$ nodes and Thiele interpolants through $4$--$6$ nodes. We keep the interpolants that predict the node $J=4$ from $J\geq6$ and the node $J=6$ from $J\geq8$ to within $20\%$, and take the median over the interpolants and then over the spectra. The same procedure is used for the other four functions, with the appropriate one-point functions and celestial blocks.

For $\cG$, one family of operators is treated separately. This is the family closest to the double-twist family $[T\e]_0$, with twist near $1+\De_\e$. The kinematic factor $K^{(T\e)}_{\De}$ in \eqref{eq:K_T_def} vanishes at $\De=\De_\e+4$, which is the dimension of a $J=3$ operator with twist $1+\De_\e$, and the twist of this family crosses $1+\De_\e$ between $J=3$ and $J=4$. Its contribution at $J=3$ therefore has the opposite sign to its contributions at $J\geq4$, which cannot be reproduced by \eqref{eq:subleading_interpolation}, where each operator is kept at its own twist and multiplied by a positive factor. For this family we instead proceed as for the leading trajectory: we interpolate its twist and its product of OPE coefficients to $J=3$ separately, evaluate its light-ray OPE term at the interpolated twist, and add it to $\cS$ computed from the other operators.

\paragraph{The $t$-channel ansatz.} The computation of the partial wave coefficients $F_s$ is described in section~\ref{sec:EEC_plots}. In more detail, the contribution of a stable cluster to $F_s$ is evaluated at the median dimension of the cluster, with the OPE coefficients of each of the $20$ spectra, and the sum is over the clusters with spin $\ell_\cO\leq48$ for $\cF_\e$, $\ell_\cO\leq41$ for $\cF_\s$, and $\ell_\cO\leq40$ for the other functions. The contribution of the operators with higher spin is estimated by fitting, for each $s$, the contributions of the highest spins to a power law or an exponential in spin, and summing the fit. For $\cF_\s$, in the fit of $b_1$ and $b_2$ in \eqref{eq:ansatz_sigma_b2b} each $R_{\s,s}$ is divided by the uncertainty of the individual $F_{\s,s}$, and the fit gives $b_1=65.71$ and $b_2=2.677$. Since the two terms in \eqref{eq:ansatz_sigma_b2b} are nearly degenerate, the resulting curve turns out to be insensitive to the value of $B_\s$.

\paragraph{The switch-over regions.} The cutoff $N$ of the $t$-channel ansatz and the endpoints $\z_\text{lo}$, $\z_\text{up}$ of the switch-over regions, determined by the rule given above \eqref{eq:switch_function}, are listed in table~\ref{tab:EEC_regions}.

\begin{center}
\begin{tabular}{c|ccccc}
 & $\cF_\s$ & $\cF_\e$ & $\cF_T^{(1)}$ & $\cF_T^{(2)}$ & $\cG$ \\
\hline
$N$ & $21$ & $30$ & $24$ & $24$ & $24$ \\
$\z_\text{lo}$ & $0.031$ & $0.058$ & $0.054$ & $0.075$ & $0.054$ \\
$\z_\text{up}$ & $0.122$ & $0.232$ & $0.216$ & $0.300$ & $0.216$
\end{tabular}
\captionof{table}{\label{tab:EEC_regions}The cutoff $N$ of the partial wave sum in the $t$-channel ansatz, and the switch-over regions in \eqref{eq:F_eps_final}, for the five functions.}
\end{center}

\begin{figure}[!tbp]
\centering
\includegraphics[height=0.62\textheight]{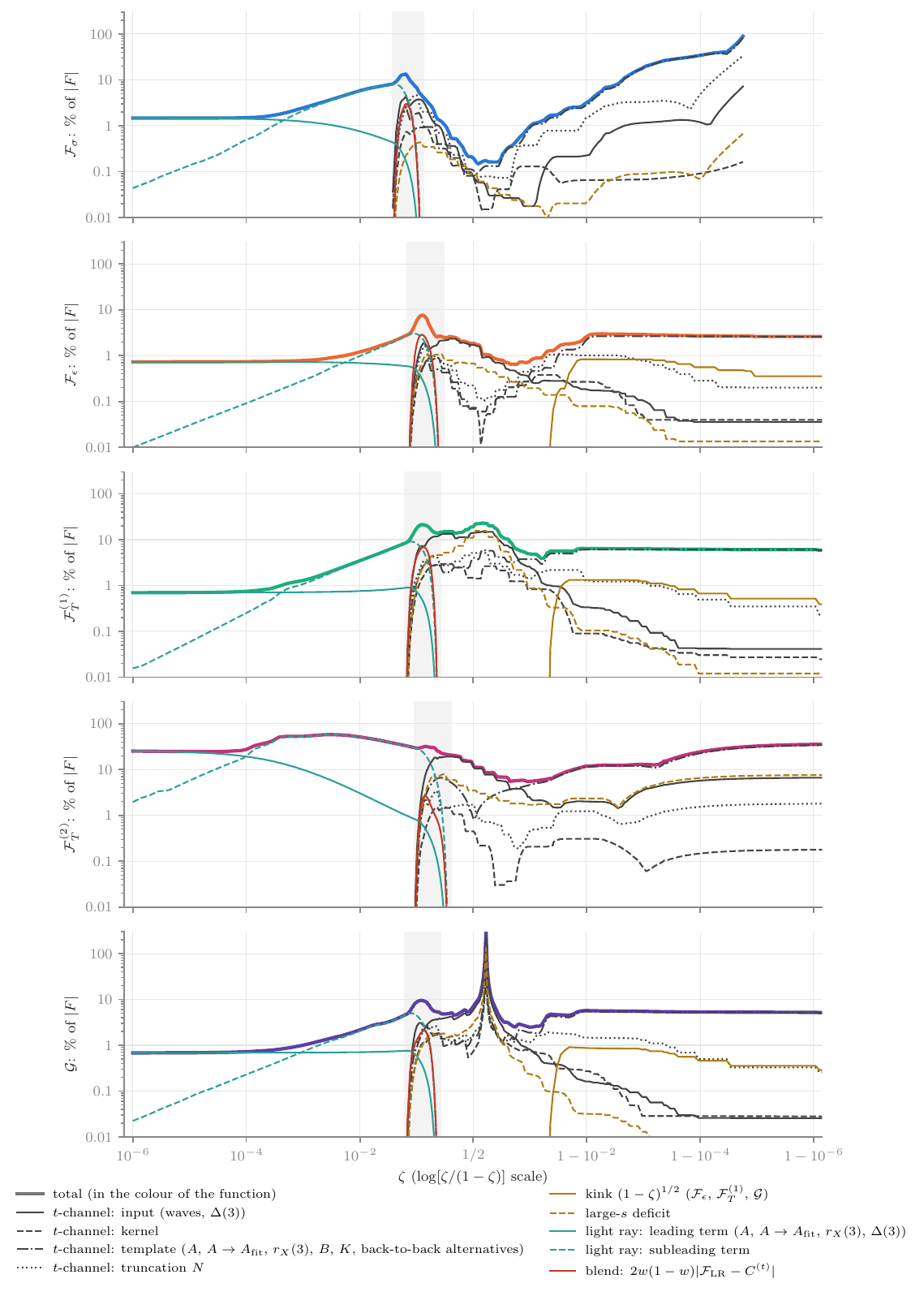}
\caption{\label{fig:EEC_error_items}The error items of the five functions, on the horizontal scale of figure~\ref{fig:EEC_curves}. The vertical axis is the size of each item divided by the absolute value of the function at the same $\z$, in percent. The total error is given by the thick line. In the switch-over region (shaded), the items of the $t$-channel ansatz (black) are multiplied by $1-w$, and those of the light-ray OPE (teal) by $w$. The red line is the last term of \eqref{eq:error_switchover}. In the legend, $\De(3)$ is $\De_*$, $A$ and $r_X(3)$ are the coefficient of the leading light-ray term and its ratios to that of $\cF_\e$, $A_\text{fit}$ is its value fitted to the partial wave coefficients, $B$ is the coefficient of the back-to-back term, and $K$ is the number of low partial waves excluded from the fits. For $\cG$ the errors are plotted relative to $|\cG|$. The divergence at $\z\approx0.625$ is only an artifact of $\cG=0$ at that point; the error itself is finite there.}
\end{figure}

\paragraph{Error estimates.} We now explain how the (non-rigorous) error band of each EEC curve is obtained. Each error item is the change of the curve when one input or one choice of the construction is varied, and unless stated otherwise the items are added in quadrature. The sizes of the items are shown in figure~\ref{fig:EEC_error_items}. Let us emphasize that several items are spreads over a list of reasonable alternatives, not statistical errors. Below we list the items for the light-ray OPE region, the $t$-channel ansatz region, and the switch-over region.

\emph{The light-ray OPE region.} For the leading term $\cF_\text{lead}$, the errors are obtained by combining the following items:
\begin{itemize}
\item the error of the interpolation of the coefficient to $J=3$ described above. Since the coefficients of $\cF_T^{(1)}$, $\cF_T^{(2)}$ and $\cG$ are obtained from that of $\cF_\e$, this item is common to these four functions;
\item the errors of the ratios of the coefficients in $\cF_T^{(1,2)}$ and $\cG$ to the one in $\cF_\e$, each applied to its own celestial block;
\item the mismatch with the $t$-channel partial wave coefficients. By \eqref{eq:partialwave_large_s}, the coefficient of the leading term also determines the collinear tail of the partial wave coefficients. However, the collinear tail of $F_s$ from the $t$-channel block expansion is not exactly reproduced by our interpolated value. We therefore replace the coefficient by the value obtained by fitting it to the large-$s$ behavior of the $t$-channel partial wave coefficients, which differs from it by about $1.5\%$ or less;
\item $\De_*$ varied within its error.
\end{itemize}
For the subleading term $\cS$, the items estimate the dependence on the spectra, on the interpolation to $J=3$, and on the normalization factor $N(\tau,J)$:
\begin{itemize}
\item the spread over the spectra, and the spread over the selected interpolants;
\item the error of the selected interpolants in predicting the nodes $J=4$ and $J=6$ that are left out;
\item the normalization factor $N(\tau,J)$ replaced by a power law in $J$;
\item $q^{(J)}_\cO$ replaced by the $J=3$ combination \eqref{eq:pi_def} in the normalization factor;
\item the other two datasets ($n_\text{max}=26$ with aggressive assumptions, and $n_\text{max}=22$ with conservative assumptions);
\item the interpolation applied to the median over the spectra of $\cT(J,\z)$, instead of the median of the interpolations;
\item for $\cG$ only, the spread over different interpolations of the family $[T\e]_0$ discussed above.
\end{itemize}

\emph{The $t$-channel ansatz region.} Each item is the difference between the central $C^{(t)}(\z)$ and the same construction with one change. Since these differences oscillate in $\th$ due to the truncation of the partial wave sum, each of them is replaced by its running maximum over a window of half-width $2.5/N$ in $\th$.
\begin{itemize}
\item \emph{Partial wave coefficients.} We estimate the error of $F_s$ from the spectrum extraction and from the truncation of the spectrum by making the following changes: (i) the spread of the curves built from the individual spectra; (ii) the median of the sums instead of the sum of the medians, and the treatment of outliers; (iii) keeping only the clusters whose dimension is stable across the spectra, or dropping the operators with the highest spins; (iv) the other two datasets; (v) the contribution of the spins above the cutoff, set to zero or doubled.
\item \emph{Smearing.} To test the dependence on the smearing kernel, we use a second kernel, with $(c_1,c_2)=(3.0,2.0)$ in \eqref{eq:smearing_kernel} and the second factor starting at $s=0.35N$.
\item \emph{Truncation.} $N$ is varied between $20$ and $32$ (between $24$ and $36$ for $\cF_\e$, and between $16$ and $24$ for $\cF_\s$).
\item \emph{The leading light-ray term.} The same variations as in the light-ray OPE region above, applied to the first term of the ansatz, which also enters the coefficients $R_s$ in \eqref{eq:R_eps_def}. As explained in section~\ref{sec:EEC_plots}, their effect on the ansatz is amplified at small $\z$.
\item \emph{The back-to-back term.} (i) $B_\e\to B_\e(1\pm0.29\%)$ and $B_T\to B_T(1\pm0.60\%)$, where each shift is an estimate of the uncertainty of the assumption that the family $[\s\s]_0$ contains one operator per spin. (ii) Subleading back-to-back terms, which we do not control: we add to the ansatz one more term $(1-\z)^{b}$, with or without a factor $\log\frac{1}{1-\z}$, with a free coefficient fitted to the partial wave coefficients, and take the largest change over several exponents $b$ allowed by the analysis of section~\ref{sec:backtoback} (e.g.\ $b=2\De_\s-1$, $3\De_\s-\frac32$ and $2\De_\s-\frac12$ for $\cF_\e$, $\cF_T^{(1)}$ and $\cG$). For $\cF_\s$, we also replace the second term of \eqref{eq:ansatz_sigma_b2b} by other powers. (iii) The number of low partial waves excluded from these fits, $6$, $8$ or $10$.
\item \emph{Kink.} Every celestial block contains a term proportional to $(1-\z)^{\frac12}=|\cos\frac{\th}{2}|$ near $\z=1$, which has a kink at $\th=\pi$. The kinks of the subleading trajectories are not included in the ansatz, and cannot be reproduced by the smeared sum over finitely many partial waves. For $\cF_\e$, $\cF_T^{(1)}$ and $\cG$, we therefore add a term $(1-\z)^{\frac12}$ with a free coefficient to the ansatz, and take the resulting change of the curve at $\z>0.95$ as an error item (for $\cF_\s$ and $\cF_T^{(2)}$, this term is among the alternatives in (ii) in the back-to-back item above).
\item \emph{Large-$s$ deficit.} At large $s$, the $t$-channel partial wave coefficients fall below the collinear tail of the leading light-ray term by an amount that grows with $s$. We estimate the resulting error as follows. Let $r_s$ be the ratio of $F_s$ to the partial wave coefficient of the leading light-ray term (both averaged over neighboring even and odd $s$), and $r_0$ its mean over $8\leq s\leq12$. We raise the partial wave coefficients with $16\leq s<N$ to the values for which $r_s=r_0$, whenever $r_s<r_0$, and take the change of the curve. For $\cF_T^{(1)}$ and $\cF_T^{(2)}$, this is applied to $F_{T,s}^{(1)} + F_{T,s}^{(2)}$ and $F_{T,s}^{(1)} - F_{T,s}^{(2)}$ separately.
\end{itemize}

\emph{The switch-over region.} For $\z_\text{lo}<\z<\z_\text{up}$, the errors $E_\text{LR}$ and $E_t$ of the two regions are combined with the weight $w(\z)$ of \eqref{eq:switch_function}, and we add the difference between the two descriptions:
\be\label{eq:error_switchover}
E = w\,E_\text{LR}+(1-w)\,E_t+2w(1-w)\left|\cF_\text{LR}-C^{(t)}\right|.
\ee
The total error at any $\z$ is $\sqrt{E^2+E_\text{kink}^2+(1-w)^2E_\text{deficit}^2}$, where $E=E_\text{LR}$ for $\z\leq\z_\text{lo}$ and $E=E_t$ for $\z\geq\z_\text{up}$, and the last two terms are the kink and large-$s$ deficit items above.

As shown in figure~\ref{fig:EEC_error_items}, for $\z\lesssim10^{-4}$ the error is dominated by the items of the leading light-ray term. The error of the subleading light-ray term grows with $\z$ and dominates near the switch-over region. In the $t$-channel ansatz region, several items are comparable at intermediate angles (the partial wave coefficients, the leading light-ray and back-to-back terms and, for $\cF_T^{(1)}$, the large-$s$ deficit), while near $\z=1$ the error is dominated by the back-to-back items, in particular by the alternatives for the subleading back-to-back terms.

\bibliographystyle{JHEP}
\bibliography{refs}
\end{document}